%% file: main.tex
\documentclass[12pt,a4wide]{article}
\usepackage{afterpage}
\usepackage[normalem]{ulem}
\usepackage[a4paper]{geometry}
\usepackage{graphicx}	
\usepackage{verbatim} 
\usepackage{enumitem}
\usepackage[dvipsnames]{xcolor}
\newcommand\ignore[1]{}			% Use pdf, png, jpg, or eps§ with pdflatex; use eps in DVI mode
\usepackage{amsmath}
\usepackage{amssymb}
\usepackage{amsthm}
\usepackage{array}
\usepackage[urlcolor=black,colorlinks=true,linkcolor  = black]{hyperref}
\usepackage{mathtools}
\usepackage{float}
\usepackage{fullpage}
\usepackage{braket}
\usepackage{url}

\usepackage{tabularx}

\usepackage[section]{placeins}

\usepackage{cite}
\usepackage{subcaption}
\usepackage{upgreek}
\usepackage{outlines}
\usepackage{braket}
\usepackage{appendix}
\def\0{{(0)}}
\def\1{{(1)}}
\usepackage{xspace}

\usepackage{mathrsfs} 
\usepackage{dsfont}

\DeclareSymbolFontAlphabet{\mathbb}{AMSb}

\newcommand{\id}[0]{\mathds{1}}

\def\d{\partial}
\def\del{\nabla}

\def\eps{{\epsilon}}
\usepackage{bm}

\def\k{\kappa}
\usepackage{caption}
\usepackage{subcaption}

\def\im{\operatorname{Im}}
\def\calC{\mathcal{C}}

\def\t{\tau}

\def\Om{\Omega}

\def\calI{\mathcal{I}}

\def\ccccend{\end{array}\right)}

\def\t{\tau}

\newcommand{\calM}{\mathcal{M}}
\newcommand{\calN}{\mathcal{N}}
\newcommand{\calK}{\mathcal{K}}

\renewcommand\mod[1]{\text{ mod }#1}

\def\Z{\ensuremath{\mathbb{Z}}}

\usepackage[bottom]{footmisc}

\newcommand{\SL}{\operatorname{SL}}

\newcommand{\sltz}{\SL(2,\Z)}

\theoremstyle{definition}
\newcommand{\smallmat}[1]{\left(\begin{smallmatrix}#1\end{smallmatrix}\right)}

\renewcommand{\Z}{\mathbb{Z}}

\usepackage{amsthm}
\theoremstyle{theorem}

\def\calN{\mathcal{N}}

\def\qcf{\tilde{\mathbf{q}}_{\mathrm{cf}}}

\def\del{\partial}

\def\bbZ{\mathbb{Z}}

\definecolor{darkgreen}{rgb}{0.23, 0.56, 0.22}

\def\zcf{z_{\mathrm{cf}}}

\def\zcf{z_{\mathrm{cf}}}

\def\calV{\mathcal{V}}

\def\Ombar{\bar{\Om}}

\def\calK{\mathcal{K}}
\def\cT{\mathcal{T}}
\def\cK{\mathcal{K}}
\def\calV{\mathcal{V}}
\def\calC{{\mathcal{C}}}

\def\I{i}
\def\calF{\mathcal{F}}
\def\calA{\mathcal{A}}

\begin{document}

\pagestyle{plain}

%----------------------------------------------------------------------%
%  numbering equations with section number
%----------------------------------------------------------------------%
\makeatletter
\@addtoreset{equation}{section}
\makeatother
\renewcommand{\theequation}{\thesection.\arabic{equation}}
%----------------------------------------------------------------------%
%  title page
%----------------------------------------------------------------------%
\pagestyle{empty}

    \begin{flushright}
        MIT-CTP/6157
    \end{flushright}

\begin{center}
\phantom{a}\\
\vspace{0.8cm}
\scalebox{0.90}[0.90]{{\fontsize{24}{30} \bf{A Landscape from a Polytope: 
}}}\\[1.em]
\scalebox{0.90}[0.90]{{\fontsize{24}{30} \bf{One Million Candidate de Sitter Vacua 
}}}\\
\end{center}

\vspace{0.4cm}
\begin{center}
\scalebox{0.95}[0.95]{{\fontsize{15}{30}\selectfont Federico Compagnin,$^{a}$  Nate MacFadden,$^{a}$ Liam McAllister,$^{a}$}}\vspace{0.08cm}
\scalebox{0.95}[0.95]{{\fontsize{14}{30}\selectfont  Jakob Moritz,$^{b}$ Richard Nally,$^{c}$ and Andreas Schachner$^{a,d}$}}
\end{center}

\begin{center}
    \vspace{0.25 cm}
    
    \textsl{$^{a}$Department of Physics, Cornell University, Ithaca, NY 14853, USA}\\
    \textsl{$^{b}$Department of Physics, University of Wisconsin-Madison, Madison, WI 53706, USA}\\
    \textsl{$^{c}$Center for Theoretical Physics -- A Leinweber Institute, Massachusetts Institute of Technology, Cambridge, MA 02139, USA}\\
    \textsl{$^{d}$Institute for Theoretical Physics, Heidelberg University, Philosophenweg 19, 69120~Heidelberg, Germany}\\

	 \vspace{0.4cm}
	\normalsize{\bf Abstract} \\[4mm]
\end{center}
%\begin{center}
%\begin{minipage}[h]{15.0cm} 
We construct 1,159,086 candidate de Sitter vacua in compactifications of type IIB string theory, at leading order in the $\alpha'$ and $g_s$ expansions. 
First, we confront
the issue of Dirac quantization of three-form flux, following an observation of Frey and Polchinski: in many cases, type IIB compactifications with odd-integer flux quanta are inconsistent, unless exotic orientifold planes cancel the anomaly. 
This mod 2 obstruction presents a significant restriction on the flux landscape.  
We overcome the obstruction in a novel way, by devising compensator bundles on seven-branes, 
whose twists cancel the anomaly induced by odd flux quanta. 
We then construct Calabi-Yau orientifolds and choose quantized fluxes whose anomalies we cancel with specific $\mathrm{PSO}(8)$ compensator bundles on a divisor hosting four D7-branes and an O7-plane.
Next, we present a new and more general ansatz for perturbatively flat vacua, which yields landscapes of nearly degenerate flux vacua whose observables exhibit microscopic relative spacing.
Combining these tools, we construct configurations that each include a Klebanov-Strassler throat containing an anti-D3-brane. The supersymmetry-breaking energy of the anti-D3-brane, computed at leading order in $\alpha'$, causes an uplift to a metastable de Sitter vacuum.  The 't Hooft coupling $g_s M$, which measures control of the $\alpha'$ expansion, is as large as $g_s M\approx 3.45$ in our examples. This work provides a new foundation for part of the type IIB landscape.
%\end{minipage}
%\end{center}
\vfill
%\today
\newpage

%----------------------------------------------------------------------%
%  Resetting of counters
%----------------------------------------------------------------------%
\setcounter{page}{1}
\pagestyle{plain}
\renewcommand{\thefootnote}{\arabic{footnote}}
\setcounter{footnote}{0}
%----------------------------------------------------------------------%
%  Paper begins
%----------------------------------------------------------------------%
%
%
\setcounter{tocdepth}{2}

\tableofcontents

\newpage

\section{Introduction}\label{sec:intro}

To understand how the quantization of gravity affects our Universe, one can study cosmologies in theories of quantum gravity.  
A first step is to construct de Sitter solutions of weakly-coupled string theory.

In this paper, we report advances in constructing de Sitter vacua in flux compactifications of type IIB string theory on Calabi-Yau orientifolds.  We build on our prior work \cite{McAllister:2024lnt}, but we make transformative improvements to the theoretical foundations, 
and we construct vacua on a vastly larger scale.

A key advance concerns the quantization conditions for three-form flux in type IIB string theory.
Frey and Polchinski noted in \cite{Frey:2002hf} that in certain toroidal orientifolds, odd integer flux quanta require the presence of exotic O3-planes.  A corresponding quantization rule in orientifolds of Calabi-Yau threefolds has been unknown.  In \cite{McAllister:2024lnt}, as in most of the prior literature on explicit flux compactifications of type IIB string theory, the flux quanta were taken to be integers, not necessarily even integers.  In this work we show that an anomaly induced by odd-integer three-form flux in an O3/O7 orientifold of a Calabi-Yau threefold can be compensated by an appropriately twisted bundle, which we call a \textit{compensator bundle}, on D7-branes wrapping a divisor fixed by the orientifold. 
We conjecture, but do not prove, that there is no further obstruction due to odd flux quanta.  
In the geometries studied in this paper, a fraction $2^{-48}$ of fluxes are purely even, but we identify compensator bundles that cancel the obstructions for approximately $1/8$ of all flux choices.

Another theoretical advance involves the structure of perturbatively flat vacua (PFVs).  We introduce a more general ansatz than that of \cite{Demirtas:2019sip}, and we use it to exhibit large families of solutions that are nearly, but not exactly, degenerate.
We show that individual PFVs of the form of \cite{Demirtas:2019sip} give rise to micro-landscapes.

To bring these ideas to bear in explicit compactifications, we developed and deployed computational geometry algorithms that are orders of magnitude better than those we used in \cite{McAllister:2024lnt}.
The construction of the landscape of vacua presented in this paper was facilitated not only by ongoing development of the \texttt{CYTools} \cite{Demirtas:2022hqf} package, but also by the development of software tools like \texttt{pfvs} \cite{pfvs} 
and \texttt{regfans} \cite{MacFadden:2023cyf,regfans}, which provide significantly faster versions of the basic algorithms used in \cite{McAllister:2024lnt} to construct candidate de Sitter vacua. 
Each one of the many steps of the numerical pipeline used in \cite{McAllister:2024lnt}, from the construction of flux vectors to the final identification of critical points in potentials involving more than 700 fields, has been substantially improved.  Constructing vacua on the scale presented here would have been infeasible if any step in the series had remained slow.  

\begin{figure}[t!]
    \centering
    \includegraphics[width=0.8\linewidth]{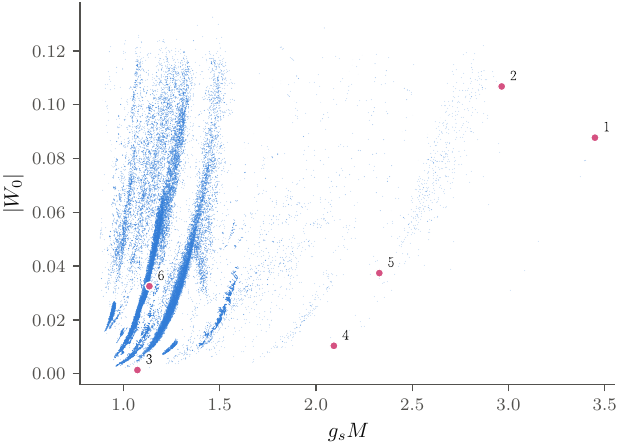}
    \caption{The distribution of the flux superpotential $|W_0|$ and the 't Hooft coupling $g_sM$ in the full landscape of 1,159,086 candidate de Sitter vacua constructed in this work. The six highlighted examples are presented in detail in \S\ref{sec:examples}.
    }
    \label{fig:W0_gsM_scatter}
\end{figure}

Equipped with the proper tools, we have built a landscape of candidate de Sitter vacua, using only fluxes for which there exist appropriate compensator bundles. Beginning from 119 parent flux choices of the form of \cite{Demirtas:2020ffz}, we have constructed 80,436 families of microscopically spaced flux compactifications, which yield 1,159,086 physically distinct candidate de Sitter vacua. These  
vacua are obtained from 820,218 flux compactifications, all on orientifolds of Calabi-Yau threefolds obtained from triangulations of a single polytope, with Hodge numbers $h^{1,1}(X) = 347$ and $h^{2,1}(X) = 11$. The full landscape is available at \cite{HF}.
 
As in \cite{McAllister:2024lnt}, we construct vacua realizing the Kachru-Kallosh-Linde-Trivedi (KKLT) scenario \cite{KKLT}, wherein supersymmetry is broken by a metastable configuration of anti-D3-branes at the bottom of a Klebanov-Strassler throat \cite{KPV,Klebanov:2000hb}.\footnote{For an accessible review of KKLT, see the introduction of \cite{McAllister:2024lnt}.  Many other ideas for constructing de Sitter vacua have appeared in the literature.  Some of the most promising recent work involves compactifications of M-theory, such as \cite{DeLuca:2021pej,Bento:2025wuu,Aparici:2026wdm}.} 
The vacua we construct are found in an effective theory that is subject to unknown corrections at subleading order; how robust these vacua are is determined by certain physical parameters. 
The  
control parameters of the vacua constructed here 
are on average better than those of the vacua presented in \cite{McAllister:2024lnt}, and in certain cases are significantly better.
For instance, the validity of the supergravity approximation used to  
analyze
the metastability of the anti-D3-brane configuration requires the 't Hooft coupling $g_sM$ to be large; the best-controlled vacuum presented in \cite{McAllister:2024lnt} had $g_sM = 1.05$, and the best-controlled vacuum constructed here has $g_sM = 3.45$.
In Figure~\ref{fig:W0_gsM_scatter} we show the distribution of $g_sM$ and the magnitude $|W_0|$ of the flux superpotential, which helps determine  
the size of certain unknown quantum corrections.

The outline of this paper is as follows. First, in \S\ref{sec:CB}, we examine the flux quantization conditions for compactifications on Calabi-Yau orientifolds, and we introduce compensator bundles.  In \S\ref{sec:eft}, we lay out the effective field theory in which our vacua are constructed, and in \S\ref{sec:PFV} we introduce a very general ansatz for perturbatively flat vacua.
Then, in \S\ref{sec:olympus}, we introduce the polytope from which our geometries are obtained, and we describe the construction of compensator bundles and flux vacua in this setting.  Finally, in \S\ref{sec:examples} we present our landscape of 1,159,086 candidate de Sitter vacua. We conclude in \S\ref{sec:conclusion} with discussion and outlook.

\section{Flux Quantization and Compensator Bundles}\label{sec:CB}

Quantized fluxes are a cornerstone of the landscape of string theory \cite{Gukov:1999ya,Dasgupta:1999ss,Bousso:2000xa,Giddings:2001yu,Ashok:2003gk,Denef:2004ze,DeWolfe:2005uu}.  To understand and measure this flux landscape, one needs to be able to impose the correct quantization conditions. 

Consider an orientifold $B=X/\calI$, with $X$ a 
Calabi-Yau threefold and $\calI$ an
orientifold involution.
Dirac quantization requires that, in an appropriate normalization, the integrals
$f=\int_\Sigma F_3$ and
$h=\int_\Sigma H_3$
must be integers, for all $\Sigma \in H_3(X,\bbZ)$.  But are all integers consistent?
Frey and Polchinski pointed out in \cite{Frey:2002hf} that, for certain toroidal orientifolds, 
consistency with the orientifold projection in the absence of exotic O3-planes requires $f$ and $h$ to be \textit{even} integers.  The essential reason is that  
the orientifold contains ``half-cycles'' that divide the flux quantum on $B$ by two relative to that on the unquotiented geometry. 

While early works on constructing flux compactifications on genuine Calabi-Yau orientifolds sometimes restricted themselves to even flux quanta \cite{Giryavets:2003vd}, it remained unclear whether the even flux constraint of \cite{Frey:2002hf} should apply across the landscape of Calabi-Yau threefolds, in large part because the appropriate half-cycles were never constructed.  However, with recent advances in understanding the dictionary between F-theory compactifications and Calabi-Yau orientifolds \cite{Hassfeld:2026rzd} one can argue that the constraints of Frey and Polchinski apply directly to Calabi-Yau orientifold compactifications \cite{HM}.

Inspired by this result, in this paper we investigate the implications of \cite{Frey:2002hf} for O3/O7 orientifolds 
of Calabi-Yau threefolds.
We explain how the orientifold flux quantization condition constrains the sum of the flux quanta and certain seven-brane bundle data, rather than the flux data alone. 
We then argue that if all bundles on seven-branes are trivial, and if no exotic O3-planes are present, flux quantization requires that many, and plausibly all, flux quanta must be even.

Undaunted, we devise a mechanism 
that allows for consistent compactifications with odd flux quanta.
We introduce \textit{compensator bundles}: these are nontrivial gauge bundles on seven-brane worldvolumes, with twists that supply phases to compensate for the presence of odd integer flux quanta.
Roughly speaking, compensator bundles can be viewed as a sort of exotic O7-plane.  They come in diverse forms, with structure that depends on the topology of the divisor on which they are defined.

In sum, odd integer fluxes are plausibly
inconsistent in the absence of exotic O-planes and compensator bundles.  But on orientifolds on which suitable compensator bundles can be found, one can construct flux compactifications with odd flux quanta, in an otherwise traditional manner.

The vacua constructed in \S\ref{sec:examples} all feature odd flux quanta\footnote{Constructing KKLT vacua with purely even flux quanta is currently too demanding a task for our computational tools, essentially because, with the trilayer orientifolds considered here and in \cite{McAllister:2024lnt}, to accommodate purely even flux quanta, one must include $p=2$ antibranes, and therefore for the metastability of the antibranes we require $M>24$ units of conifold flux \cite{KPV}.} compensated by an appropriate PSO(8) bundle on D7-branes wrapping a specific divisor in the Calabi-Yau threefold. 
While we will leave a detailed discussion of compensator bundles and their construction for future work \cite{futurebundle}, in this section we provide an overview of the physics of compensator bundles, beginning with the simple example of compensator bundles on $T^2/\bbZ_2$ as a guide.

In that setting, we will derive flux quantization conditions of the form 
\begin{equation}\label{eq:quantization_schematic}
    q + \int_\Sigma F_3 \equiv 0~\mod{2}\, ,
\end{equation}
where $q$ is a bundle datum. To prepare for the more general application of $\mathrm{PSO}(8)$ bundles in Calabi-Yau orientifold compactifications it is worthwhile to think of the quantization conditions in Eq.~\eqref{eq:quantization_schematic}, and their more precise form in \eqref{eq:shifted_flux_quantization_conditions} below, as a variant of ordinary Dirac quantization conditions: instead of the usual ``lassoing'' of F1/D1 worldvolumes around three-cycles, which leads to the ordinary integral flux quantization conditions, one considers open strings and stretched D1-strings, whose endpoints are lassoed around two-cycles inside the worldvolumes of $\mathfrak{so}(8)$ seven-brane stacks. Their worldvolumes are hence lassoed around the basic three-chains $\widetilde{\Sigma}_3$ whose boundary components $\del \widetilde{\Sigma}_3^{(1,2)}$ lie on orientifold planes. An anomalous Aharonov-Bohm phase picked up from the bulk flux can be canceled by another anomalous phase picked up by the boundary charges. 

To be more precise, let $X$ denote the compactification manifold, and $B\coloneqq \pi(X)$ an O3/O7 orientifold thereof, with $\pi$ the orientifold projection. Roughly, one wishes to evaluate Dirac quantization conditions associated with a basis of anti-invariant three-cycles $\Sigma_3$ in $H_3^-(X)$. For every such three-cycle there is a three-chain $\widetilde{\Sigma}_3\subset X$, defined by a fundamental domain for $\pi(\Sigma_3)\equiv \Sigma_3/\mathbb{Z}_2$. Its boundary $\del \widetilde{\Sigma}_3$ is mapped to itself by the orientifold involution, though not necessarily pointwise, and the boundary of the downstairs three-chain $\pi(\widetilde{\Sigma}_3)$ is expected to correspond to a set of two-cycles $\{C_{\Sigma}^{(a)}\}_{a=1}^{k_\Sigma}$ contained in O7-planes.

For every such three-chain we get a quantization condition
\begin{align}\label{eq:orientifold_flux_quantization}
    \int_{\Sigma_3}H_3&+\sum_a \int_{C_{\Sigma}^{(a)}}\omega_V^{(a)}+\#\left(\rm{O3}^{+}/\widetilde{\rm{O}3}^+\text{ on } \Sigma_3\right)=0\mod{2}\, ,\nonumber\\[0.5em]
    \int_{\Sigma_3}F_3&+\sum_a \int_{C_{\Sigma}^{(a)}}\omega_S^{(a)}+\#\left(\widetilde{\rm{O3}}^{-}/\widetilde{\rm{O}3}^+\text{ on } \Sigma_3\right)=0 \mod{2}\, .
\end{align}
The $\omega_{V,S}^{(a)}$ are characteristic classes that will be introduced momentarily. The additional shift from the number of exotic O3-planes on $\Sigma_3$ is the phase picked up from torsional NS-NS/R-R flux localized on the orientifold three-planes \cite{Frey:2002hf,Cascales:2003zp}.

In the remainder of this section, we argue for the natural conjecture that
the conditions \eqref{eq:orientifold_flux_quantization} are the necessary \emph{and} sufficient quantization conditions for $(F_3,H_3)$, given some globally well-defined assignment of torsional flux on O3-planes and $\mathrm{PSO}(8)$ bundles on $\mathfrak{so}(8)$ seven-brane stacks. We leave a full treatment of these quantization conditions for future work, and for now give only enough of an overview to explain the compensator bundles used to construct the vacua presented here. 

\subsection{(P)SO(8) bundles}
We begin by discussing some generalities of SO(8) and PSO(8) bundles. 
The goal is to explain that a PSO(8) bundle has three mod-2 obstruction classes: one for the vector representation, and one for each of the two spinor representations.

\subsubsection{The Lie algebra $\mathfrak{so}(2N)$}
The roots of the adjoint representation of $\mathfrak{so}(2N)$ can be given by $\pm e_i \pm e_j$, with $e_i$ the $i$-th unit vector in $\mathbb{Z}^{N}$, and we denote the sublattice they generate by $D_{N}\subset \mathbb{Z}^{N}$. A standard choice of simple roots is given by
\begin{align}
    \alpha_i&\coloneqq e_i-e_{i+1}\, ,\quad i=1,\ldots,N-1\, ,\\ 
    \alpha_N&\coloneqq  e_{N-1}+e_{N}\, ,
\end{align}
which correspond to the $D_N$ Dynkin diagram.
Their inner products give the Cartan matrix $C_{ij}\coloneqq \frac{2}{||\alpha_i||^2}\langle \alpha_i, \alpha_j \rangle$, i.e., the charge of the $i$-th simple root under the $j$-th Cartan $\mathrm{U}(1)$. A basis for the maximal possible charge lattice, the fundamental weights, is given by
\begin{equation}
    (w_i)_j \coloneqq  (C^{-1})^{ik} (\alpha_{k})_j\, ,
\end{equation}
and takes the form
\begin{align}
    w_i&=e_1+\ldots +e_i\, ,\quad i=1,\ldots, N-2\, ,\\
    w_{N-1}&=\frac{1}{2}(e_1+\ldots+e_{N-1}-e_N)\, ,\\
    w_N&=\frac{1}{2}(e_1+\ldots+e_{N})\, .
\end{align}
The highest weight of a given representation $\mathbf{R}$, expressed in the basis of fundamental weights, is the Dynkin label of $\mathbf{R}$. The highest weights of the most important representations of $\mathfrak{so}(2N)$ are given in Table \ref{tab:so2N_weights}.
\begin{table}[]
    \centering
    \begin{tabular}{c|c|c}
            $\mathbf{R}$     &  Highest weight & Dynkin label \\ \hline
         vector $\mathbf{2N}$& $e_1$  & $w_V\coloneqq w_1=[1,0,\ldots,0]$\\
         adjoint & $e_1+e_2$ & $w_{\rm adj}\coloneqq w_2=[0,1,0,\ldots, 0]$\\
         positive chirality spinor $\mathbf{S}$ & $\frac{1}{2}(e_1+\ldots+e_N)$ & $w_S\coloneqq w_N=[0,\ldots,0,1]$\\
         negative chirality spinor $\mathbf{C}$ &$\frac{1}{2}(e_1+\ldots +e_{N-1}-e_N)$ & $w_C\coloneqq w_{N-1}=[0,\ldots,1,0]$
    \end{tabular}
    \caption{Highest weights of simple representations of $\mathfrak{so}(2N)$.}
    \label{tab:so2N_weights}
\end{table}

Importantly, the roots of $\mathfrak{so}(2N)$ generate an index four sublattice $D_N$ inside the weight lattice $P_N\simeq \mathbb{Z}^N$. For $N$ even, the coset $Z\coloneqq P_N/D_N$ is the Klein group $\mathbb{Z}_2\times \mathbb{Z}_2$, and the two generators $(g_1,g_2)$ can be taken to be the Dynkin labels of the vector and spinor representations $(w_V,w_S)$. On the other hand, for $N$ odd we have $Z= \mathbb{Z}_4$ with generator $g\coloneqq w_V+w_S$, and modulo the root lattice $D_N$ we have $w_V\simeq 2g$, $w_S\simeq -g$, and $w_C\simeq g$.
 
Thus the highest weights of the vector, positive-chirality spinor, and negative-chirality spinor representations cannot be written as integer linear combinations of the roots.
Depending on the representations included in the charged spectrum one gets different global forms of the gauge group. For general $N$ there are three possibilities:
\begin{enumerate}
    \item If all representations have  (highest) weights in the root lattice, the gauge group is $\mathrm{PSO}(2N)=\mathrm{Spin}(2N)/Z$.
    \item If the weights of representations in the spectrum generate $D_N\cup (D_N+w_V)$, the gauge group is $\mathrm{SO}(2N)$.
    \item If these weights generate the entire weight lattice, the gauge group is $\mathrm{Spin}(2N)$.
\end{enumerate}
 If $N$ is even, which will be our main interest, two further important gauge groups are possible. By including only representations in $D_N\cup (D_N+w_S)$ one gets the $\mathrm{Spin}(2N)/\mathbb{Z}_2$ gauge group that appears in type I string theory and its heterotic dual (with $N=16$). And finally, for representations in $D_N\cup (D_N+w_C)$ one gets the parity-conjugate $\mathrm{Spin}(2N)/\mathbb{Z}_2$.

\subsubsection{$\mathrm{PSO}(2N)$ bundles}\label{sec:PSO-bundles}

In compactifying type I or its heterotic dual to lower dimensions one can turn on nontrivial vector bundles over the compactification manifold \cite{Candelas:1985en}. The simplest examples are flat vector bundles on the torus $T^2$ (see e.g. \cite{Borel:1999bx,deBoer:2001wca}). Since the gauge group is actually $\mathrm{Spin}(32)/\mathbb{Z}_2$, one can consider bundles  \emph{without vector structure} \cite{Witten:1997bs}. That is, one considers $\mathrm{PSO}(32)$ bundles that lift to $\mathrm{Spin}(32)/\mathbb{Z}_2$ bundles, but \emph{not} to $\mathrm{SO}(32)$ bundles. This means that the wavefunction of a particle in the vector representation cannot be globally defined on $T^2$, while a particle in the positive chirality spinor representation has a well-defined wavefunction. 

More generally, one can consider $\mathrm{PSO}(2N)$ bundles in which subsets of the $(\mathbf{2N},\mathbf{S},\mathbf{C})$ representations are obstructed. From now on we will assume that $N$ is even. Then, given a $\mathrm{PSO}(2N)$ bundle $V$ on some manifold $M$, one can define three characteristic two-form classes $(\omega_{V},\omega_{S},\omega_{C})$ that are defined mod $2$, and encode the obstruction to a well-defined wavefunction for the three respective representations. For example, $\omega_V\neq 0$ corresponds to a bundle without vector structure. If $\omega_V=0$, we have $\omega_S=\omega_C$, which is equal to the second Stiefel-Whitney class that characterizes the obstruction to the spinor representation. In general we have
\begin{equation}\label{sumof3}
    \omega_V+\omega_S+\omega_C=0\, .
\end{equation}

\subsection{Warmup: compensator bundles on $T^2/\bbZ_2$}\label{sec:T2warmup} 

Before moving on to compensator bundles on orientifolds of Calabi-Yau threefolds, we begin by establishing the existence of compensator bundles in the much simpler context of compactifications on $T^2/\bbZ_2$.

\subsubsection{Setting}
\label{sec:setting}

We consider type IIB on the $T^2/\mathbb{Z}_2$ orientifold, where the orientifold involution acts diagonally as $T^2\ni (x,y)\mapsto (-x,-y)$. To cancel the  R-R charges there are in addition $16$ spacetime-filling D7-branes. We will primarily be interested in the special configuration where the D7-charge is canceled locally by placing four D7-branes on each O7-plane. 

This is equivalent to 
\begin{enumerate}
    \item F-theory on K3 at the $T^4/\mathbb{Z}_2$ orbifold point \cite{Sen:1996vd},
    \item type I/heterotic string theory on $T^2$ with Wilson lines.
\end{enumerate}

In conventions where $x\simeq x+1$, $y\simeq y+1$ there are four orientifold fixed points at
\begin{equation}\label{eq:fixed_point_positions}
    (x,y)\in \left\{(0,0),(1/2,0),(0,1/2),(1/2,1/2)\right\}\,,
\end{equation}
corresponding to the positions of four orientifold seven-planes.

\subsubsection{$\mathrm{PSO}(2N)$ bundles on $T^2$}
\label{sec:T2bundles}
We briefly digress to construct explicit $\mathrm{PSO}(2N)$ bundles on $T^2$. On $T^2$ there is only one independent two-cycle $\Sigma_2$. We will denote by $\eta$ the two-form Poincar\'e dual to a point, which satisfies $\langle \Sigma_2,\eta\rangle=1$. A $\mathrm{PSO}(2N)$ bundle is one of four types:
\begin{enumerate}
    \item $\omega_V=\omega_S=\omega_C=0$: in this case the bundle lifts to a $\mathrm{Spin}(2N)$ bundle.
    \item $\omega_V=\eta$, $\omega_S=0$, $\omega_C=\eta$: the bundle lifts to a $\mathrm{Spin}(2N)/\mathbb{Z}_2$ bundle without vector structure.
    \item $\omega_V=\eta$, $\omega_S=\eta$, $\omega_C=0$: the bundle lifts to a conjugate $\mathrm{Spin}(2N)/\mathbb{Z}_2$ bundle, where now the negative chirality spinor representation is unobstructed. This case is conjugate to item (2) above.
    \item $\omega_V=0$, $\omega_S=\eta$, $\omega_C=\eta$: the bundle lifts to an $\mathrm{SO}(2N)$ bundle.
\end{enumerate}
We will construct bundles $(E_0,E_s,E_c,E_v)$ with the above obstruction classes in what follows.

\subsubsection{$\mathrm{PSO}(8)$ bundles in type IIB and triality}
We return to type IIB on the $T^2/\mathbb{Z}_2$ orientifold. The four seven-brane stacks each have gauge algebra $\mathfrak{so}(8)$, but the global form of the gauge group will be important for us. It is most easily obtained via duality to the $E_8\times E_8$ heterotic string on $T^2$. Under the breaking
\begin{equation}
    \mathfrak{e}_8\longrightarrow \mathfrak{so}(8)\oplus \mathfrak{so}(8) \, ,
\end{equation}
the adjoint representation decomposes as
\begin{equation}
    \mathbf{248}\longrightarrow (\mathbf{28},1)\oplus (1,\mathbf{28}) \oplus (\mathbf{8}_v,\mathbf{8}_v)\oplus (\mathbf{8}_s,\mathbf{8}_s)\oplus (\mathbf{8}_c,\mathbf{8}_c)\, .
\end{equation}
The representations in the decomposition correspond to strings in the type IIB description attached to a pair of seven-brane stacks \cite{Imamura:1998br,Garcia-Etxebarria:2005tdr}: the two adjoint representations are fundamental open strings starting and ending on either of the two seven-brane stacks; the bi-vector representation corresponds to open strings stretched between the pair of seven-brane stacks; and the bi-spinor representations are D1-strings and $(1,1)$-strings stretched between the pair \cite{Imamura:1998br,Grassi:2018wfy}. The other $\mathfrak{e}_8$-factor gets Higgsed into two further $\mathfrak{so}(8)$ seven-brane stacks. Of course there is nothing special about pairing the four $\mathfrak{so}(8)$ stacks into two particular pairs, and thus we get stretched string states with endpoints in the eight-dimensional $\mathfrak{so}(8)$-representations for all pairs of stacks \cite{Guralnik:2001jh}.

Focusing on a single seven-brane stack, the spectrum of charged string endpoints thus includes the vector and both spinor representations, and therefore the gauge group is the full $\mathrm{Spin}(8)$. But, including all four gauge group factors, the global form of the gauge group is reduced because the stretched string states are charged under pairs of gauge group factors. One gets \cite{Guralnik:2001jh}
\begin{equation}
    \frac{\mathrm{Spin}(8)^4}{(\mathbb{Z}_2\times \mathbb{Z}_2)_{\mathrm{diag}}}\, .
\end{equation}
In other words, upon compactifying further, and turning on a gauge bundle on only a single seven-brane stack, the bundle has to be a genuine $\mathrm{Spin}(8)$ bundle. But, if all four factors carry a nontrivial gauge bundle, nonzero obstruction classes for the four $\mathrm{PSO}(8)$ bundles $(\omega_V^{(i)},\omega_S^{(i)},\omega_C^{(i)})$, $i=1,2,3,4$, are perfectly consistent as long as the total Aharonov-Bohm phases picked up by stretched string states vanish. This is equivalent to the conditions
\begin{equation}\label{eq:wavefunction_consistency}
    \omega_V^{(i)}=\omega_V^{(j)}\, ,\quad \omega_S^{(i)}=\omega_S^{(j)}\, ,\quad \omega_C^{(i)}=\omega_C^{(j)}\, ,\quad \forall i,j=1,2,3,4 .
\end{equation}
These conditions hold as long as the stretched strings pick up no further phase. As we will see below, the Abelian gauge fields \eqref{eq:U1_4_fields} allow an odd three-form flux to supply such a phase, which relaxes \eqref{eq:wavefunction_consistency} to a weaker constraint.

The ten-dimensional S-duality group $\sltz$, taken modulo two, is just the symmetric group $S_3$ that permutes the basic stretched $(1,0)$, $(0,1)$ and $(1,1)$-strings, and therefore acts by triality on the $\mathfrak{so}(8)$ gauge factors. In particular, it permutes the three mod two obstruction classes $(\omega_V,\omega_S,\omega_C)$. So modulo duality there is only one nonzero obstruction class.
The bundles we presented in \S\ref{sec:T2bundles}, not only their obstruction classes, are mapped into each other by triality. Indeed, for $N=4$, the unbroken gauge algebras match
\begin{equation}
    \mathfrak{so}(3)\oplus \mathfrak{so}(3)=\mathfrak{so}(4)\, .
\end{equation}

More general configurations are possible,  however, because the eight-dimensional effective theory has four additional Abelian gauge fields,
\begin{equation}
    \label{eq:U1_4_fields}\left(A^{(1)},A^{(2)},A^{(3)},A^{(4)}\right)=\frac{1}{2}\left(\int_{S^{1}_{(x)}}B_2,\int_{S^{1}_{(y)}}B_2,\int_{S^{1}_{(x)}}C_2,\int_{S^{1}_{(y)}}C_2\right)\, ,
\end{equation}
from dimensionally reducing the ten-dimensional two-forms $(B_2,C_2)$ on the two circles $S^1_{(x,y)}\subset T^2$.\footnote{The factor of $\frac{1}{2}$ in their normalization is chosen so that the smallest electric charges from strings stretched between seven-brane stacks are $\pm1$.} 

The smallest $\mathrm{U}(1)^4$ charges arise  
from the strings stretched between pairs of seven-brane gauge groups, but these are of course also charged under the 
non-Abelian gauge group factors. In contrast, the states charged only under the $\mathrm{U}(1)^4$ gauge group factors arise from $(p,q)$-strings that wrap full $S^1$s inside the $T^2$, and their $\mathrm{U}(1)$ charges are thus even in the normalization \eqref{eq:U1_4_fields}. That is, the full eight-dimensional gauge group is really \cite{Guralnik:2001jh,Cvetic:2023pgm}
\begin{equation}
    \frac{\mathrm{Spin}(8)^4\times \mathrm{U}(1)^4}{Z}\, ,\quad Z\simeq (\mathbb{Z}_2)^6\, .
\end{equation}

The central subgroup $Z$ is defined as follows: let $\tilde{Z}\simeq (\mathbb{Z}_2)^{12}$ denote the subgroup of $\mathrm{Spin}(8)^4\times \mathrm{U}(1)^4$, where the first four factors are the four central $\mathbb{Z}_2\subset \mathrm{Spin}(8)$ factors (in the ordering \eqref{eq:fixed_point_positions}) that act trivially on the spinor representation, the second four $\mathbb{Z}_2$ factors are the four central $\mathbb{Z}_2\subset \mathrm{Spin}(8)$ factors  that act trivially on the vector representation, and the final four $\mathbb{Z}_2$ factors are generated by the $(-1)\in \mathrm{U}(1)$ phases of the four $\mathrm{U}(1)$ group factors. The group $\tilde{Z}$ hence 
acts nontrivially at most on the stretched string states (the only ones that can carry odd $\mathrm{U}(1)$ charges). $Z$ is its subgroup that acts trivially on those states as well, i.e., the set of $(q_1,\ldots, q_{12})\in (\mathbb{Z}_2)^{12}$ subject to
\begin{align}\label{eq:Z2^6_center}
    &0=q_1+q_2+q_3+q_4\, ,\quad q_9=q_1+q_2\, ,\quad q_{10}=q_1+q_3\, ,\nonumber\\
    &0=q_5+q_6+q_7+q_8\, ,\quad q_{11}=q_5+q_6\, ,\quad q_{12}=q_5+q_7\, .
\end{align}

Therefore, the most general consistent  
bundle on $T^2$ is obtained by choosing any three of the four $\mathrm{PSO}(8)$ bundles arbitrarily,  
while the obstruction classes $(\omega_V,\omega_S,\omega_C)\simeq (q_4,q_8,q_4+q_8)\eta$ of the fourth bundle are fixed by those of the other three.
This finally determines \emph{shifted} flux quantization conditions\footnote{The R-R flux quantization condition was obtained in \cite{Garcia-Etxebarria:2005tdr}.}
\begin{equation}\label{eq:shifted_flux_quantization_conditions}
    \begin{pmatrix}
    q_9+\int_{T^2\times S^1_{(x)}}H_3\\
    q_{10}+\int_{T^2\times S^1_{(y)}}H_3\\
    q_{11}+\int_{T^2\times S^1_{(x)}}F_3\\
    q_{12}+\int_{T^2\times S^1_{(y)}}F_3
    \end{pmatrix}=0\mod{2}\, .
\end{equation}

This means that for trivial gauge bundles the three-form field strengths satisfy \emph{even integer} quantization conditions, but --- in this example\footnote{In the Calabi-Yau orientifold case, we will find that many but not all choices of flux can be compensated.} 
--- for absolutely any  
choice of integrally quantized three-form fluxes one can choose an appropriate set of $\mathrm{PSO}(8)$ bundles on the four seven-brane stacks 
to compensate for 
the failure to satisfy the Dirac quantization conditions.

\subsubsection{Building explicit bundles}
We conclude by constructing examples of flat  
bundles $(E_0,E_s,E_c,E_v)$ on $T^2$ that realize the cases introduced in \S\ref{sec:T2bundles}. We let $E_0$ be the trivial bundle. We define $E_s$ as in \cite{Witten:1997bs} by choosing $\mathrm{SO}(2N)$-valued holonomies $(U_s,V_s)$ around the two circles of the torus, with
\begin{equation}\label{eq:holonomies_s}
    U_s\coloneqq \begin{pmatrix}
        \id_N & 0\\
        0 & -\id_N
    \end{pmatrix}\, ,\quad V_s\coloneqq \begin{pmatrix}
        0 & \id_N\\
        -\id_N & 0
    \end{pmatrix}\, .
\end{equation}
These \emph{anti-commute}, $U_s\cdot V_s = - V_s \cdot U_s$, so they do not define a valid $\mathrm{SO}(2N)$ vector bundle. Indeed, the wavefunction of a charged particle in the vector representation picks up an Aharonov-Bohm phase 
\begin{equation}
    [U_s,V_s]_{m}\coloneqq U_s\cdot V_s \cdot (U_s)^{-1}\cdot (V_s)^{-1}=-1\, .
\end{equation}
However, under $\pi:\, \mathrm{SO}(2N)\rightarrow \mathrm{PSO}(2N)$, $\pi(-\id)=\id$, and thus the holonomies \eqref{eq:holonomies_s} do define a valid $\mathrm{PSO}(2N)$ bundle. In order to define a valid $\mathrm{Spin}(2N)/\mathbb{Z}_2$ bundle the multiplicative commutator of an appropriate spin lift of $(U_s,V_s)$ must be trivial after projecting to $\mathrm{Spin}(2N)/\mathbb{Z}_2$. We will denote the spin lifts by $(\tilde{U}_s,\tilde{V}_s)$, which we construct explicitly as follows. 

First, as $N$ is even we can decompose both $U_s$ and $V_s$ into $N/2$ $\mathrm{SO}(4)$ matrices
\begin{equation}
    u=\mathrm{diag}(+1,+1,-1,-1)\, ,\quad v=\begin{pmatrix}
        0 & 0 & 1 & 0\\
        0 & 0 & 0 & 1\\
        -1 & 0 & 0 & 0\\
        0 & -1 & 0 & 0
    \end{pmatrix}\, .
\end{equation}
That is, $u$ is a $\pi$ rotation in the $(3,4)$-plane, and $v$ is a combination of a $\pi/2$ rotation in the $(1,3)$-plane and another $\pi/2$ rotation in the $(2,4)$-plane. We will construct a spin lift by using the four-dimensional Euclidean Clifford matrices
\begin{equation}
    \gamma^\mu=\begin{pmatrix}
        0 & \sigma^\mu\\
        -\bar{\sigma}^\mu & 0
    \end{pmatrix}\, ,\quad \sigma^\mu\coloneqq (\sigma_i,-i\id_2)\, ,\quad \bar{\sigma}^\mu\coloneqq (-\sigma_i,-i\id_2)\, ,
\end{equation}
and use the usual spinor representation $\Sigma^{\mu\nu}\coloneqq \frac{i}{4}[\gamma^\mu,\gamma^\nu]$. We then get $\tilde{u}=\exp(-i\pi \Sigma^{34})$, and $\tilde{v}=\exp\left(-i\pi/2 \cdot (\Sigma^{13}+\Sigma^{24})\right)$, explicitly
\begin{equation}
    \tilde{u}=\begin{pmatrix}
        i\sigma_3 &0\\
        0 & -i\sigma_3
    \end{pmatrix}\, ,\quad \tilde{v}=\begin{pmatrix}
        \id_2 & 0\\
        0 & -i\sigma_2
    \end{pmatrix}\, ,
\end{equation}
which satisfy
\begin{equation}
    [\tilde{u},\tilde{v}]_m=\begin{pmatrix}
        \id_2 & 0\\
        0 & -\id_2
    \end{pmatrix}\equiv \gamma_*^{(4)}\, .
\end{equation}
As the holonomies \eqref{eq:holonomies_s} are just $N/2$ commuting copies of the above rotations, we find that likewise $[\tilde{U}_s,\tilde{V}_s]_m=\gamma_*$, with $\gamma_*$ the $\mathrm{Spin}(2N)$ chirality matrix. Consequently, the positive chirality spinor representation is compatible with the flat bundle, while the negative chirality spinor is not, and the $\mathrm{PSO}(2N)$ bundle lifts to a $\mathrm{Spin}(2N)/\mathbb{Z}_2$ bundle.

Next, the bundle $E_c$ needs to be a parity-conjugate $\mathrm{Spin}(2N)/\mathbb{Z}_2$ bundle, which is immediately obtained by conjugating \eqref{eq:holonomies_s} by a parity transformation in any one of the $4\times 4$ blocks, e.g.,
\begin{equation}
    u'=u\, ,\quad v'=\begin{pmatrix}
        0 & \sigma_3\\
        -\sigma_3 & 0
    \end{pmatrix}\, .
\end{equation}
In other words, we consider instead a rotation by $-\pi/2$ in the (2,4)-plane. This gives
\begin{equation}
    \tilde{u}'=\tilde{u}\, ,\quad \tilde{v}'=\begin{pmatrix}
        -i\sigma_2 & 0\\
        0 & \id_2
    \end{pmatrix}\, ,
\end{equation}
and hence $[\tilde{u}',\tilde{v}']_m=-\gamma^{(4)}_*$. The spin lift $(\tilde{U}_c,\tilde{V}_c)$ then satisfies
\begin{equation}
    [\tilde{U}_c,\tilde{V}_c]_m=-\gamma_*\, ,
\end{equation}
so the vector bundle indeed lifts to a conjugate $\mathrm{Spin}(2N)/\mathbb{Z}_2$ bundle.

Finally, we need to construct a genuine $\mathrm{SO}(2N)$ vector bundle $E_v$, for which we choose
\begin{equation}
    U_v = (\sigma_3)^{\oplus N}\, ,\quad V_v=(\id_2)^{\oplus N-1}\oplus (-\id_2)\, .
\end{equation}
These satisfy $[U_v,V_v]_m=\id$, and so indeed define an $\mathrm{SO}(2N)$ bundle. Since $N$ is even we can view $U_v$ as $N/2$ $\pi$-rotations in the $(2,4)\, , \ldots, (2N-2,2N)$-planes, while $V_v$ is a $\pi$-rotation in the $(2N-1,2N)$-plane. These lift to
\begin{equation}
    \tilde{U}_v=(-1)^{\frac{N}{2}}\gamma_2\cdot \gamma_4\cdots \gamma_{2N-2}\cdot \gamma_{2N}\, ,\quad \tilde{V}_v=-\gamma_{2N-1}\cdot \gamma_{2N}\, ,
\end{equation}
which satisfy $[\tilde{U}_v,\tilde{V}_v]_m=-\id$. The bundle $E_v$ is therefore incompatible with either of the spinor representations.

Our four bundles leave different subalgebras of $\mathfrak{so}(2N)$ unbroken. The trivial bundle $E_0$ of course has unbroken gauge algebra $\mathfrak{so}(2N)$, while the two conjugate bundles $E_{s,c}$ leave $\mathfrak{so}(N)$ unbroken. Finally, $E_v$ breaks the gauge algebra down to $\mathfrak{so}(N-1)\oplus \mathfrak{so}(N-1)$. In heterotic/type I compactifications, for $N=16$, only $E_{0}$ and $E_s$ are consistent, but our main interest will lie in the setting of \S\ref{sec:setting}.

\subsection{Compensator bundles on a Calabi-Yau orientifold}\label{sec:compcy}

Thus far, we have explained how to construct flat compensator bundles on orientifolds of tori. 
In order to compensate the odd flux anomalies that will arise as we build candidate de Sitter vacua, we must now 
generalize the compensation mechanism to bundles on seven-brane stacks wrapping curved divisors in orientifolds of Calabi-Yau threefolds.  The necessary bundles will turn out to be non-Abelian, with nonvanishing curvature and D3-brane charge.
  
We defer a comprehensive study of compensator bundles to future work and limit ourselves here to explaining the mechanism for one particular divisor, which suffices for all the examples of \S\ref{sec:examples}.

Consider an O7-plane and four D7-branes wrapping a simply-connected divisor $D_0 \subset X$, with $X$ a Calabi-Yau threefold.
To describe the specific $D_0$ of interest, we begin with a double cover $H$ of the Hirzebruch surface $\mathbb{F}_1$.  Resolving the two singular points of $H$ into chains of rational curves, and blowing up additional points that depend on the chamber in the extended K\"ahler cone of $X$,  
we reach a smooth surface $D_0$.  One has $h^{2,0}(D_0)=5$, and thus $\chi(\mathcal{O}_{D_0})=6$, regardless of the blowups.

Let $(\omega_V,\omega_S,\omega_C)$ be the obstruction classes of a bundle on $D_0$. The geometry of $D_0$ dictates two important properties of such a bundle.
First, a compensator bundle on $D_0$ must have nonzero curvature, because every flat bundle on a simply-connected surface is trivial.
Second, a compensator bundle on $D_0$ must be non-Abelian. 

To understand the non-Abelian condition, we observe that the quantization conditions \eqref{eq:orientifold_flux_quantization} involve the obstruction classes on two-cycles $C$ in which a three-chain $\Gamma$ ends on an O7-plane. 
For $\Gamma$ ending only on $D_0$, the two-cycle $C$ is trivial in $X$.
Now we define a three-cycle $\Sigma_C := \Gamma - \mathcal{I}\Gamma$ in $X$, with $\mathcal{I}$ the orientifold involution.  Then, in the absence of exotic O3-planes,
the conditions
\eqref{eq:orientifold_flux_quantization} applied to $\Gamma$ are
\begin{equation}\label{eq:D0_conditions}
\int_{\Sigma_C} H_3 = \int_{C}\omega_V\,\,\bmod2
,\qquad \int_{\Sigma_C} F_3 = \int_{C}\omega_S\,\,\bmod 2\,.
\end{equation}
Thus, odd three-form flux on $\Sigma_C$ requires an obstruction class that is likewise odd on $C$.

An Abelian bundle, i.e.~one whose transition functions can be chosen in a maximal torus of PSO(8), cannot provide an obstruction class that is odd on $C$.
Its obstruction classes are obtained from the class of its gauge flux $\mathcal{F} \in H^2(D_0,\mathbb{Z})$, reduced mod 2.
Supersymmetry requires $\mathcal{F}$ to be of type $(1,1)$. 
Because $h^{2,0}(D_0)\neq 0$, not every class in $H^2(D_0,\mathbb{Z})$ is of type $(1,1)$, and
for generic complex structure, the only such classes on $D_0$ are those restricted from $X$.
However, a class restricted from $X$ integrates to zero over any two-cycle that is trivial in $X$.  Thus, Abelian bundles cannot compensate odd three-form flux on $\Sigma_C$, except possibly at special loci in complex structure moduli space.

A non-Abelian bundle can evade this conclusion:
its obstruction classes need not arise from any two-form, 
and are instead discrete data of the bundle, as illustrated by the flat bundles of \S\ref{sec:T2warmup}.

For $C$ a two-sphere the obstruction classes represent the class in $\pi_1(\mathrm{PSO}(8))=\mathbb{Z}_2\times\mathbb{Z}_2$ of the bundle's transition function across the equator. Supersymmetry does not constrain these classes to be even, although it does require the bundle to be holomorphic.

Now we turn to identifying the obstruction classes required to compensate a given flux. 
We have seen that the two-cycles of $D_0$ that are trivial in $X$ play a key role.
To represent these cycles, we take $\Lambda \subset H^2(D_0,\mathbb{Z})$ to be the image of the restriction map from $H^2(X,\mathbb{Z})$, and we define $\Lambda^\perp$ to be the orthogonal complement of $\Lambda$ with respect to the intersection form.  Then $\Lambda^\perp$ is the lattice of two-cycles of $D_0$ that are trivial in $X$.
In our example, it happens that
$\Lambda^\perp$ has rank 23.

To each two-cycle $C \in \Lambda^\perp$ we have associated a three-cycle $\Sigma_C = \Gamma - \mathcal{I}\Gamma$,
where $\Gamma$ is a three-chain bounded by $C$. 
Working with classes mod 2, we obtain a map
\begin{equation}
\mu: \Lambda^\perp \bmod 2 \longrightarrow H_3(X,\mathbb{Z}_2),\qquad C \mapsto \Sigma_C\,.
\end{equation}  The map $\mu$ 
preserves intersection numbers and 
does not depend on the choice of $\Gamma$.
To see the latter property, we use that $h^{2,1}_+=0$, which implies that the orientifold involution $\mathcal{I}$ acts as $(-1)$ on $H_3(X)$.
Two choices of $\Gamma$ differ by some closed three-chain $Z$, and $Z-\mathcal{I}Z=0$ mod 2.

We will now argue for the following natural conjecture: a bundle whose obstruction classes $\omega_V$ and $\omega_S$ lie in $\Lambda^\perp$ mod 2 compensates exactly the fluxes that obey 
\begin{equation}\label{eq:flux_qu_conjecture}
[H_3] = \mu(\omega_V)\,,\qquad [F_3] = \mu(\omega_S)\,,
\end{equation}
where $[H_3]$ and $[F_3]$ are the classes in $H_3(X,\mathbb{Z}_2)$ that are Poincar\'e dual to $H_3$ and $F_3$ mod 2.
The reason that we restrict to obstruction classes in $\Lambda^\perp$ mod 2 will be explained  in \S\ref{sec:compD0}.

For every two-cycle $C \in \Lambda^\perp$,
\begin{equation}\label{eq:flux_qu_proven_version}
\int_{\Sigma_C} H_3 = \int_C \omega_V = \mu(\omega_V) \cdot \Sigma_C~~\bmod 2\,,
\end{equation}
where the dot denotes the intersection pairing in $X$, and we have used the fact that $\mu$ preserves intersection numbers mod 2.  A corresponding result holds with $F_3$ and $\omega_S$ in place of $H_3$ and $\omega_V$.

Thus far we have considered three-chains $\Gamma$ that end only on $D_0$, but now we turn to three-cycles that arise from three-chains that also end on other O7-planes.  We take the D7-branes on the other O7-planes to carry trivial bundles, so that only $D_0$ contributes to \eqref{eq:orientifold_flux_quantization},
and we assume that none of the O3-planes is exotic. This suggests that \eqref{eq:flux_qu_proven_version} ought to generalize to \eqref{eq:flux_qu_conjecture}.

Equipped with \eqref{eq:flux_qu_conjecture}, we can determine which fluxes can be compensated on $D_0$,
and which obstruction classes a compensating bundle must have.
To do so, we let $r$ denote the unique nonzero class in $\Lambda^\perp$ mod 2 whose intersection number with every class in  $\Lambda^\perp$ is even. We find that $\mu$ is one-to-one, and that the image of $\mu$ consists of the classes in $H_3(X,\mathbb{Z}_2)$ that have even intersection number with $\mu(r)$. 
Obstruction classes in $\Lambda^\perp$ mod 2 obeying \eqref{eq:flux_qu_conjecture} therefore exist precisely when
\begin{equation}\label{precise}
\int_{\mu(r)} H_3 = \int_{\mu(r)} F_3  = 0~~\bmod 2\,.
\end{equation}  
Half of the possible classes $[H_3]$, and half of the possible classes $[F_3]$, obey \eqref{precise}, and so can in principle be compensated by a bundle on $D_0$ alone.
 
For fluxes obeying \eqref{precise}, the bundle must have the obstruction classes
\begin{equation}\label{theclasses} 
\omega_V = \mu^{-1}([H_3])\,, \qquad \omega_S = \mu^{-1}([F_3])\,, \qquad \omega_C = \omega_V + \omega_S\,,
\end{equation} where the third equality follows from \eqref{sumof3}.
One can construct explicit 
bundles on 
$D_0$ that carry the obstruction classes 
\eqref{theclasses} whenever $\int_X H_3 \wedge F_3$ is even, with potential rare exceptions noted in \S\ref{sec:compD0} \cite{futurebundle}.

The form of the conditions \eqref{eq:D0_conditions} and the relation \eqref{eq:flux_qu_conjecture} do not depend on the details of $D_0$.  However, the rank of $\Lambda^\perp$ and the existence of the class $r$ do.  A comprehensive treatment of compensator bundles, including constructions on other divisors, is an important subject that we defer to future work.

\section{An Effective Field Theory for KKLT}\label{sec:eft}

In this section, we introduce the effective field theory (EFT) for the closed string moduli employed throughout this work. As described above, we will turn on compensator bundles to enable us to work with flux vectors with odd flux quanta; however, the presence of these bundles does not affect the closed string sector, and so in this section we do not need to consider  
the effects of bundles.

We work in type IIB compactifications on Calabi-Yau orientifolds with O3/O7-planes. Let $(X, \widetilde{X})$ be a pair of mirror dual Calabi-Yau threefolds obtained from fine, regular, star triangulations (FRSTs) of a polar dual pair of four-dimensional reflexive polytopes $(\Delta^\circ,\Delta)$ from the Kreuzer-Skarke list \cite{Kreuzer:2000xy}. 
We obtain an O3/O7 orientifold $X/\mathcal{I}$ from a holomorphic and isometric involution $\mathcal{I}:\, X\rightarrow X$ of $X$ acting on the holomorphic three-form as $\Omega\mapsto-\Omega$.
The cohomology groups $H^{p,q}(X)$ split into even and odd eigenspaces $H_{\pm}^{p,q}(X)$ under the orientifold action.
In our explicit models, we restrict to orientifolds with $h^{1,1}_-=h^{2,1}_+=0$. In these setups, the surviving complex scalars $\Phi^A$ are the K\"ahler moduli $T_i$, $i=1,\ldots ,h^{1,1}$; the complex structure moduli $z^a$, $a=1,\ldots,h^{2,1}$; and the axiodilaton $\tau=C_0+\I\, \mathrm{e}^{-\phi}$: see \cite{Grimm:2004uq}.

We follow in broad strokes the leading order supersymmetric EFT that was originally introduced in \cite{Demirtas:2021nlu,McAllister:2024lnt}, together with the contribution of the anti-D3-brane \cite{McAllister:2024lnt}. However, we correct that EFT in three ways:
\begin{enumerate}
    \item We incorporate a mixed axiodilaton-K\"ahler modulus term in the K\"ahler metric on moduli space originating from the axiodilaton dependence of $\alpha'$-corrected divisor volumes, which was erroneously neglected in \cite{McAllister:2024lnt}.
    \item We will see below that the EFT depends on the volumes of certain divisors. When treated correctly, the relevant volumes are those on the \textit{orientifold} $B$, rather than those on the Calabi-Yau $X$ itself \cite{Kerstan:2012cy}. 
    The formulas in \cite{McAllister:2024lnt} are self-consistent if interpreted as measuring volumes on the orientifold, but some of the computations in \cite{McAllister:2024lnt} instead used the volumes computed in $X$. Here we correctly use orientifold volumes throughout.
    \item Similarly, we select fluxes such that, on the orientifold $B$, we have a single anti-D3-brane. Such flux choices nevertheless have two antibranes on the Calabi-Yau $X$: the antibrane on $B$ and its image under the orientifold involution. In \cite{McAllister:2024lnt} we only included the single antibrane on the orientifold, which rendered the uplift term used there too small by a factor of two.
\end{enumerate}

In this section, we only collect the relevant definitions, referring to \cite{McAllister:2025qwq} and Appendix~\ref{app:Dnew} for a detailed review. Following KKLT \cite{KKLT}, we are interested in computing the full potential
\begin{equation}\label{eq:Vtot}
    V = V_F + V_{\mathrm{up}}\, ,
\end{equation}
where $V_F$ is the $F$-term scalar potential of the four-dimensional $\mathcal{N}=1$ EFT
\begin{equation}\label{eq:VF}
    V_{F}(\Phi,\overline{\Phi})=\mathrm{e}^{\calK}\left (\mathcal{K}^{A\bar{B}} \, D_{A}W\, D_{\bar{B}}\overline{W}-3|W|^2\right )\; , \quad D_{A} W = \partial_A W+(\partial_{A}\calK)\, W\, ,
\end{equation}
in terms of the K\"ahler metric
\begin{equation}\label{eq:Kahlermetric}
	\mathcal{K}_{A\bar{B}} = \dfrac{\partial}{\partial \Phi^{A}}\dfrac{\partial}{\partial \bar{\Phi}^{\bar{B}}}\, \mathcal{K}(\Phi,\bar{\Phi})\, .
\end{equation}
The uplift potential $V_{\mathrm{up}}$ in \eqref{eq:Vtot} is the contribution from the anti-D3-brane at the tip of a warped throat, which we introduce at the end of this section, cf.~\eqref{eq:Vup}.

\subsection{The leading-order supersymmetric EFT}

For a basis  $\{\omega_i\}_{i=1}^{h^{1,1}(X)}$
of $H^2(X,\mathbb{Z})$, we define the triple intersection form on $X$ as
\begin{equation}
    \kappa_{ijk}= \int_X \omega_i\wedge \omega_j\wedge \omega_k\, .
\end{equation}
Moreover, we denote the string-frame K\"ahler class $J$ of $X$ as
\begin{equation}\label{eq:KahlerFormX}
    J=\sum_{i=1}^{h^{1,1}}\, t^i\,\omega_i\, ,
\end{equation}
where the K\"ahler parameters $\{t^i\}_{i=1}^{h^{1,1}(X)}$ parametrize the K\"ahler cone $\mathcal{K}_X\subset H^{1,1}(X,\mathbb{R})$ of $X$.
In terms of this data, the classical string-frame volume of $X$ can be written as
\begin{equation}\label{eq:Vst}
    \calV^{(0)} = \frac{1}{6}\k_{ijk}t^it^jt^k\,.
\end{equation}
The leading order definition for the K\"ahler coordinates is
\begin{align}\label{eq:Ti}
    T_i  = \mathrm{e}^{-\phi}\, \mathcal{T}_i+\I\int_X C_4\wedge \omega_i\,,
\end{align}
in terms of the corrected string-frame divisor volume
\begin{equation}\label{eq:ReTi}
    \mathcal{T}_i = \mathcal{T}^{\mathrm{tree}}_i+\delta\mathcal{T}_i^{(\alpha')^2}+\delta\mathcal{T}_i^{\mathrm{WSI}} \, .
\end{equation}
Here, the geometric divisor volumes are defined as
\begin{equation}
    \mathcal{T}^{\mathrm{tree}}_i = \frac{1}{2}\int_X\, \omega_i\wedge J\wedge J  = \frac{1}{2}\kappa_{ijk}t^jt^k\, ,
\end{equation}
while the $\alpha'$ corrections are given by \cite{Cecotti:1988qn,Robles-Llana:2006hby,Robles-Llana:2007bbv,Baume:2019sry,Marchesano:2019ifh}
\begin{equation}\label{eq:dTcorr}
    \delta\mathcal{T}_i^{(\alpha')^2}=-\frac{\chi(D_i)}{24} \; , \quad \delta\mathcal{T}_i^{\mathrm{WSI}}  = \frac{1}{(2\pi)^2}\sum_{\mathbf{q}\in \mathcal{M}(X)}q_i\, \mathscr{N}_{\mathbf{q}} \,\mathrm{Li}_2\Bigl((-1)^{\mathbf{\gamma}\cdot \mathbf{q}}\mathrm{e}^{-2\pi \mathbf{q}\cdot \mathbf{t}}\Bigr)\, ,
\end{equation}
where $\gamma^i/2$ is the class of the ten-dimensional B-field. The correction $\delta\mathcal{T}_i^{(\alpha')^2}$ can be understood as $(\alpha')^2$ corrections to the DBI action for a D$p$-brane 
\cite{Bachas:1999um}.
The worldsheet instanton (WSI) corrections are encoded in terms of Gopakumar-Vafa (GV) invariants $\mathscr{N}_{\mathbf{q}}$ \cite{Gopakumar:1998ii,Gopakumar:1998jq} and effective curve classes $\mathbf{q}$ in the Mori cone $\mathcal{M}(X) \subset H_{2}(X,\mathbb{R})$ corresponding to the cone dual to $\mathcal{K}_X$.

Next, we introduce the leading order K\"ahler potential as
\begin{align}\label{eq:Kahlerpotential}
    \mathcal{K}= &\,\,\mathcal{K}_{\mathrm{tree}} + \mathcal{K}_{(\alpha')^3} + \mathcal{K}_{\mathrm{WSI}}\, \\
    = & -2\log\Bigl(2^{3/2}\mathrm{e}^{-3\phi/2}\mathcal{V} \Bigr) -\log\bigl(-\I\left(\tau-\bar{\tau}\right)\bigr) - \log\Bigl(\I\int_{X}\, \Omega(z^a)\wedge\overline{\Omega}({\bar z}^a )\Bigr)\,, \nonumber
\end{align}
where the $(\alpha')^3$ and worldsheet instanton terms enter through the $\alpha'$-corrected volume $\mathcal{V}$ in string frame \cite{Grisaru:1986kw,Gross:1986iv,Dine:1986zy,Dine:1987bq,Antoniadis:1997eg,Becker:2002nn,Grimm:2007xm},
\begin{align}\label{eq:Vol}
    \mathcal{V} & =  \frac{1}{6}\kappa_{ijk}t^it^jt^k-\frac{\zeta(3)\chi(X)}{4(2\pi)^3}\nonumber\\[0.3em]
    &\quad +\frac{1}{2(2\pi)^3}\sum_{\mathbf{q}\in \mathcal{M}(X)}\, \mathscr{N}_{\mathbf{q}}\,\Biggl( \mathrm{Li}_3\Bigl((-1)^{\mathbf{\gamma}\cdot \mathbf{q}}\mathrm{e}^{-2\pi \mathbf{q}\cdot \mathbf{t}}\Bigr)+ 2\pi \mathbf{q}\cdot \mathbf{t}\,\,\mathrm{Li}_2\Bigl((-1)^{\mathbf{\gamma}\cdot \mathbf{q}}\mathrm{e}^{-2\pi \mathbf{q} \cdot \mathbf{t}}\Bigr)\Biggr)\,. 
\end{align}
This expression is leading order in the string coupling $g_s$, but includes all orders in $\alpha'$ at string tree level.
The K\"ahler potential for the complex structure moduli can be expressed in terms of the mirror Calabi-Yau volume $\widetilde{\calV}$ and the period vector $\vec{\Pi}$ as
\begin{equation}\label{eq:Vtilde}
    \widetilde{\calV} = \dfrac{\I}{8}\int_{X}\Om\wedge\Ombar = -\dfrac{\I}{8}\vec{\Pi}^\dagger\cdot\Sigma\cdot\vec{\Pi}\; ,\quad \Sigma = \left (\begin{array}{cc}
        0 & \mathds{1} \\
        -\mathds{1} & 0
    \end{array}\right )\,.
\end{equation}
We compute $\vec{\Pi}$ near a large complex structure (LCS) patch as \cite{Hosono:1994av}
\begin{equation}\label{eq:PiLCS}  
    \vec{\Pi}(z^a)=\left (\begin{array}{c} 
        \frac{1}{6} \widetilde{\kappa}_{abc}\, z^a z^b z^c + \tfrac{\tilde{c}_a}{24} z^a+ \tfrac{\mathrm{i} \,\zeta(3)\, \chi(\widetilde{X})}{(2\pi)^3}  + (2-z^a \partial_{z^a})F_{\mathrm{inst}}\\[0.75em]
        -\frac{1}{2}\widetilde{\kappa}_{abc} z^b z^c + \tilde{a}_{ab} z^b + \tfrac{\tilde{c}_a}{24}  +\partial_{z^a}F_{\mathrm{inst}}  \\[0.3em]
        1 \\ 
        z^{a} 
    \end{array}\right )\, ,
\end{equation} 
where
\begin{equation}
    F_{\mathrm{inst}}(z^a) =-\frac{1}{(2\pi \I)^3}\sum_{\tilde{\mathbf{q}}\in \mathcal{M}(\widetilde{X})}\, \mathscr{N}_{\tilde{\mathbf{q}}}\,  \mathrm{Li}_3\Bigl(\mathrm{e}^{2\pi \I\,\tilde{\mathbf{q}}\cdot \mathbf{z}}\Bigr) \, ,
\end{equation}
in terms of the GV invariants $\mathscr{N}_{\tilde{\mathbf{q}}}$ of the mirror threefold $\widetilde{X}$.
We have introduced the triple intersection numbers $\widetilde{\kappa}_{abc}$ of the mirror threefold $\widetilde{X}$ in a basis $\{\tilde{\beta}_a\}_{a=1}^{h^{1,1}(\widetilde{X})}$ of $H^2(\widetilde{X},\mathbb{Z})$ together with
\begin{equation}\label{eq:defLCS}
    \tilde{c}_a=\int_{\widetilde{X}}\, c_2(\widetilde{X})\wedge \tilde{\beta}_a\, ,\quad
    \tilde{a}_{ab}\equiv \frac{1}{2}\begin{cases}
    \widetilde{\kappa}_{aab} & a\geq b\\
    \widetilde{\kappa}_{abb} & a<b
    \end{cases}\, , \quad \chi(\widetilde{X})=\int_{\widetilde{X}} c_3(\widetilde{X})\, ,
\end{equation}
where we denote the $n$-th Chern class of $\widetilde{X}$ as $c_n(\widetilde{X})$.

The superpotential entering \eqref{eq:VF} receives contributions from three-form fluxes, Euclidean D3-branes, and gaugino condensation on D7-brane stacks. We write
\begin{align}\label{eq:Wfull}
    W = W_{\mathrm{flux}} + W_{\mathrm{np}}\,, 
\end{align}
where the flux superpotential reads
\begin{equation}\label{eq:Wflux} 
    W_{\mathrm{flux}} = \sqrt{\tfrac{2}{\pi}} \,\int_{X}\, \left(F_3-\tau H_3\right)\wedge\Omega =\sqrt{\tfrac{2}{\pi}} \, \,\big(\vec{f}-\tau\vec{h}\big)^\top \,{\cdot}\,\Sigma \,{\cdot}\, \vec{\Pi}\, .
\end{equation}
It is computed in terms of the period vector $\vec{\Pi}$ \eqref{eq:PiLCS} and flux vectors $\vec{f}$, $\vec{h}\in H^3(X,\bbZ)$ defined as integrals of the type IIB three-forms $F_3,H_3$ over a basis of three-cycles. Throughout the paper, we will (following \cite{KKLT}) write $W_0$ for the vev of $W_{\text{flux}}$ after complex structure moduli stabilization. The choice of $\vec{f},\vec{h}$ is constrained by Gauss's law for the ten-dimensional gauge fields. Define  
\begin{equation}
    Q_O = \chi_f/2\, ,
\end{equation}
where $\chi_f$ is the Euler characteristic of the fixed locus of the orientifold involution $\calI$, and let 
\begin{equation}
    Q_{\mathrm{flux}} = \int_X F_3\wedge H_3 
\end{equation}
be the flux contribution to the tadpole. Then, in a compactification with $N_{\text{D3}}$ spacetime-filling D3-branes and $N_{\overline{\text{D3}}}$ spacetime-filling anti-D3-branes, but without nontrivial gauge bundles on $\mathfrak{so}(8)$ stacks, Gauss's law imposes the  tadpole cancellation condition 
\begin{equation}
    Q_O = Q_{\text{flux}} + 2\left(N_{\text{D3}} - N_{\overline{\text{D3}}}\right)\, .
\end{equation}
In the presence of gauge bundles carrying D3-brane charge $Q_B$, the tadpole cancellation condition must be generalized to
\begin{equation}\label{eq:gauss}
    Q_O = Q_{\text{flux}} + Q_B + 2\left(N_{\text{D3}} - N_{\overline{\text{D3}}}\right)\, .
\end{equation}

The nonperturbative superpotential contains contributions from Euclidean D3-branes and gaugino condensation on stacks of D7-branes hosted on divisors $D$.  In the normalization of \cite{McAllister:2024lnt}, the nonperturbative superpotential takes the form
\begin{equation}\label{eq:Wnp_schematic}
    W_{\text{np}} = \sum_D \calA_D \mathrm{e}^{-2\pi T_D/c_D}\, ,
\end{equation}
where the sum runs over pure rigid prime toric divisors \cite{Demirtas:2021nlu,Jefferson:2022ssj} that do not intersect the conifold.\footnote{As explained in \cite{McAllister:2024lnt}, for the toric conifolds considered here, there always  exists one Euclidean D3-brane whose associated divisor $D_{\mathrm{cf}}$ intersects the conifold in the singular limit. Due to the strong warping, its contribution is exponentially suppressed relative to the unwarped contributions. It is therefore omitted from the sum in \eqref{eq:Wnp_schematic}.} Following \cite{McAllister:2024lnt} we take the normalization $\calA_D$ to be given by
\begin{equation}\label{eq:ourpfaffnorm}
    \calA_D = \sqrt{\frac{2}{\pi}}\frac{1}{4\pi^2}\,,
\end{equation}
and $c_D$ is one if $D$ hosts a Euclidean D3-brane and six if it hosts an $\mathfrak{so}(8)$ stack. To emphasize the different physical origins of the superpotential contributions from Euclidean D3-branes and $\mathfrak{so}(8)$ stacks, we sometimes write this as 
\begin{equation}\label{eq:Wnp}
    W_{\mathrm{np}} = W_{\mathrm{ED}3} + W_{\lambda\lambda}\, , 
\end{equation}
where each of the two terms on the right is simply the truncation of the sum in Eq.~\eqref{eq:Wnp_schematic} to divisors generating the appropriate contributions. We refer the reader to Appendix~\ref{app:Wnp} for more details.

As in \cite{McAllister:2024lnt}, we work with the tree-level in $g_s$ but all-orders in $\alpha'$ form of the holomorphic coordinates, as given in Eq.~\eqref{eq:Ti}. While at leading order in $\alpha'$ the holomorphic K\"ahler coordinates do not depend on the axiodilaton, at subleading order they do. This dependence introduces several contributions to the $F$-term scalar potential in Eq.~\eqref{eq:VF} that were neglected in the analysis of \cite{McAllister:2024lnt}. For instance, because of the explicit dependence of $T_i$  on $\tau$, the moduli space metric in Eq.~\eqref{eq:Kahlermetric} must contain a mixed axiodilaton-K\"ahler modulus term $\calK_{\tau\bar{T}}$, given in closed form in Eq.~\eqref{eq:gtauT}; this term was not considered in \cite{McAllister:2024lnt}. The effect of these neglected terms, the rest of which appear in Appendix~\ref{app:Dnew}, is to increase the strength of the coupling between the complex structure and K\"ahler sectors; the sign of the coupling is such that the size of the uplift term $V_{\text{up}}$ increases by a modest but nonnegligible multiplicative factor.

\subsection{Warped throats and the anti-D3-brane potential}
To engineer a warped throat region of Klebanov-Strassler type \cite{Klebanov:2000hb} in an explicit flux compactification, we stabilize the complex structure moduli near a conifold singularity, following the construction of \cite{Demirtas:2020ffz}. Here, we simply note that a conifold singularity can be obtained by shrinking a set of curves $\mathcal{C}_{\mathrm{cf}}$ belonging to an effective curve class $\tilde{\mathbf{q}}_{\mathrm{cf}} \in H_2(\widetilde{X}, \mathbb{Z}) \cap \mathcal{M}(\widetilde{X})$ and by analytically continuing the period vector \eqref{eq:PiLCS} \cite{Demirtas:2020ffz,McAllister:2024lnt}. To actually stabilize the complex structure moduli in this regime, one needs to turn on suitable fluxes; we describe one such choice in \S\ref{sec:PFV}.

When $p$ anti-D3-branes are placed at the bottom of this throat, their contribution to the potential is suppressed by strong warping effects, making it feasible to use this energy to uplift to a de Sitter minimum.
The scalar potential for the anti-D3-branes is given by
\begin{equation}\label{eq:Vup}
    V_{\mathrm{up}} =\frac{|z_{\mathrm{cf}}|^{4/3}}{g_sM^2 \widetilde{\mathcal{V}}^{2/3}}\, \dfrac{ 2p \varrho}{\mathcal{V}_{E}^{4/3}}
    \; ,\quad \varrho \approx 2.6727\,,
\end{equation} 
where $\mathcal{V}_E$ is the Einstein-frame volume, $M$ the number of units of  R-R three-form
flux through the $A$-cycle of the Klebanov-Strassler throat, and $\widetilde{\mathcal{V}}$ was defined in \eqref{eq:Vtilde}. Note that this expression for $V_{\text{up}}$ differs from that in \cite{McAllister:2024lnt} by an overall factor of 2. The explicit factor of $2$ in \eqref{eq:Vup} arises because the involution exchanges two conifold points, along with the brane and its image in the covering space, and was erroneously omitted from the previous work.
Throughout this work, we focus on configurations with a single anti-D3-brane, so that $p=1$ in \eqref{eq:Vup}. Following the discussion in \cite{KPV}, we evaluate the Kachru-Pearson-Verlinde (KPV) potential at the origin of the polarization branch for the NS5-brane; see also \cite{McAllister:2025qwq}.

Metastability\footnote{Metastability of the anti-D3-brane configuration has long been debated; 
see e.g.~\cite{Bena:2009xk,Michel:2014lva,Polchinski:2015bea,Armas:2018rsy,Lust:2022xoq}, and see \cite{VanRiet:2023pnx} for a review.} of the anti-D3-brane configuration requires \cite{KPV}
\begin{equation}\label{eq:KPV_constraint}
    \frac{p}{M} \lesssim  0.08 \, .
\end{equation}
For ratios satisfying \eqref{eq:KPV_constraint}, the anti-D3-branes polarize into an NS5-brane wrapping an $S^2$ inside the $S^3$ at the tip of the throat, with the resulting potential for the NS5-brane containing a local metastable minimum separated from the supersymmetric vacuum by a potential barrier. For larger values of $p/M$, this barrier disappears and the configuration evolves into a new supersymmetric state.

In this context, it is important to note that the anti-D3-brane potential \eqref{eq:Vup} also receives $\alpha'$ corrections parametrized by $1/g_sM$, which can only be controlled at $g_sM\gg 1$.
The original uplift mechanism of \cite{KPV} uses the leading order action for the NS5-brane, which is corrected by higher-derivative terms at order $(\alpha')^2$ \cite{Bachas:1999um,Robbins:2014ara,Garousi:2014oya,Jalali:2015xca, Garousi:2015mdg,Jalali:2016xtv, BabaeiVelni:2016srs,Mashhadi:2020mzf,Garousi:2022rcv}.
For the known couplings, the corrections to the KPV potential have been computed in \cite{Hebecker:2022zme,Schreyer:2022len,Schreyer:2024pml}, see also \cite{Junghans:2022exo,Junghans:2022kxg}, but the analysis remains incomplete.
Computing the missing couplings and evaluating them in the KPV background are the subject of ongoing work \cite{Compagnin:2026V1,Compagnin:2026V2}.

For later purposes, it will be useful to introduce the alignment parameter, 
\begin{equation}\label{eq:throat_tuning}
    \Xi =  \dfrac{V_{\mathrm{up}}}{|V_F|} = 2p\,\frac{|z_{\mathrm{cf}}|^{\frac{4}{3}}}{|W_0|^2}\frac{\mathcal{V}_{E}^{\frac{2}{3}}\widetilde{\mathcal{V}}^{\frac{1}{3}}}{(g_s M)^2}\cdot \zeta\, ,  
\end{equation}
where
\begin{equation}
    \zeta = \tfrac{128}{\Sigma} \bigl (\tfrac{\pi}{3}\bigr)^{1/3} \approx 114.037 \, ,
\end{equation}
in terms of
\begin{equation}
    \Sigma = 2^{\frac{2}{3}}\int_0^\infty dx \frac{x\, \coth(x)-1}{\sinh^2(x)}\bigl(\sinh(2x)-2x\bigr)^{\frac{1}{3}} \approx 1.13983\, .
\end{equation}
The alignment parameter $\Xi$ can be used as a prior for the uplift mechanism: for small $\Xi<1$ the final vacuum generically corresponds to a non-supersymmetric AdS vacuum like those studied in \cite{Engelhardt:2026yzk}, while for $\Xi\gg 1$ the uplift is too large, causing decompactification. Thus, to obtain a de Sitter vacuum, we should focus on the regime
\begin{equation}\label{eq:aligncond}
    1 \lesssim \Xi \lesssim 5\,.
\end{equation} 
We call configurations with the property \eqref{eq:aligncond} \emph{well-aligned}.

\section{Generalized Perturbatively Flat Vacua}\label{sec:PFV}

In the previous section, we defined the Gukov-Vafa-Witten superpotential \eqref{eq:Wflux} for arbitrary flux vectors $\vec{f},\vec{h}\in H^3(X,\bbZ)$. In \cite{McAllister:2024lnt} we worked with a very special choice of flux vectors, called \textit{coni-PFVs} and introduced in \cite{Demirtas:2020ffz}; here we work with a significant generalization of that ansatz, which is the main technical tool that allowed us to construct a million candidate de Sitter vacua instead of thirty. We will spend the remainder of this section introducing this more general class of flux vectors. 

In this section, we fix a conifold curve $\tilde{\mathbf{q}}_{\text{cf}} \in \calM(\widetilde{X})\cap H_2(\widetilde{X},\bbZ)$ in the Mori cone of the mirror Calabi-Yau $\widetilde{X}$, and denote its GV invariant by $n_{\text{cf}}$, so that the mirror geometry has $n_{\text{cf}}$ conifold curves; we work in a basis where $\qcf$ is simply the first basis vector, so that its components are $\qcf = (1,0,\cdots,0)$. We additionally define $\tilde{\calK}_{\mathrm{cf}}$ to be the facet of the K\"ahler cone of $\widetilde{X}$ where $\qcf$ has zero volume. We decompose the vector $z^a$ of complex structure moduli into the conifold modulus and the bulk moduli as
\begin{align}\label{eq:zsplit}
    z^a = \left(z_{\mathrm{cf}}, z^\alpha\right)\, ,
\end{align}
i.e.~we take Latin indices to run from 1 to $h^{2,1}(X)$ and Greek indices to only run over the bulk components from 2 to $h^{2,1}(X)$. To obtain a conifold, we take $z_{\mathrm{cf}}\to0$ and series expand the flux superpotential in $z_{\mathrm{cf}}$ to find 
\begin{equation}\label{eq:Wseries} 
    \sqrt{\tfrac{\pi}{2}} \cdot W_{\mathrm{flux}}(z^\alpha,z_{\mathrm{cf}},\tau)=W_{\mathrm{bulk}}(z^\alpha,\tau)+z_{\mathrm{cf}} W^{(1)}(z^\alpha,z_{\mathrm{cf}},\tau)+\mathcal{O}(z_{\mathrm{cf}}^2)\, .
\end{equation}

Throughout this section, we work with the general ansatz
\begin{align}
    \vec{f} &= \left(P_0, P_a, 0, M^a\right) \, ,\quad \vec{h} = \left(0, K_a, 0, 0\right)\, ,\label{eq:fh}
\end{align}
and we define the conifold flux quantum $M$ as
\begin{equation}
    M = M^a \cdot \tilde{q}_{\mathrm{cf},a}\, .
\end{equation}
These fluxes contribute
\begin{align}
    Q_{\mathrm{flux}} = -M^a K_a
\end{align}
units of D3-brane charge to the tadpole.

With this choice of $f,h$, the bulk flux superpotential reads
\begin{align}
    W_{\mathrm{bulk}} = W_{\mathrm{poly}} (z^\alpha,\tau) + W_{\mathrm{inst}}(z^\alpha,\tau)\, ,
\end{align}
where 
\begin{subequations} 
\begin{align}
    W_{\mathrm{poly}} (z^\alpha,\tau) &= \frac{1}{2}M^a \widetilde{\kappa}_{a \beta\gamma}z^\beta z^\gamma-\tau K_\alpha z^\alpha+\left(P_\beta- M^a \tilde{a}_{a\beta}\right)z^\beta+\left(P_0-\frac{1}{24}M^a \tilde{c}'_a\right)\,, \\
    W_{\mathrm{inst}} (z^\alpha,\tau) &= -\frac{1}{(2\pi)^2}\sum_{\tilde{\mathbf{q}}\neq \tilde{\mathbf{q}}_{\mathrm{cf}}} \mathscr{N}_{\tilde{\mathbf{q}}}\,\tilde{q}_a M^a\,\mathrm{Li}_2(\mathrm{e}^{2\pi \I \tilde{q}_\alpha z^\alpha})\,,
\end{align}
\end{subequations}
with
the topological data of the mirror Calabi-Yau $\widetilde{X}$ as defined in \S\ref{sec:eft}; see Eq.~\eqref{eq:defLCS}. 
From the second Chern class $\tilde{c}_{a}$, we define
\begin{equation}
    \tilde{c}'_a = \tilde{c}_{a}+n_{\mathrm{cf}}\, \delta_{a,1}\, ,
\end{equation}
as well as the matrix 
\begin{equation}
    N_{\alpha\beta} = \tilde{\kappa}_{a\alpha\beta}M^a\,,
\end{equation}
which controls the quadratic piece of $W_{\mathrm{poly}}$.

Our strategy will be to pick loci $z^\alpha(\tau)$ in the bulk complex structure moduli space along which we can select $P_0, P_a$ such that
\begin{equation}\label{eq:Wpoly=DWpoly=0}
    W_{\mathrm{poly}} = D_\alpha W_{\mathrm{poly}} = D_\tau W_{\mathrm{poly}} = 0\, ,
\end{equation}
while keeping the entire flux vectors $f,h$ integral. Flux vectors satisfying this condition, called perturbatively flat vacua (PFVs), were introduced in \cite{Demirtas:2019sip} and generalized to the conifold context in \cite{Demirtas:2020ffz}, and have been used  
in works such as \cite{Demirtas:2021nlu,McAllister:2024lnt}.

\subsection{Conifold perturbatively flat vacua}

We begin by reviewing the conifold PFVs, or \textit{coni-PFVs}, introduced in \cite{Demirtas:2020ffz} and used to construct the thirty candidate de Sitter vacua of \cite{McAllister:2024lnt}. The main goal of this construction is to satisfy Eq.~\eqref{eq:Wpoly=DWpoly=0} along the locus
\begin{equation}\label{eq:coniPFVloc}
    z^\alpha = p^\alpha \tau\, ,
\end{equation}
where $p^a$ is a rational vector in the K\"ahler cone of $\widetilde{X}$ constrained to live along the facet of the K\"ahler cone where $\qcf$ shrinks, so that it satisfies
\begin{equation}
    p^a \tilde{q}_{\mathrm{cf},a} = 0\, .
\end{equation}
In terms of $p$, we define the dual conifold flux quantum $K'$ as 
\begin{equation}
    K'\tilde{q}_{\mathrm{cf},a} = \tilde{\kappa}_{ab\gamma}M^bp^\gamma - K_a\, ,
\end{equation}
which in the conifold basis used throughout this paper simplifies to
\begin{equation}
    K' = \tilde{\kappa}_{1b\gamma}M^bp^\gamma - K_1\, .
\end{equation}
Note that $K'$ is generically rational, rather than integer, but is quantized in units of $1/r$, with $r$ the least common denominator of the $p^a$.

We begin by setting
\begin{equation}\label{eq:coniPFV_P0_Pbeta}
    P_0 = \frac{1}{24} M^a \tilde{c}'_a \, ,\quad  P_\beta = M^a \tilde{a}_{a\beta}\, .
\end{equation}
We note that this condition does not fix the component $P_1$ of $P_a$, which we will return to later. Subject to Eq.~\eqref{eq:coniPFV_P0_Pbeta}, we have that
\begin{equation}
    W_{\mathrm{poly}}(z^\alpha,\tau) = \frac{1}{2}N_{\alpha\beta} z^\alpha z^\beta - \tau K_\alpha z^\alpha\, .
\end{equation}
Given this form of $W_{\mathrm{poly}}(z^\alpha,\tau)$, we can solve Eq.~\eqref{eq:Wpoly=DWpoly=0} along the locus $z^\alpha = p^\alpha \tau$ if 
\begin{subequations}\label{eq:coniPFV}
    \begin{align}
        p^\alpha K_\alpha &= 0\, , \label{eq:pDotK=0}\\
        N_{\alpha\beta} p^\beta &= K_\alpha\, . \label{eq:Np=K}
    \end{align}
    Because of Eq.~\eqref{eq:coniPFV_P0_Pbeta}, to obtain integral $f$ we also demand
    \begin{align}
        \frac{1}{24} M^a \tilde{c}'_a &\in \bbZ\, , \label{eq:McIn24Z}\\ 
        M^a \tilde{a}_{a\beta} &\in \bbZ\, .\label{eq:MaIn2Z}
    \end{align}
    Finally, recall that we \textit{defined} $p^a$ to be such that
    \begin{align}
        p^a\in \tilde{\calK}_{\mathrm{cf}}\, .\label{eq:pInCalK}
    \end{align}
\end{subequations}

Eq.~\eqref{eq:coniPFV} is the definition of a  
coni-PFV, 
as introduced in \cite{Demirtas:2020ffz} and used in \cite{McAllister:2024lnt}.\footnote{Actually, \cite{McAllister:2024lnt} also demanded that $\det N_{\alpha\beta}\neq0$; as discussed below, we will loosen that restriction here.} Note that the component $K_1$ is not fixed by the coni-PFV conditions; for vacua admitting a single anti-D3-brane, like the vacua considered here, it is fixed by the tadpole cancellation condition.

\subsection{Offset perturbatively flat vacua}
In the previous section, we developed coni-PFVs by solving Eq.~\eqref{eq:Wpoly=DWpoly=0} on the locus \eqref{eq:coniPFVloc}. In this section, inspired by \cite{Cicoli:2022vny,Coudarchet:2022fcl}, we work instead with the more general locus
\begin{equation}\label{eq:offset_locus}
    z^\alpha = p^\alpha\tau + c^\alpha
\end{equation}
for some rational \textit{offset} vector $c^\alpha$. So that $\zcf$ remains zero on the locus in Eq.~\eqref{eq:offset_locus}, we also demand that
\begin{equation}
    c^a\, \tilde{q}_{\mathrm{cf},a} = 0\, ,
\end{equation}
as we did for $p^a$ above. 

Define a $\textit{parent}$ to be a choice of $M^a, K_a, p^a$ satisfying Eqs.~\eqref{eq:pDotK=0}, \eqref{eq:Np=K} and \eqref{eq:pInCalK}, but not necessarily \eqref{eq:McIn24Z} or \eqref{eq:MaIn2Z}. The point of the construction we will give below is that, for a fixed choice of parent, one can quickly generate the flux vectors corresponding to a very large family of offset vectors $c^a$; this generalization of the framework of \cite{Demirtas:2020ffz,McAllister:2024lnt} will allow us to generate orders of magnitude more flux vectors than in previous works. 

Along the offset locus in Eq.~\eqref{eq:offset_locus}, we can  solve Eq.~\eqref{eq:Wpoly=DWpoly=0} if we set
\begin{align}
    P_0 &= \frac{1}{24}M^a\tilde{c}_a' + \frac{1}{2} N_{\alpha\beta}c^\alpha c^\beta\; ,\quad  P_\beta = M^a\tilde{a}_{a\beta} - N_{\beta\gamma}c^\gamma\,,
\end{align}
and we additionally impose 
\begin{subequations}\label{eq:oPFV} 
    \begin{align}
        p^\alpha K_\alpha &= 0\, , \label{eq:pDotK=0oPFV}\\
        N_{\alpha\beta} p^\beta &= K_\alpha\, , \label{eq:Np=KoPFV} \\ 
        p&\in\tilde{\calK}_{\mathrm{cf}}\, , \label{eq:pinCalKcfoPFV} \\ 
        K_\alpha c^\alpha &= 0\, . \label{eq:Kcotc=0oPFV}
    \end{align}
    As before, we demand integrality of $f$ by imposing
    \begin{align}
        \frac{1}{24}M^a\tilde{c}_a' + \frac{1}{2} N_{\alpha\beta}c^\alpha c^\beta &\in \bbZ\, , \label{eq:P0quantizationoPFV} \\ 
        M^a\tilde{a}_{a\beta} - N_{\beta\gamma}c^\gamma &\in \bbZ \, .\label{eq:PbetaquantizationoPFV}
    \end{align}
\end{subequations}
Note that we once again have not fixed $P_1$, which does not appear in $W_{\mathrm{bulk}}$ and is invisible to the present analysis.

We call a choice $M^a, K_a, p^a, c^a$ satisfying Eq.~\eqref{eq:oPFV} an \textit{offset conifold perturbatively flat vacuum}, or an \textit{oPFV} for short. An ordinary coni-PFV, i.e.~a choice of parent $M^a, K_a, p^a$ satisfying Eq.~\eqref{eq:coniPFV}, is always an oPFV with $c^a=0$. Note that, because the offset $c^a$ is rational, rather than integral, Eqs.~\eqref{eq:P0quantizationoPFV} and \eqref{eq:PbetaquantizationoPFV} can be satisfied even if the parent $M^a, K_a, p^a$ do not satisfy Eqs.~\eqref{eq:McIn24Z} and \eqref{eq:MaIn2Z}. We call parents that do not meet these quantization conditions, and hence do not furnish coni-PFVs with $c^a=0$, \textit{virtual parents}; from the point of view of the oPFV construction, virtual parents are just as good as genuine coni-PFV parents. 

Our strategy for making oPFVs is to construct parents satisfying Eqs.~\eqref{eq:pDotK=0}, \eqref{eq:Np=K} and \eqref{eq:pInCalK} and then cheaply scan over choices of offset $c^a$ to construct a large number of oPFVs. Each parent, whether virtual or not, only defines an oPFV for a finite number of offsets after quotienting out by redundancies, but that number can be quite large. For instance, parents with $\det N_{\alpha\beta} \neq 0$ admit at most $|\det{N}|$ offsets (up to irrelevant integer shifts) compatible with Eq.~\eqref{eq:PbetaquantizationoPFV}, although in general this is an overestimate.  

\subsection{Racetracks}

Fix an oPFV $M^a, K_a, p^a, c^a$. That choice arranges for $W_{\mathrm{poly}}=0$ along the locus $z^\alpha = p^\alpha\tau + c^\alpha$, so along that locus the entire remaining bulk flux superpotential is
\begin{equation}
    W_{\mathrm{inst}}^{\mathrm{eff}} = -\frac{1}{(2\pi)^2}\sum_{\tilde{\mathbf{q}}\neq \tilde{\mathbf{q}}_{\mathrm{cf}}} \mathscr{N}_{\tilde{\mathbf{q}}}\,\tilde{q}_a M^a\,\mathrm{Li}_2(\mathrm{e}^{2\pi\I\tilde{q}_\alpha c^\alpha} \mathrm{e}^{2\pi \I \tilde{q}_\alpha p^\alpha \tau})\,  .\label{eq:racetrack}
\end{equation}
For an ordinary coni-PFV, $c^\alpha = 0$ and we obtain the familiar expression in e.g.~Eq.~(3.20) of \cite{McAllister:2024lnt}. This is the characteristic \textit{racetrack} form of the perturbatively flat superpotential, and is what enables us to stabilize the bulk complex structure moduli. 

Because
\begin{equation}
    \operatorname{Li}_2\left(\mathrm{e}^{2\pi\I\tilde{q}_\alpha c^\alpha} \mathrm{e}^{2\pi \I \tilde{q}_\alpha p^\alpha \tau}\right) = \sum_{k=1}^\infty \frac{1}{k^2} \mathrm{e}^{2\pi\I k\tilde{q}_\alpha c^\alpha} \mathrm{e}^{2\pi \I k\tilde{q}_\alpha p^\alpha \tau}\, ,
\end{equation}
the offset $c^a$ essentially only contributes phases, and we can expand $W_{\mathrm{inst}}^{\mathrm{eff}}$ as 
\begin{subequations}
    \begin{equation}
        -4\pi^2W_{\mathrm{inst}}^{\mathrm{eff}} = \sum_{n>0} C_n \mathrm{e}^{2\pi \I n \tau/r}\, ,\label{eq:Winst=sum}
    \end{equation}
    where $r$ is the denominator of $p$ and 
    \begin{equation}\label{eq:Cn}
        C_n = \sum_{\substack{\tilde{\mathbf{q}}\neq \tilde{\mathbf{q}}_{\mathrm{cf}} \\[0.1em] rp\cdot\tilde{\mathbf{q}} \mid n}} \left(\frac{rp^\alpha \tilde{\textbf{q}}_\alpha}{n}\right)^2 \mathscr{N}_{\tilde{\mathbf{q}}}\,(\tilde{q}_a M^a )\,\mathrm{e}^{2\pi\I n c^\alpha \tilde{\textbf{q}}_\alpha/(rp^\alpha \tilde{\textbf{q}}_\alpha)}\, .
    \end{equation}
\end{subequations}
Importantly, whereas for an ordinary coni-PFV the coefficients $C_n$ are \textit{rational}, for $c^a\neq0$ the coefficients are in general \textit{complex}. However, this does not change the logic in a significant way: the next step is to approximately solve $D_\tau W_{\mathrm{inst}}^{\mathrm{eff}}=0 $ for $\tau$, and neither that step nor any subsequent manipulations require real coefficients. 

\begin{figure}[t!]
    \centering
    \includegraphics[width=.75\linewidth]{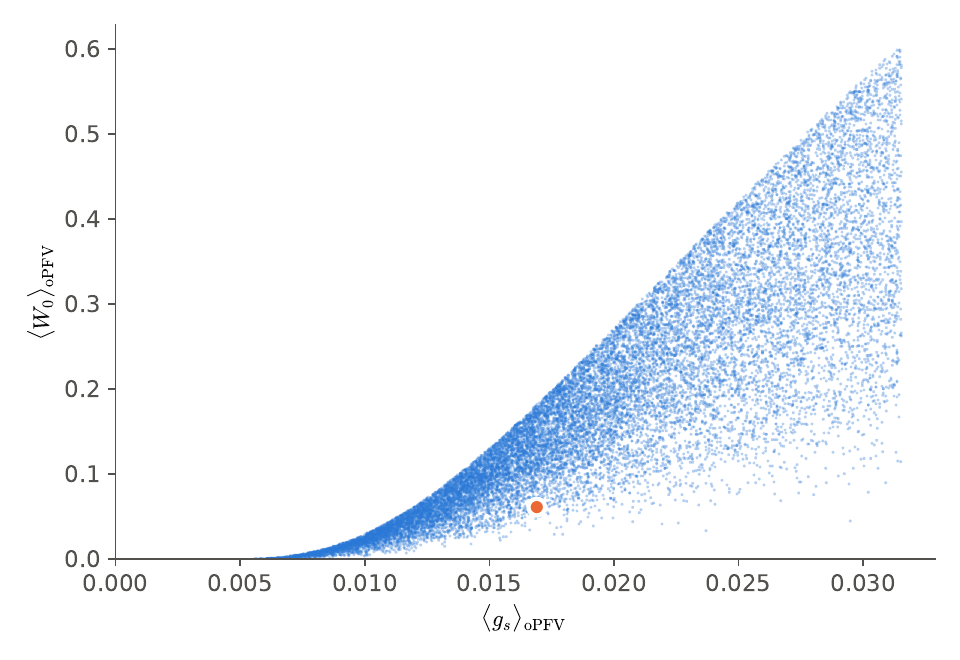}
    \caption{A scatter plot of $|\langle W_0\rangle_{\mathrm{oPFV}}|$ against $\langle g_s\rangle_{\mathrm{oPFV}}$ in a sample of 20,000 offsets of a single parent, whose vevs are shown in orange.  The distribution of these two-term vevs demonstrates that the physics of offsets can be very different from that of their parent. }
    \label{fig:offsetDistros}
\end{figure}

It is frequently the case that this series is dominated by its first two terms, which we take to occur at $n_1$ and $n_2$, so that
\begin{equation}\label{eq:2term}
    -4\pi^2 W_{\mathrm{inst}}^{\mathrm{eff}} \sim C_{n_1}\mathrm{e}^{2\pi \I n_1 \tau/r} + C_{n_2}\mathrm{e}^{2\pi \I n_2 \tau/r} + \cdots\, .
\end{equation}
In this approximation, we can solve $D_\tau W_{\mathrm{inst}}^{\mathrm{eff}} \sim \d_\tau W_{\mathrm{inst}}^{\mathrm{eff}} = 0$ to find the vev of $\tau$ in the oPFV effective theory, 
\begin{subequations}\label{eq:oPFVvev}
    \begin{equation}
        \langle \tau\rangle_{\mathrm{oPFV}} \sim \frac{r}{2\pi \I \left(n_2 - n_1\right)} \log\left(-\frac{n_1C_{n_1}}{n_2C_{n_2}}\right)\,,
    \end{equation}
    so that in the same theory we have
    \begin{equation}
        \langle z^\alpha\rangle_{\mathrm{oPFV}} = p^\alpha  \langle \tau\rangle_{\mathrm{oPFV}} + c^\alpha\, .
    \end{equation}
\end{subequations} 
Note that, because of the phases in Eq.~\eqref{eq:Cn}, different offsets of the same parent fluxes can have very different physics, as shown in Figure~\ref{fig:offsetDistros}. This enables us to cheaply generate a large landscape of flux compactifications with diverse features, starting from a small number of expensive parents. 

Eq.~\eqref{eq:oPFVvev} is only an approximate vev, and, especially at the relatively large values of $g_s = 1/\im{\tau}$ considered here, the true vev of the bulk complex structure moduli need not lie on the offset locus at all. We thus always use these two-term vevs as the starting point to numerically find the solutions of $D_\tau W = D_\alpha W = 0$, which are the true vevs in the supersymmetric limit.

In \cite{McAllister:2024lnt} we only considered parent flux vectors $M^a,K_a$ with $\det{N_{\alpha\beta}}\neq0$, but so far we have not used that condition anywhere. Indeed, we relax this condition throughout. This is essentially because, at large $h^{2,1}(X)$, we have found empirically that parents with nonvanishing determinant are rare. We call an oPFV a \textit{singular} conifold perturbatively flat vacuum, or \textit{sPFV}, if it satisfies Eq.~\eqref{eq:oPFV} but has a singular $N_{\alpha\beta}$, i.e.~if it has $\det{N_{\alpha\beta}}=0$.

While the definition of an oPFV picks out a privileged choice of $p^\alpha$, for an sPFV this choice is somewhat artificial, since the condition $N_{\alpha\beta}p^\alpha = K_\beta$ does not pick out a unique $p^\alpha$. Instead, there are $1+\operatorname{dim}\operatorname{ker}{N_{\alpha\beta}}$ many perturbatively flat directions, and an arbitrary linear combination of them can be used as the $p$ vector in a racetrack expansion. Nevertheless, for any allowed choice of $p^\alpha$, including the one in the data specifying an oPFV, a racetrack of the form Eq.~\eqref{eq:Winst=sum} exists, and Eq.~\eqref{eq:oPFVvev} remains a valid solution to $D_\tau W_{\mathrm{inst}} = 0$ at the two-term level along the offset locus. Because we only ever use the two-term vev as the starting point to numerically find a solution to the exact $D_\alpha W = D_\tau W = 0$ condition, we are at perfect liberty to study sPFVs in the same framework we use to study oPFVs with nonsingular $N_{\alpha\beta}$ matrices.

\subsection{$\tau$-families of perturbatively flat vacua} \label{sec:tau}
So far we have worked with the superpotential for the bulk moduli $z^\alpha$, and left the conifold modulus $\zcf$ untouched since its introduction in Eq.~\eqref{eq:zsplit}. In this section we will remedy this by introducing \textit{$\tau$-families}, families of physically distinct vacua constructed from a fixed oPFV with the same racetrack for the bulk moduli but different conifold sectors.
Members of these families are physically distinct, but they have identical bulk complex structure superpotentials, and so the final parameters of members of a fixed family are exponentially close to each other; this is the origin of the very fine spacing seen within families of vacua described in the introduction.

Subject to the choice of $f,h$ in Eq.~\eqref{eq:fh} and no further conditions, the leading conifold-dependent term in Eq.~\eqref{eq:Wseries} is given by \begin{align}\label{eq:W1coniLCS}
    W^{(1)}(z^\alpha,z_{\mathrm{cf}},\tau)=&-M\frac{n_{\mathrm{cf}}}{2\pi \I }\Bigl(\log(-2\pi \I  z_{\mathrm{cf}})-1\Bigr)-\tau K_1+ \widetilde{\kappa}_{1a\gamma} M^az^\gamma+P_1-\tilde{a}_{1b}M^b \nonumber\\
    &+\frac{1}{2\pi \I  }\sum_{\tilde{\mathbf{q}}\neq \tilde{\mathbf{q}}_{\mathrm{cf}}}
     \tilde{\mathbf{q}}_1 (\tilde{q}_a\,M^a)\, \mathscr{N}_{\tilde{\mathbf{q}}}\,\mathrm{Li}_1(\mathrm{e}^{2\pi \I  \tilde{q}_\alpha z^\alpha})\, .
\end{align} 
Approximating $D_{z_{\mathrm{cf}}}W\sim \d_{z_{\mathrm{cf}}}W$ and dropping the subleading instanton terms in Eq.~\eqref{eq:W1coniLCS}, we have that
\begin{equation}
    D_{z_{\mathrm{cf}}}\left(\zcf W^{(1)}\right) \sim -\frac{n_{\text{cf}}M}{2\pi \I} \log\left(-2\pi \I \zcf\right) + K'\tau + P_1 - \tilde{a}_{1b}M^b + \tilde{\kappa}_{1a\beta}M^ac^\beta\, ,
\end{equation}
which we solve by setting
\begin{equation}
    \langle \zcf\rangle_{\mathrm{oPFV}} \sim \frac{i}{2\pi} \exp\left[\frac{2\pi \I }{n_{\mathrm{cf}}M}\left(K'\tau + P_1 -\tilde{a}_{1b}M^b + \tilde{\kappa}_{1a\beta}M^ac^\beta \right)\right]\, .
\end{equation}
Because $\tau = C_0 + \I/g_s$ is the only term on the right-hand side with an imaginary component, we recover the familiar expression
\begin{equation}\label{eq:zcfvev}
    \Big|\langle \zcf\rangle_{\mathrm{oPFV}}\Big| = \frac{1}{2\pi} \exp\left(-\frac{2\pi K'}{n_{\text{cf}}g_sM}\right)\, .
\end{equation}
We obtain a conifold in the limit $\zcf\to0$, so we require $K'$ large and positive.

Eq.~\eqref{eq:zcfvev} implies that the magnitude of $\zcf$ at the oPFV vev does not depend on the choice of flux quantum $P_1$. However, the phase of $\zcf$ \textit{does} depend on $P_1$; taking $P_1\to P_1+1$ rotates $\zcf$ via 
\begin{equation} \label{eq:phase_rotation}
    \zcf \to \mathrm{e}^{2\pi \I/n_{\mathrm{cf}}M}\zcf\, .
\end{equation}
Thus, at most $n_{\mathrm{cf}}M$ choices of $P_1$ can be physically distinct. 

Note that neither $P_1$ nor $\zcf$ appears in the racetrack in Eq.~\eqref{eq:racetrack}, so flux vectors related by a shift in $P_1$ have identical racetracks, and hence identical vevs in Eq.~\eqref{eq:oPFVvev}. Along the oPFV locus, we have 
\begin{equation}
    \sqrt{\frac{\pi}{2}}W_{\mathrm{flux}} \sim W_{\mathrm{bulk}} + \frac{n_{\mathrm{cf}}M}{2\pi \I }\zcf\,,
\end{equation}
so, under $P_1\to P_1+1$, the change in $W$ is given by
\begin{equation}\label{eq:deltaWsimzcf}
    \left|\sqrt{\frac{\pi}{2}} \Delta W\right| \sim  \frac{n_{\text{cf}}M}{\pi} \sin \left(\frac{\pi}{n_{\text{cf}}M}\right)\left|\zcf\right| \sim  \left|\zcf\right|\, .
\end{equation}
In the vacua constructed here, we have $|\zcf|\ll |W_0|$, so in general this is a very small change; this is the origin of the microspacing described above. 

A $\tau$-family is a collection of physically distinct vacua related by shifts of the form $P_1 \to P_1 + 1$. The oPFV equations are invariant under the simultaneous transformation 
\begin{subequations}\label{eq:Mshift}
    \begin{equation}
        c^\alpha \to c_{(m)}^\alpha = c^\alpha - m p^\alpha\, ,\quad  \t \to \t_{(m)} = \t + m\, ,
    \end{equation}
    where $m\in\bbZ$, provided we also take
    \begin{equation}
        P_\alpha \to P_\alpha^{(m)} = P_\alpha + m K_\alpha\, , \quad P_0 \to P_0^{(m)} = P_0\, .
    \end{equation}
    While the transformation of all other components of $P_a$ is fixed, the transformation of $P_1$ is at this stage arbitrary; we can take
    \begin{equation}
        P_1 \to P_1^{(m)}\,,
    \end{equation}
    for arbitrary $P_1^{(m)}$.   
\end{subequations}
Under Eq.~\eqref{eq:Mshift} we have
\begin{equation}
    \sqrt{\frac{\pi}{2}}W \to \sqrt{\frac{\pi}{2}}W_{(m)} = \sqrt{\frac{\pi}{2}}W + \left[P_1^{(m)} - P_1 - mK_1\right]\zcf\, ,
\end{equation}
so Eq.~\eqref{eq:Mshift} acts trivially on the superpotential if
\begin{equation}\label{eq:P1shift}
    P_1^{(m)} = P_1 + mK_1\, .
\end{equation}
In fact, more is true: with this choice of $P_1^{(m)}$ we have $(\t,f,h)\to(\t+m,f+mh,h)$, which is exactly the S-duality transformation $T^m = \smallmat{1&m\\0&1}\in\sltz$. We call the finite family of physically inequivalent vacua generated by acting on a single offset with $P_1\to P_1+1$, each of which shares the same racetrack superpotential, a $\tau$-family, because of the close relationship between this family and $\sltz$.

As described in Eq.~\eqref{eq:phase_rotation}, before numerical root finding the different members of a $\tau$-family are related by rotating the phase of $z_{\mathrm{cf}}$. With respect to some reference member, we can therefore index the members of the family by a phase parameter $s$ as
\begin{align}\label{eq:sdef}
    \zcf\Big|_s = \mathrm{e}^{2\pi \I s/n_{\mathrm{cf}}M} \zcf\Big|_{s=0}\, .
\end{align}
This remains true after numerical root finding to about 10\% precision. 
In our compensated examples, only even values of $s$ appear: odd values of $s$ change the flux parity,  
and will not be considered in this work. 

While the vacua along a $\tau$-family are necessarily distinct, they need not all come from distinct \textit{flux choices}; for certain parents, the shift in fluxes between two members of a $\tau$-family can be undone by a different symmetry while preserving the distinctness of the physical vacua. Write $r$ for the denominator of $p^a$, and define
\begin{equation}
    \delta = \operatorname{gcd}(rK', n_{\text{cf}}M)\, .
\end{equation}
For $m$ divisible by $r$, $mp^a$ is an integer vector, and, if we once again take $P_1\to P_1^{(m)}$ as in Eq.~\eqref{eq:P1shift}, the change in the flux vectors induced by Eq.~\eqref{eq:Mshift} can be undone by the axion shift symmetry
\begin{equation}
    z^a\to z^a + mp^a\, ,
\end{equation}
at the expense of shifting $P_1 \to P_1 - mK'$, which is the transformation between the fluxes of the members $s$ and $s-mK'$.  Because of Eq.~\eqref{eq:phase_rotation}, $s$ is only defined modulo $n_{\text{cf}}M$, so as we scan $m$ over the multiples of $r$, taken mod $n_{\text{cf}}M$ the values of $mK'$ loop over the multiples of $\delta$. However, since $p^a$ is defined to have vanishing projection onto the conifold direction, the physical vacua are not mapped into each other by this transformation, so the vacua associated to $s$ and $s+k\delta$ are distinct vacua in the same flux compactification. These transformations therefore only map between distinct members of a $\tau$-family if $\delta < n_{\text{cf}}M$, so whether flux equivalences of this kind occur is determined by the parent, rather than the offset.  

\begin{figure}[t]
    \centering
    \includegraphics[width=0.75\linewidth]{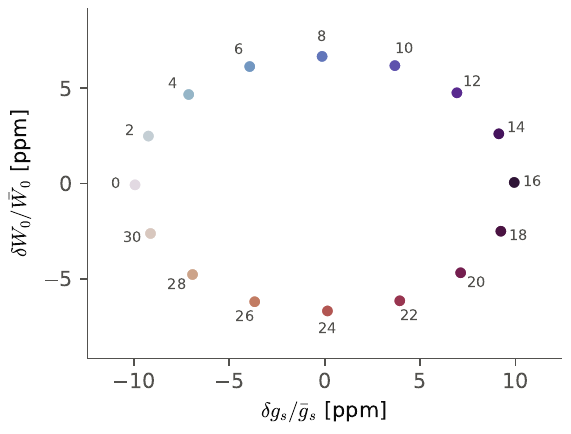}
    \caption{The spread of $|W_0|$ and $g_s$ in the sixteen members of a single $\tau$-family of vacua, indexed by the relative angle $s$ defined in Eq.~\eqref{eq:sdef}. This plot demonstrates both the microscopic spacing, of characteristic size $10^{-6}$, and the elliptical pattern of these distributions.}
    \label{fig:ellipse}
\end{figure}

As shown in Eq.~\eqref{eq:deltaWsimzcf}, the characteristic spacing between consecutive members of a $\tau$-family is set by $|\zcf|$, so that we have for instance 
\begin{align}
    \frac{\Delta |W_0|}{|W_0|} \sim \frac{|z_{\text{cf}}|}{|W_0|} \sim 10^{-6}
\end{align}
in the examples considered here. Moreover, essentially because $s$ only appears as a phase and only terms linear in $\zcf$ are large enough to contribute, after numerical root finding the members of a $\tau$-family tend to sketch out ellipses in the plane spanned by any two complex structure observables. We demonstrate this characteristic microspacing between members of a $\tau$-family in Figure~\ref{fig:ellipse}. In rare cases, it can happen that the flux superpotential for a single flux compactification admits multiple supersymmetric vacua, i.e. points for which $D_a W = D_\tau W = 0$, that are widely spaced in the bulk directions; if the flux compactification admits $n_{DW=0}$ such points, then its $\tau$-family will consist of at most $n_{DW=0}M$ vacua spanning at most $n_{DW=0}$ ellipses. Thus, while in general a single $\tau$-family consists of multiple flux compactifications, each flux compactification belongs to exactly one $\tau$-family.

\section{A Landscape from a Polytope}
\label{sec:olympus}
In the previous sections, we laid out a general framework for constructing metastable, 
non-supersymmetric string compactifications where the flux-parity issue introduced in \cite{Frey:2002hf} is compensated for by turning on an appropriate gauge bundle on a non-rigid divisor hosting a 
spacetime-filling O7-plane. In this section, we describe a numerical search for vacua implementing this framework.

\subsection{A polytope with $h^{1,1}(X) = 347$, $h^{2,1}(X) = 11$}

Unlike in \cite{McAllister:2024lnt}, where we searched for flux compactifications across 322 polytopes, here we work entirely within one polytope. This is for two reasons. First, in \cite{McAllister:2024lnt} we showed that, in a well-aligned de Sitter vacuum like the ones we aim to build here, $|W_0|$ is bounded in terms of $g_sM^2$ and $Q_O = h^{1,1}(X)+h^{2,1}(X)+2$ as 
\begin{equation}\label{eq:cookedness}
    |W_0| \gtrsim \frac{1}{g_s^2M}\sqrt{\frac{\zeta Q_O}{(2\pi)^{4/3}}} \exp\left(-\frac{2\pi Q_O}{3g_sM^2}\right) \, .
\end{equation}
It is therefore desirable to work with polytopes with $Q_O$ as large as possible, and we  work with the largest-$Q_O$ polytope where the scan over flux vectors is computationally feasible and where there is a conifold locus in the complex structure moduli space so that we can engineer a Klebanov-Strassler throat. Second, constructing compensator bundles must be done on a case-by-case basis; we were able to construct four types of compensator bundles in this polytope, and did not attempt to construct these bundles in any other geometries. 

The polytope $\Delta^\circ$ that will host our compactifications has vertices given by the columns of
\begin{equation}
    \left(\begin{array}{ccccccc}
    \hphantom{-}1& -1& -1& -1& -1& -1& -1\\
    -1& -1& \hphantom{-}2& -1& -1& -1& \hphantom{-}0\\
    -1& -1& \hphantom{-}2& -1& \hphantom{-}5& \hphantom{-}5& -1\\
    -1& 11& -1& -1& -1& 53& -1  
    \end{array}\right)\, .
\end{equation}
This polytope is trilayer, as defined in \cite{orientifolds}, and both $M$- and $N$-lattice favorable; its fine, regular, and star triangulations define smooth Calabi-Yau threefolds $X$ with $h^{1,1}(X)=347$ and $h^{2,1}(X) = 11$, so that its trilayer orientifold has
\begin{equation}
    Q_O = 2 + h^{1,1}(X) + h^{2,1}(X) = 360\, .
\end{equation}
An analysis of the toric geometry of the mirror $\Delta$ of $\Delta^\circ$ shows that the complex structure moduli space of $X$ admits seven conifolds, which we will use to engineer Klebanov-Strassler throats; each of these corresponds to a mirror flop curve with GV invariant $\calN_{\calC_{\text{cf}}} = 2$, so that each conifold has $n_{\mathrm{cf}}=2$. 

Of the $h^{1,1}(X)+4 = 351$ prime toric divisors $D_0, \cdots, D_{350}$, all but three are rigid. The non-rigid divisor $D_0$ hosts a spacetime-filling O7-plane with an $\mathrm{SO}(8)$ stack, and so is a natural candidate to host compensator bundles on its worldvolume; we will see below that $D_0$ admits four types of compensator bundles. The remaining two non-rigid divisors, $D_2$ and $D_6$, host Euclidean D3-branes that do not contribute to the nonperturbative superpotential. The remaining 348 divisors are rigid, and in fact are pure rigid in all FRSTs of $\Delta^\circ$ by the argument given in \cite{McAllister:2024lnt}; 266 host Euclidean D3-branes, and so contribute to $W_{\mathrm{np}}$ with $c_D=1$, and the other 82 host spacetime-filling 
O7-planes with $\mathfrak{so}(8)$ stacks, and contribute to $W_{\mathrm{np}}$ with $c_D = 6$. Regardless of the choice of conifold, the rigid Euclidean D3-brane divisor $D_7$ intersects the conifold locus. As explained in \cite{McAllister:2024lnt,McAllister:2025qwq}, the effects of warping near the conifold locus in $X$ dramatically increase the warped volume of $D_7$, and so its contribution to the superpotential is negligible even though it is a rigid divisor. Thus, the nonperturbative superpotential contains exactly the 347 terms necessary to stabilize the K\"ahler moduli. 

In \cite{McAllister:2024lnt}, we constructed two flux compactifications with $h^{1,1}(X) = 93, h^{2,1}(X) = 5$, which each admitted more than one vacuum.  This multiplicity arose because the nonperturbative superpotential contained more contributions than there were K\"ahler moduli, and so admitted multiple supersymmetric minima. For the polytope considered here, with 347 terms in 347 K\"ahler moduli, 
we expect to find multiple vacua only in compactifications where the  flux superpotential  admits multiple supersymmetric minima.  This expectation will be borne out in the examples below.

\subsection{Compensator bundles on $D_0$}
\label{sec:compD0}

In \S\ref{sec:compcy} we explained the mathematical properties that a compensator bundle must have in order to cancel the mod 2 obstruction from odd flux. 
We will now give a more detailed classification of the obstruction classes, and also discuss additional criteria that govern whether the introduction of a compensator bundle changes the physics of a  vacuum. 

\subsubsection{Words for obstruction classes}

The obstruction classes \eqref{theclasses} are labeled by a discrete invariant, which we now define.
Consider $\omega \in \Lambda^\perp$ mod 2, and let $\tilde{\omega}$ be a lift of $\omega$ to $\Lambda^\perp$.
Every class in $\Lambda^\perp$ has even self-intersection,
so $q(\omega) := \tfrac12\,\tilde\omega\cdot\tilde\omega$ mod 2 is well-defined.
We label  $\omega$  with the letter A if $q(\omega)=1$ and with the letter B if $q(\omega)=0$.
We call the letters of  $(\omega_V, \omega_S, \omega_C)$ the \emph{word} of the flux.

Since $\omega_C = \omega_V + \omega_S$, and $q(\omega_V+\omega_S) = q(\omega_V)+q(\omega_S)+\omega_V\cdot\omega_S$ mod 2, the number of A's in the word is even precisely when $\omega_V\cdot\omega_S$ is even.
Because $\mu$ preserves intersection numbers, \eqref{eq:flux_qu_conjecture}   implies $\omega_V\cdot\omega_S = \int_X H_3\wedge F_3$ mod 2.
In all of our examples $\int_X H_3\wedge F_3$ is even, 
so the word is one of BAA, ABA and AAB, which are permuted by triality, or else is BBB.
We further note that the $\sltz$ transformation $\vec{f}\to\vec{f}+\vec{h}$ with $\tau\to\tau+1$ acts on a flux of word ABA to yield a flux of word AAB and vice versa.  Two vacua related by this transformation are physically equivalent, so we group the words ABA and AAB into a single class of vacua.

\subsubsection{Bundles and vacua}

Many choices of compensator bundle either introduce new (bundle) moduli, or introduce new zero modes on Euclidean D3-branes, and hence change the superpotential for the K\"ahler moduli.  We will stipulate that neither change should occur, leading to a rather demanding set of conditions on compensator bundles.  Nonetheless, we will succeed in constructing compensator bundles that meet our self-imposed criteria.

We begin with the question of bundle moduli.  A bundle $P$ is called \emph{rigid} if its adjoint bundle 
$\mathrm{ad}\,P$ 
has no cohomology.
For $P$ a PSO(8) bundle on $D_0$, rigidity is the condition $H^i(D_0,\mathrm{ad}\,P)=0$ for $i=0,1,2$.
Here $H^0$, $H^1$ and $H^2$ count the unbroken gauge generators, the moduli of $P$, and the massless adjoint Higgs fields, respectively.  Thus a rigid bundle breaks $\mathfrak{so}(8)$ completely, has no massless bundle moduli, and has no massless adjoint Higgs fields.\footnote{In a rigid bundle, all bundle moduli have nonzero supersymmetric masses, but it does not immediately follow that the bundle moduli remain undisturbed by supersymmetry breaking.  Metastability of bundle moduli in the candidate de Sitter vacua presented here can be argued directly, but we defer this question to future work \cite{futurebundle}.}

The Riemann--Roch theorem implies that $h^0-h^1+h^2 = \dim\mathfrak{so}(8)\cdot\chi(\mathcal{O}_{D_0}) - c_2(\mathrm{ad}\,P)$.  We have $\dim\mathfrak{so}(8)=28$ and $\chi(\mathcal{O}_{D_0})=6$, so a rigid bundle on $D_0$ has $c_2(\mathrm{ad}\,P)=168$.
Thus, a rigid compensator bundle on $D_0$ must carry $c_2(\mathrm{ad}\,P)/6 = 28$ units of D3-brane charge.\footnote{In the units in which $Q_O = 360$, a single D3-brane carries 2 units of charge.  Thus, 28 units is the charge of 14 D3-branes.}
 
Next, we call a bundle \emph{lossless} if it introduces no new zero modes on Euclidean D3-branes that support superpotential terms.
A Euclidean D3-brane on a divisor $D \subset X$ intersects the seven-branes on $D_0$ along the curve $D\cap D_0$.
Strings with one end on the Euclidean D3-brane and one end on the seven-branes can supply zero modes unless $P$ is trivial on $D\cap D_0$.
Thus, $P$ is lossless if $P$ is trivial on $D\cap D_0$ for every divisor $D$ that contributes a superpotential term.  
In our setting, the curves $D\cap D_0$ span $\Lambda$, and the classes in $H^2(D_0,\bbZ_2)$ that are even on every class in $\Lambda$ are precisely
the classes in $\Lambda^\perp$ mod 2.\footnote{To see this, one uses that $H^2(D_0,\bbZ)$ is unimodular and that $\Lambda$ is primitive in it.}
Triviality on a curve requires obstruction classes that are even on the curve, and a lossless bundle thus has obstruction classes in $\Lambda^\perp$ mod 2.  We imposed this restriction without explanation in \S\ref{sec:compcy}, but have now stated the reason.
 
Finally, supersymmetry requires $P$ to be stable with respect to the K\"ahler class of $X$ restricted to $D_0$: this is the D-term condition for the seven-branes on $D_0$.

In sum, to compensate a given choice of fluxes, we require a PSO(8) bundle $P$ with the following properties:
\begin{enumerate}
\item the obstruction classes of $P$ are the classes \eqref{theclasses} determined by the chosen flux;
\item $P$ is rigid, and so has $c_2(\mathrm{ad}\,P)=168$, thus carrying 28 units of D3-brane charge;
\item $P$ is lossless;
\item $P$ is stable.
\end{enumerate}
Condition (1) alone suffices to remove the anomaly from odd fluxes.  Conditions (2) and (3) are \emph{not} required by consistency alone, but are imposed here by us because they make the search for a metastable vacuum easier.

There are $2^{45} + 2^{23} \approx 3.5 \times 10^{13}$ choices of $(\omega_V, \omega_S)$ in $\Lambda^\perp$ mod 2 for which $\omega_V \cdot \omega_S$ is even.
Each of the words AAB, ABA, BAA, and BBB accounts for $2^{43} + 2^{21} \approx 8.8 \times 10^{12}$ choices.  
Rather than build $10^{13}$ bundles, we utilize monodromy around loops in the complex structure moduli space of $X$.
The monodromy acts as the full group of linear maps on  $\Lambda^\perp$ mod 2 that preserve $q$ \cite{futurebundle}.
If two triples $(\omega_V,\omega_S,\omega_C)$ and $(\omega_V',\omega_S',\omega_C')$ have the same word, 
and if none of the classes in either triple is $0$ or $r$, then a monodromy transformation maps one triple into the other.  As a result, once we construct for each of the four words a bundle with properties 1--4, we can use monodromy to produce a bundle with properties 1--4
whose obstruction classes are any triple with that word in which no class is $0$ or $r$.  In all but 50,331,640 of the 35,184,380,477,440 choices, none of $\omega_V$, $\omega_S$, or $\omega_C$ equals $0$ or $r$.

We have constructed explicit bundles on $D_0$ with properties 1--4, for generic complex structure of $X$.  The bundles we have built are stable for every K\"ahler class on $D_0$ that is a positive combination of the classes of the curves $D\cap D_0$.
Specifically, we have constructed bundles for the words  AAB, ABA, BAA, which are related by triality, and separately a bundle for the word BBB. 
The construction will be presented elsewhere \cite{futurebundle}.  
In total, the bundles we have constructed realize 35,184,330,145,800 choices of obstruction classes $(\omega_V,\omega_S)$, and hence compensate fluxes that require these classes.

\subsection{Construction of flux vacua}
We now have all of the ingredients necessary to construct flux vacua in compactifications on the trilayer orientifold of $\Delta^\circ$; we will spend the remainder of this section describing the search that was performed, before presenting the results in the next section. Because the search is structurally very similar to the one presented in \cite{McAllister:2024lnt}, we will be brief here; the interested reader is referred to \cite{McAllister:2024lnt} for more details.

As described above, we have constructed four types of compensator bundles on $D_0$, each of which consumes 28 units of D3-brane charge. To break supersymmetry with a single antibrane, we therefore need to construct flux vectors $f,h$ that contribute $360 + 2 - 28 = 334$ units of D3-brane charge. We find these flux vectors using the various ansatzes described in \S\ref{sec:PFV}. We begin by constructing (virtual) parents, i.e.~integral flux vectors $M,K$ satisfying Eq.~\eqref{eq:coniPFV}; parent flux vectors are constructed using a significantly faster implementation of the algorithm laid out in \S4.4 of \cite{McAllister:2024lnt}. The biggest change to the actual construction of parent flux vectors since \cite{McAllister:2024lnt} is that, unlike the search presented there, we no longer produce parents with arbitrary $\vec{M}\cdot \vec{K}$ and then post-select those with $\vec{M}\cdot \vec{K} = -334$ and $M>12$; instead we \textit{only} produce flux choices satisfying these constraints. This is a significant improvement relative to earlier versions of the search, because (especially at large $h^{2,1}$) flux vectors meeting these conditions are rare.

With these tools, we have constructed a total of 188,835 parent flux vectors, of which 15,204 are genuine coni-PFVs and 173,631 are virtual parents; of the 188,835 parents, 11,108 have invertible $N$ matrices, and 177,727 have $\det{N}=0$. Given a parent, one can readily construct a large number of offsets. We selected 188 parent PFVs for deeper study, and from these constructed 4,575,462,343 offsets. Each offset PFV whose flux vectors fit into one of the bundles described above is then harvested, at the level of the two-term racetrack in Eq.~\eqref{eq:2term}; one representative of each equivalence class of Eq.~\eqref{eq:Mshift} is harvested only once. If the harvested two-term minimum has suitable complex structure parameters, such as $g_sM$ and $W_0$, and is plausibly well-aligned, we select that flux vector for \textit{promotion}, i.e.~we use the two-term minimum as the starting point for a numerical search for a supersymmetric minimum in the full potential for the complex structure sector without considering the effects of the K\"ahler sector or of supersymmetry breaking. 

For an offset where we have found a promoted minimum, and for which that promoted minimum satisfies certain restrictions on $g_s$, $|W_0|$, $g_sM$, and $\Xi$, we construct each member of its $\tau$-family; the bounds were calibrated by extensive numerical testing of uplifts in the presence of the various corrections laid out in \S\ref{sec:eft}. For each $\tau$-family, we search for a \emph{supersymmetric AdS precursor}, i.e.~a supersymmetric minimum in the joint complex structure and K\"ahler moduli space, where the effects of the antibrane are neglected.\footnote{Note that, as emphasized in \cite{McAllister:2024lnt}, these precursors are not physical vacua: if the antibrane is neglected, then the flux vectors do not satisfy Gauss's law, and therefore do not furnish a physically consistent flux compactification.} If we find a precursor, we finally proceed to \textit{uplift} the precursor, i.e.~we use the precursor as the starting point to numerically find a minimum in the full, non-supersymmetric potential. Whenever we stabilize K\"ahler moduli, following \cite{Demirtas:2021nlu,McAllister:2024lnt} we incorporate the effect of a large number of toric nilpotent curves, but no potent curves; the effects of potent curves are demonstrated to be small in \S\ref{sec:control_K}.

Such a minimum is a \emph{compensated candidate de Sitter vacuum} if   (1) the vev $V_0$ of the potential at the minimum is positive, (2) all canonically normalized masses-squared are positive, and (3) the various assumptions and truncations, such as the truncation of the sum over divisors in the nonperturbative superpotential, are \textit{a posteriori} valid, i.e.~if at the true minimum the neglected small terms are indeed small. We check (1) and (2) directly, whenever a vacuum is found; in Appendix~\ref{app:corr}, we test aspects of (3) for all vacua in our landscape.

The process we have laid out above is essentially the same as in \cite{McAllister:2024lnt}, with one key difference: in \cite{McAllister:2024lnt}, to find both supersymmetric precursors and uplifted vacua, we separately solved for the complex structure and K\"ahler sectors and then iteratively plugged those solutions into each other to converge to a mutually consistent vacuum.  Now, because of the metric cross term in Eq.~\eqref{eq:gtauT} described in \S\ref{sec:eft}, we can no longer separate the sectors; instead, we work with a single potential on the joint complex structure and K\"ahler moduli space. 

\section{1,159,086 Candidate de Sitter Vacua}\label{sec:examples}

Using the framework laid out above, we have assembled a landscape of 1,159,086 compensated candidate de Sitter vacua in 820,218 flux compactifications, spanning 80,436 $\tau$-families across 119 parents, all from the polytope $\Delta^\circ$ constructed in \S\ref{sec:olympus}; we have broken down this count by bundle type in Table \ref{tab:family-breakdown}. In contrast to \cite{McAllister:2024lnt}, where two of the five flux compactifications contained multiple de Sitter vacua that were widely separated in K\"ahler moduli space, we find that, in most cases where a flux compactification admits more than one vacuum, they sit at essentially the same point in K\"ahler moduli space but are spread out in complex structure moduli space. We have published the full details of the vacua in this landscape, including the flux quanta, moduli space coordinates, and control analysis for each vacuum, at \cite{HF}.

\begin{table}[t!]
\centering
\begin{tabular}{|c|c|c|c|}\hline
Word & Vacua & $\tau$-families & Parents \\\hline\hline
AAB/ABA & 464{,}147 & 33{,}662 & 64 \\\hline
BAA & 309{,}499 & 21{,}265 & 51 \\\hline
BBB & 385{,}440 & 25{,}509 & 41 \\\hline\hline
Total & 1{,}159{,}086 & 80{,}436 & 119 \\\hline
\end{tabular}
\caption{Counts of compensated candidate de Sitter vacua classified by word. As discussed above, the words AAB and ABA are related by $\sltz$ duality, and are counted as one physical type. Note that there are only 119 total parent flux choices represented in this table because each parent can have descendants of more than one word type.}
\label{tab:family-breakdown}
\end{table}

\begin{figure}[t!]
    \centering
    \includegraphics[width=\linewidth]{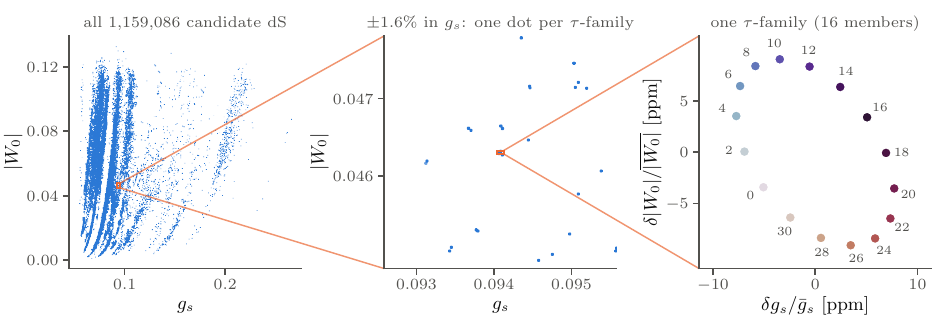}
    \caption{The scale of the microspacing between members of a fixed $\tau$-family. In the left-hand panel, we show the full landscape of vacua, as in Figure~\ref{fig:W0_gsM_scatter}. Next, in the center panel, we zoom in to show a small number of $\tau$-families, before on the right panel zooming in even further to show the members of a single $\tau$-family. Note that the relative spacing between the members of the family is invisible in the other two panels.}
    \label{fig:microspacing}
\end{figure}

The full landscape of vacua is shown graphically in Figure~\ref{fig:W0_gsM_scatter}, but the microspacings between members of the same $\tau$-family are far too small to be seen in that figure; we demonstrate the microspacing more clearly in Figure~\ref{fig:microspacing}.

%\FloatBarrier

In \cite{McAllister:2024lnt}, we presented thirty vacua across five flux compactifications.  In the present work, we now have several orders of magnitude more vacua, and so we can begin to study the \textit{distribution} of parameters in this landscape. In Table \ref{tab:parameters}, we have summarized the distribution of some of the most important of these parameters, and histograms are shown in Figure~\ref{fig:distributions}. Many of these parameters are noticeably improved relative to those of the vacua found in \cite{McAllister:2024lnt}; for instance, the largest $g_sM$ we have found is 3.45, more than thrice as large as in the previous work, and the $g_sM$ values of 918,829 vacua (79.3\%) are larger than the largest one found in \cite{McAllister:2024lnt}. Conversely, because of the large number of vacua, some will inevitably have rather undesirable control parameters; for instance, 14 have very light modes in Hubble units, with $m_{\text{min}}/H_{\text{dS}} \leq 1$.

\begin{table}[t!]
\centering
\begin{tabular}{|c|c|c|c|c|c|c|c|}\hline
Quantity & Min & $Q_1$ & Median & $Q_3$ & Max & Mean & Std.\ dev. \\\hline\hline
$\log_{10} V_0$ & $-26.58$ & $-22.68$ & $-21.96$ & $-21.21$ & $-18.11$ & $-21.95$ & $1.14$ \\\hline
$g_s M$ & $0.88$ & $1.07$ & $1.14$ & $1.24$ & $3.45$ & $1.18$ & $0.19$ \\\hline
$|W_0|$ & $0.001$ & $0.016$ & $0.027$ & $0.047$ & $0.133$ & $0.034$ & $0.024$ \\\hline
$\log_{10}|z_{\rm cf}|$ & $-10.24$ & $-8.56$ & $-8.12$ & $-7.75$ & $-6.03$ & $-8.15$ & $0.62$ \\\hline
$\mathcal{V}_E/10^5$ & $2.05$ & $4.91$ & $5.33$ & $5.80$ & $7.66$ & $5.32$ & $0.75$ \\\hline
$\log_{10}(m_{\rm min}/H_{\rm dS})$ & $-0.42$ & $1.08$ & $1.24$ & $1.41$ & $3.61$ & $1.25$ & $0.25$ \\\hline
\end{tabular}
\caption{Summary statistics for the distributions of the physical parameters shown in Figure~\ref{fig:distributions}, originating in 1,159,086 compensated candidate de Sitter vacua. For each parameter, we give the minimum, first and third quartiles, median, maximum, mean, and standard deviation; for parameters whose distribution ranges over multiple orders of magnitude, we study the distribution of the logarithms of the parameters. }
\label{tab:parameters}
\end{table}

\input{distributions_six_panels}

\FloatBarrier

We will spend the remainder of this section presenting six examples selected from this landscape. Their parameters, and a label for each vacuum, are given in Table \ref{tab:examples}. 

\begin{table}[t!]
\centering
\small
\begin{tabular}{|c|c|c|c|c|c|c|c|}\hline
Example & Word & $V_0$ & $g_s M$ & $|W_0|$ & $|z_{\rm cf}|$ & $\mathcal{V}_E/10^5$ & $m_{\rm min}/H_{\rm dS}$ \\\hline\hline
1 & AAB & $1.48\times 10^{-20}$ & $3.449$ & $0.0877$ & $3.38\times 10^{-7}$ & $2.05$ & $16.2$ \\\hline
2 & BAA & $8.18\times 10^{-21}$ & $2.965$ & $0.1068$ & $4.55\times 10^{-7}$ & $2.11$ & $66.0$ \\\hline
3 & ABA & $6.78\times 10^{-26}$ & $1.073$ & $0.0014$ & $5.78\times 10^{-11}$ & $7.57$ & $30.8$ \\\hline
4 & BAA & $1.55\times 10^{-22}$ & $2.093$ & $0.0104$ & $6.13\times 10^{-9}$ & $3.68$ & $26.2$ \\\hline
5 & BBB & $1.24\times 10^{-20}$ & $2.329$ & $0.0374$ & $5.28\times 10^{-8}$ & $3.05$ & $13.6$ \\\hline
6 & BAA & $1.09\times 10^{-22}$ & $1.135$ & $0.0325$ & $9.92\times 10^{-9}$ & $5.40$ & $33.5$ \\\hline
\end{tabular}

\caption{The six compensated candidate de Sitter vacua that will be discussed in the main text and their parameters.}
\label{tab:examples}
\end{table}

%\FloatBarrier

\input{ex1.tex}

\input{ex2.tex}

\input{ex3.tex}

\input{ex4.tex}

\input{ex5.tex}

\input{ex6.tex}

\section{Conclusions}\label{sec:conclusion} 
We have constructed a landscape of 1,159,086  
candidate de Sitter vacua in flux compactifications of type IIB string theory on Calabi-Yau orientifolds. This work involved significant  theoretical and computational advances over
our prior construction in \cite{McAllister:2024lnt}. 
Most importantly, we introduced \textit{compensator bundles}, which allowed us to construct flux compactifications with odd flux quanta, even though such quanta plausibly introduce anomalies 
in the absence of exotic O3-planes or nontrivial bundles 
on D7-brane worldvolumes \cite{Frey:2002hf,HM}.
Moreover, our landscape is organized into \textit{$\tau$-families} of nearly degenerate vacua, beginning to realize the microscopic spacings  anticipated in \cite{Bousso:2000xa}.
Finally, by working in a Calabi-Yau threefold allowing a comparatively large amount of D3-brane charge, we were able to find vacua in a much better-controlled parameter regime than that of \cite{McAllister:2024lnt}. 

Although
this work is a step 
towards establishing the existence of de Sitter vacua of weakly coupled type IIB string theory, it does not settle the question. 
Many of the subleading corrections considered here and in \cite{McAllister:2024lnt} are modeled rather than computed, and a final verdict may require more explicit computations of string amplitudes in warped flux backgrounds \cite{Alexandrov:2022mmy,Cho:2023mhw}.

While the question of their ultimate existence remains an open problem for the future, the potentials for the closed string sectors of these models, at least in the EFT we have worked in, are known rather explicitly.  It would be worthwhile  
to study the vacua constructed here 
in their own right, as was done in \cite{Engelhardt:2026yzk} for the nonsupersymmetric AdS vacua presented in \cite{McAllister:2024lnt}. Moreover, it would be valuable to understand the existence and properties of CFT duals, as initiated in \cite{Lust:2022lfc}.

Especially through the introduction of compensator bundles, this work  strengthens the foundations of a corner of the landscape of type IIB string theory. We hope that the vacua we have found will help to illuminate the nature of cosmology in quantum gravity.

\section*{Acknowledgements}
 
We thank Netta Engelhardt, Daniel Harlow, Bj\"orn Hassfeld, Shamit Kachru, Washington Taylor, and Ethan Torres for helpful discussions.  We are indebted to Bj\"orn Hassfeld for sharing his results about flux quantization.
LM, JM, and AS acknowledge the Aspen Center for Physics, which is supported by National Science Foundation grant PHY-2210452, for providing a productive environment where part of this work was performed.
The research of FC, NM, LM, and AS was supported by NSF grant PHY-2309456. NM was supported by a Boochever Fellowship at Cornell University. RN is a Pappalardo Postdoctoral Fellow in the MIT Department of Physics, and was also partly funded during this work by the Heising-Simons Foundation under grant no.~2023-4430. JM acknowledges support provided by the Office of the Vice Chancellor for Research and Graduate Education at the University of Wisconsin-Madison with funding from the Wisconsin Alumni Research Foundation, as well as support by the U.S. Department of Energy, Office of Science, Office of High Energy Physics, under Award Number DE-SC0017647. Some computations presented in this work employed MIT's subMIT cluster \cite{submit}. This research was performed using the compute resources and assistance of the UW–Madison Center for High Throughput Computing (CHTC) in the Department of Computer Sciences. Most of the vacua presented in this work were found and analyzed on CHTC resources \cite{https://doi.org/10.21231/gnt1-hw21}. We made use of AI (Claude Fable 5.2 and Claude Opus 5.5) to assist in the analysis and computations in this work, but the authors take responsibility for all the results reported here.
\FloatBarrier

\begin{appendix}
\addtocontents{toc}{\protect\setcounter{tocdepth}{1}}

\section{The Leading-Order EFT Revisited}\label{app:Dnew}

This appendix collects additional details concerning the leading order EFT introduced in \S\ref{sec:eft}. First, 
in Appendix~\ref{app:Wnp}, we define the superpotential in terms of the holomorphic K\"ahler coordinates on the orientifold. In Appendix~\ref{app:KM} we compute the corrected K\"ahler metric and its inverse, paying special attention to the mixing terms between the K\"ahler moduli and the axiodilaton. We combine these results in Appendix~\ref{app:SP} to compute the $F$-term scalar potential.

\subsection{The superpotential}\label{app:Wnp}

Let $B=X/\mathcal{I}$ denote the orientifold and $\pi:\, X\rightarrow B$ the quotient map. Since $h^{1,1}_-(X)=0$, every class in $H^2(X,\mathbb{Z})$ is $\mathcal{I}$-even and descends to $B$. Hence, we define a basis $\hat{\omega}_i\in H^2(B,\mathbb{Q})$ by requiring  
$\pi^*\hat{\omega}_i=\omega_i$, 
where $\lbrace\omega_i\rbrace$ is the basis
of $H^2(X,\mathbb{Z})$ introduced in \S\ref{sec:eft}, and is Poincar\'e dual on $X$ to the basis of (prime toric) divisors $\lbrace D_i\rbrace$ of $H_4(X,\mathbb{Z})$. We then write the K\"ahler form as
\begin{equation}
    \widehat{J} = \sum_{i=1}^{h^{1,1}}\, t^i\hat{\omega}_i\, ,
\end{equation}
where the $t^i$ are the same K\"ahler parameters as appearing in the expression \eqref{eq:KahlerFormX} for the K\"ahler form $J$ on $X$ since $\pi^*\widehat{J}=J$.
We also define the holomorphic coordinates
\begin{align}\label{eq:TiB}
    \widehat{T}_i  = \mathrm{e}^{-\phi}\, \widehat{\mathcal{T}}_i+\I\int_{\widehat{D}_i}\, C_4\,,
\end{align}
in terms of the image $\widehat{D}_i$ of $D_i$ with
\begin{equation}\label{eq:ReTiB}
    \widehat{\mathcal{T}}_i = \frac{1}{2}\int_{\widehat{D}_i}\, \widehat{J}\wedge \widehat{J}-\frac{m_i\, \chi({D}_i)}{48}+\frac{1}{2(2\pi)^2}\sum_{\mathbf{q}\in \mathcal{M}(X)}\, \bigl (\mathbf{q}\cdot\pi^*\widehat{D}_i\bigr )\, \mathscr{N}_{\mathbf{q}} \,\mathrm{Li}_2\Bigl((-1)^{\mathbf{\gamma}\cdot \mathbf{q}}\mathrm{e}^{-2\pi \mathbf{q}\cdot \mathbf{t}}\Bigr) \, ,
\end{equation}
with $m_i=2$ if $D_i$ is fixed pointwise, and $m_i=1$ otherwise.

The nonperturbative superpotential receives contributions from Euclidean D3-branes and gaugino condensation on stacks of D7-branes.
It can be expressed in terms of the holomorphic coordinates \eqref{eq:TiB} as
\begin{equation}\label{eq:WnpApp}
    W_{\mathrm{np}} = \sum_D\, \mathcal{A}_D\, \mathrm{e}^{- \frac{2\pi}{c_D} \widehat{T}_{\widehat{D}}}\, ,
\end{equation}
where the sum runs over rigid divisors.\footnote{As we explain below, the sum in our models can be limited to pure rigid prime toric divisors.}
For any such divisor $D$ contributing to \eqref{eq:Wnp_schematic}, we set $c_D=6$ if $D$ is wrapped by an O7-plane on which we put a stack of four D7-branes to cancel the D7-brane tadpole locally.
If $D$ is instead wrapped by a Euclidean D3-brane, we have $c_D=1$. We stress, however, that, because the physical space is the orientifold $B=X/\calI$, the action of the Euclidean D3-brane is effectively multiplied by a factor of $1/2$ from the perspective of the Calabi-Yau, see e.g. \cite{Kerstan:2012cy} for a discussion. This can be understood as follows: a divisor $D$ that maps to itself under $\calI$, but is not fixed pointwise, is simply a double cover of its image, i.e., $\widehat{T}_{\widehat{D}}=T_D/2$.
In fact, all prime toric divisors $D$ in our construction described in the main text that do not host O7-planes are of this type.
In contrast, a divisor $D$ hosting an O7-plane is fixed pointwise and thus satisfies $\widehat{T}_{\widehat{D}}=T_D$.
This ultimately leads to the expression \eqref{eq:Wnp_schematic} for the nonperturbative superpotential.

For all models discussed in the main text, the sum over divisors in \eqref{eq:WnpApp} ranges over so-called pure rigid prime toric divisors \cite{Demirtas:2021nlu}. In particular, pure rigidity means that their F-theory uplifts have trivial intermediate Jacobian \cite{Witten:1996hc}, see also \cite{Blumenhagen:2010ja,Jefferson:2022ssj}. This implies that the Pfaffians $\mathcal{A}_D$ are nonvanishing constants, which significantly simplifies the study of moduli stabilization in our setups.
We work in the normalization of \cite{McAllister:2024lnt} by setting
\begin{equation}\label{eq:PfaffNorm}
    \mathcal{A}_D = \sqrt{\frac{2}{\pi}}\frac{n_D}{4\pi^2}\,,
\end{equation}
where the constant $n_D$ can be expressed as an integral over worldsheet modes \cite{Alexandrov:2022mmy} and is expected to be an order-one number \cite{Kim:2023cbh}; the vacua presented in \S\ref{sec:examples} are found with $n_D = 1$, and we study the effects of different values of $n_D$ in \S\ref{sec:pfaff}.
To check pure rigidity in practice, we employ the results of \cite{Jefferson:2022ssj}.

Generally, we have more than $h^{1,1}$ distinct nonperturbative contributions in the sum in Eq.~\eqref{eq:WnpApp}. Let $\widehat{D}=\mathcal{Q}^i_D\, \widehat{D}_i\subset B$ be a divisor in $B$ with $D=\pi^{-1}(\widehat{D})\subset X$ its preimage in $X$. 
The instanton action cannot simply be the linear combination $\mathcal{Q}^i_D\, \widehat{T}_i$, since the $(\alpha')^2$ contribution $\sim \mathrm{e}^{-\phi}\chi(\widehat{D})$ in \eqref{eq:TiB} is nonlinear, i.e., $\chi(\widehat{D})\neq \mathcal{Q}^i_D\,\chi(\widehat{D}_i)$ in general. Due to the dilaton dependence, the compensating shift needs to involve $\tau$ by holomorphy, and thus the correct instanton action is given by
\begin{equation}\label{eq:TDtau}
    \widehat{T}_{\widehat{D}} = \mathcal{Q}^i_D\, \widehat{T}_i- \I \delta_{\widehat{D}}\,\tau\; , \quad \delta_{\widehat{D}} = \dfrac{1}{48}\bigl (\mathcal{Q}^i_D\, m_i\,\chi(\widehat{D}_i)-\chi({D}) \bigr )\, .
\end{equation}
This suggests a contribution $\partial_{\tau} W_{\mathrm{np}}$ to the axiodilaton $F$-term conditions.
Thus, we can compute the variation of the nonperturbative superpotential \eqref{eq:Wnp_schematic} with respect to the axiodilaton as
\begin{equation}\label{eq:dtauWnp}
    \partial_{\tau} W_{\mathrm{np}} = \sqrt{\frac{2}{\pi}}\frac{\I}{2\pi}\sum_D\,  \dfrac{\delta_{\widehat{D}}\, n_D}{c_D}\, \mathrm{e}^{- \frac{2\pi}{c_D} \widehat{T}_{\widehat{D}}}\, .
\end{equation}
We note that the shift $\delta_{\widehat{D}}$ simply vanishes for basis divisors, and hence $\partial_{\tau} W_{\mathrm{np}}$ only receives contributions from the out-of-basis divisors.

\subsection{The K\"ahler metric}\label{app:KM}

We consider the K\"ahler potential in Eq.~\eqref{eq:Kahlerpotential} and introduce the notation
\begin{align}
	\mathcal{V}=\mathcal{V}^{(0)}+\delta\mathcal{V}_{\mathrm{BBHL}}-\frac{1}{2}[\mathcal{F}-t^i\mathcal{F}_i]\; , \quad  \mathcal{T}_i= \mathcal{T}^{\mathrm{tree}}_i-\frac{\chi_i}{24}+\mathcal{F}_i\, ,
\end{align}
where $\mathcal{V}^{(0)}$ is the classical string-frame volume defined in \eqref{eq:Vst} and $\mathcal{T}_i$ are the corrected string-frame divisor volumes as defined in \eqref{eq:ReTi} with $\chi_i = \chi(D_i)$.
Furthermore, we write the tree level $(\alpha')^3$ correction as
\begin{equation}
    \delta\mathcal{V}_{\mathrm{BBHL}}= -\frac{\zeta(3)\chi(X)}{4(2\pi)^3}
\end{equation}
and the worldsheet instanton corrections as
\begin{equation}
	\mathcal{F}= -\frac{1}{(2\pi)^3}\sum_{\mathbf{q}\in \mathcal{M}(X)}\, \mathscr{N}_{\mathbf{q}}\, \mathrm{Li}_3((-1)^{\gamma\cdot \mathbf{q}}\mathrm{e}^{-2\pi \mathbf{q}\cdot \mathbf{t}})\, .
\end{equation}
We introduce shorthand notation for the derivatives:
\begin{equation}
    \mathcal{F}_i = \del_{t^i}\mathcal{F}\; ,\quad\mathcal{T}_{ij}= \del_{t^i}\mathcal{T}_j\; ,\quad \mathrm{etc}\, .
\end{equation}
We also use the following abbreviations from Appendix~D of \cite{McAllister:2024lnt}
\begin{gather}\label{eq:abbrev}
    y_i=\cT_{ij}t^j\; ,\quad \epsilon=(\cT_{ij}t^it^j-2\mathcal{V})^{-1}\; ,\quad \eta=\frac{6\mathcal{V}-\cT_{ij}t^it^j}{4\mathcal{V}}\, ,
\end{gather}
as well as the relations
\begin{equation}\label{eq:rels}
    (\cT^{-1})^{ij}y_j=t^i\; ,\quad \epsilon \,\cT_{ij}t^it^j=2\epsilon\mathcal{V}+1\, .
\end{equation}

We now extend the computations in Appendix~D of \cite{McAllister:2024lnt} by including the mixing between the K\"ahler moduli and the axiodilaton in the metric and superpotential.\footnote{Similar computations in the absence of worldsheet instantons have been presented in \cite{AbdusSalam:2020ywo,Cicoli:2021tzt}.}
We start with the K\"ahler derivatives
\begin{equation}\label{eq:conn}
    \cK_{T_i}=-\frac{t^i}{2s\,\mathcal{V}}\; ,\quad
    \cK_\tau=\frac{\I}{2s}\Bigl(4-\frac{t^i\cT_i}{\mathcal{V}}\Bigr) \, ,
\end{equation} 
where $s=\mathrm{Im}(\tau)=\mathrm{e}^{-\phi}$ and
\begin{equation}
    t^i\cT_i = 3\mathcal{V}-\frac{1}{24}t^i\chi(D_i)-3\delta \calV_{\mathrm{BBHL}}+\frac32\calF-\frac12 t^i\calF_i\, .
\end{equation}
From \eqref{eq:conn}, one first derives the K\"ahler moduli metric
\begin{equation}\label{eq:gTT}
    g_{i\bar j}=\cK_{T_i\overline T_j}=\frac1{4s^2}\Bigl[\frac{t^it^j}{2\mathcal{V}^2}-\frac{(\cT^{-1})^{ij}}{\mathcal{V}}\Bigr]\, ,
\end{equation}
which agrees with Appendix~D.1 of \cite{McAllister:2024lnt}.
The mixing terms of the K\"ahler moduli with the axiodilaton are given by
\begin{equation}\label{eq:gtauT}
    \cK_{\tau\overline T_j}=-\frac{\I}{4s^2\mathcal{V}}\Bigl[\Bigl(1-\frac{t^i \cT_i}{2\mathcal{V}}\Bigr)t^j+(\cT^{-1})^{jk}\cT_k\Bigr],\qquad \cK_{T_j\bar\tau}=\overline{\cK_{\tau\overline T_j}}\, ,
\end{equation}
and
\begin{equation}\label{eq:gtautau}
    \cK_{\tau\bar\tau}=\frac1{4s^2}\Bigl[4-\frac{2\, t^i \cT_i}{\mathcal{V}}-\frac{\cT_i(\cT^{-1})^{ij}\cT_j}{\mathcal{V}}+\frac{(t^i \cT_i)^2}{2\mathcal{V}^2}\Bigr]\, .
\end{equation}

The inverse metric for the K\"ahler moduli is given by 
\begin{equation}\label{eq:ginv}
    g^{i\bar j}=4s^2\mathcal{V}\bigl[\epsilon\,y_iy_j-\cT_{ij}\bigr]\, .
\end{equation}
The full inverse K\"ahler metric can then be written as
\begin{equation}\label{eq:blockinv}
    \cK^{\tau\bar\tau}=\frac1S\; ,\quad
    \cK^{T_i\bar\tau}=-\frac{c_i}S\; ,\quad
    \cK^{\tau\bar T_j}=-\frac{\overline{c_j}}S\; ,\quad
    \cK^{T_i\bar T_j}=g^{i\bar j}+\frac{c_i\,\overline{c_j}}S\,  ,
\end{equation}
where we defined
\begin{equation}\label{eq:cSvalues}
    c_i=\I\,(\cT_i-2\epsilon\mathcal{V}\,y_i)\; ,\quad  \nu=3+4\epsilon\mathcal{V}\,\eta\; ,\quad S=\frac{4-\nu}{4s^2} \, .
\end{equation}

\subsection{The scalar potential}\label{app:SP}

Next, we plug these expressions into the $F$-term scalar potential \eqref{eq:VF}, which leads to
\begin{equation}\label{eq:VFcorrApp}
    V_F=\mathrm{e}^{\cK}\Bigl[g^{i\bar j}D_{T_i}W\,\overline{D_{T_j}W}+ \cK^{\tau\bar\tau}|D_\tau W-c_iD_{T_i}W|^2+g^{a\bar b}D_aW\,\overline{D_bW}-3|W|^2\Bigr]\, .
\end{equation}
Due to the $\tau$-dependence in \eqref{eq:TDtau}, the $F$-term for $\tau$ also receives contributions from $W_{\rm np}$. Using
Eq.~\eqref{eq:dtauWnp}, we have 
\begin{equation}\label{eq:DWtau}
    D_\tau W=\partial_\tau W_{\rm flux}+\partial_\tau W_{\rm np}+\frac{\I}{2s}\Bigl(4-\frac{t^i\cT_i}{\mathcal{V}}\Bigr)W\, .
\end{equation}
Combining this expression with the K\"ahler moduli $F$-terms, we arrive at the effective $F$-term for $\tau$
\begin{equation}
    D_\tau W-c_iD_{T_i}W = \partial_\tau W_{\rm flux}+\partial_\tau W_{\rm np}-c_i\,\partial_{T_i}W+\frac{\I}{2s}(4-\nu)\,W\, ,
\end{equation}
where we used \eqref{eq:rels} and the relation
\begin{equation}
    t^i c_i=\I \bigl (t^i \cT_i-\nu\,\mathcal{V}\bigr )\, .
\end{equation}
From these expressions, using manipulations similar to those presented in \cite{McAllister:2024lnt}, one can derive analytic expressions for the gradient and Hessian of the potential in \eqref{eq:VFcorrApp}.

\section{Control Analysis}
\label{app:corr}
In \cite{McAllister:2024lnt} we argued for perturbative control over our thirty candidate de Sitter vacua by numerically estimating the size of certain control parameters; in this section, we repeat that analysis for the landscape of 1,159,086 compensated candidate de Sitter vacua presented here. The parameters we consider are: \begin{itemize}
    \item The actions of various divisors omitted from the nonperturbative superpotential.
    \item The slopes of the exponentially decaying series of $\alpha'$ corrections to the K\"ahler potential originating from potent curves in the $h^{1,1}(X)$-dimensional Mori cone.
    \item Upper and lower bounds on numerical values of the Pfaffians $\mathcal{A}_D$ for pure rigid divisors contributing to the nonperturbative superpotential for which the vacua remain de Sitter minima.
    \item Models for the effect of string loop corrections on the K\"ahler potential and canonical K\"ahler coordinates.
    \item Models for the effect of strong warping in the bulk of the Calabi-Yau and in the Klebanov-Strassler throat.
\end{itemize}
We have listed the control parameters for each of the vacua presented in the main text in Table \ref{tab:control_examples}, and will spend the remainder of this section defining the various quantities in this table. We refer the reader to \cite{McAllister:2024lnt} for full details on the various definitions, and will only give schematic definitions here. 

\begin{table}[t]
\centering
\small
\begin{tabular}{|c|c|c|c|c|c|c|}\hline
Parameter & Ex.~1 & Ex.~2 & Ex.~3 & Ex.~4 & Ex.~5 & Ex.~6 \\\hline\hline
$S^{\rm ED3}_{\rm min}$ & $5.540$ & $5.386$ & $10.685$ & $8.048$ & $6.768$ & $7.310$ \\\hline
$S^{\lambda\lambda}_{\rm min}$ & $4.412$ & $4.258$ & $9.557$ & $6.920$ & $5.640$ & $6.182$ \\\hline
$S_{\rm retain}$ & $12.980$ & $12.849$ & $18.309$ & $15.556$ & $14.290$ & $14.922$ \\\hline
$S^{\rm prime}_{\rm min,omit}$ & $1{,}140$ & $1{,}200$ & $4{,}545$ & $2{,}332$ & $1{,}942$ & $3{,}393$ \\\hline
$S^{\rm aut}_{\rm min}$ & $14{,}868$ & $15{,}163$ & $34{,}480$ & $21{,}611$ & $19{,}092$ & $27{,}653$ \\\hline
$S^{\rm prime}_{\rm min,omit}/S_{\rm retain}$ & $87.9$ & $93.4$ & $248.3$ & $149.9$ & $135.9$ & $227.4$ \\\hline
$S^{\rm aut}_{\rm min}/S_{\rm retain}$ & $1{,}145$ & $1{,}180$ & $1{,}883$ & $1{,}389$ & $1{,}336$ & $1{,}853$ \\\hline
$\mathrm{Vol}_s(\mathcal{C}_{\rm min})$ & $1.435$ & $1.355$ & $1.015$ & $1.353$ & $1.304$ & $0.961$ \\\hline
$\lambda$ & $\leq2.750$ & $\leq2.590$ & $\leq2.156$ & $\leq2.590$ & $\leq2.491$ & $\leq2.020$ \\\hline
$n_D^{\rm min}$ & $\leq0.0643$ & $0.424$ & $\leq0.00200$ & $0.0018$ & $0.00392$ & $0.00280$ \\\hline
$n_D^{\rm max}$ & $10^{4}$ & $10^{4}$ & $10^{4}$ & $10^{4}$ & $10^{4}$ & $10^{4}$ \\\hline
$\epsilon^{\mathcal{N}=2}_{g_s}$ & $2.6\times10^{-3}$ & $1.2\times10^{-3}$ & $1.7\times10^{-8}$ & $1.0\times10^{-4}$ & $1.5\times10^{-4}$ & $5.8\times10^{-8}$ \\\hline
$\epsilon^{\rm self}_{g_s}$ & $0.0128$ & $0.0138$ & $0.00274$ & $0.00522$ & $0.00786$ & $0.00654$ \\\hline
$\epsilon^{\rm curve}_{g_s}$ & $0.105$ & $0.0982$ & $0.0194$ & $0.0465$ & $0.0592$ & $0.0317$ \\\hline
$\max\eps^{(D)}$ & $8.4\times10^{-5}$ & $1.2\times10^{-4}$ & $2.1\times10^{-5}$ & $5.7\times10^{-5}$ & $7.3\times10^{-5}$ & $5.6\times10^{-5}$ \\\hline
$\max(g^i_{\mathcal{N}=1})$ & $0.312$ & $0.310$ & $0.128$ & $0.204$ & $0.235$ & $0.171$ \\\hline
$g^X_{\mathcal{N}=1}$ & $0.104$ & $0.101$ & $0.043$ & $0.070$ & $0.080$ & $0.054$ \\\hline
\end{tabular}

\caption{Control parameters of the compensated candidate de Sitter vacua presented in \S\ref{sec:examples}. The upper and lower bounds on the Pfaffian numbers are the result of numerical scans, and as discussed in \S\ref{sec:pfaff} below must be interpreted carefully.}
\label{tab:control_examples}
\end{table}

The distributions of the parameters discussed here over all 1,159,086 vacua in our landscape are shown in Figures \ref{fig:control_W} through \ref{fig:control_warp}.  Qualitatively, these distributions are similar to what was observed in \cite{McAllister:2024lnt}; as shown in Table \ref{tab:appA_vs_2024}, most parameters here are on average better controlled than those reported in the earlier work, with one notable exception: the lower bound on the Pfaffian numbers for which the vacua remain well-controlled de Sitter candidates. We will discuss this result in more detail in \S\ref{sec:pfaff} below.  

\begin{table}[t!]
\centering
\small
\centering
\begin{tabular}{|c|c|c|c|c|}\hline
Quantity & Median & Range & Range in~\cite{McAllister:2024lnt} & Comparison \\\hline\hline
$S^{\rm ED3}_{\rm min}$ & $7.62$ & $5.22$--$10.69$ & $6.05$--$9.20$ & 2.4\% below \\\hline
$S^{\lambda\lambda}_{\rm min}$ & $6.50$ & $4.09$--$9.56$ & $4.12$--$7.35$ & 14 vacua below \\\hline
$S_{\rm retain}$ & $15.26$ & $12.67$--$18.31$ & $11.47$--$17.63$ & 99.8\% inside \\\hline
$S^{\rm prime}_{\rm min,omit}$ & $3{,}408$ & $1{,}140$--$4{,}761$ & $492$--$931$ & all better \\\hline
$S^{\rm aut}_{\rm min}$ & $27{,}421$ & $14{,}868$--$34{,}743$ & $1{,}943$--$6{,}018$ & all better \\\hline
$\mathrm{Vol}_s(\mathcal{C}_{\rm min})$ & $0.998$ & $0.855$--$1.461$ & $0.795$--$0.971$ & none worse \\\hline
$\lambda$ & $2.071$ & $1.878$--$2.805$ & $1.640$--$1.776$ & all better \\ \hline$n_D^{\rm min}$ &  $4.1\times10^{-3}$ &  $10^{-3}$--$1$ &  $10^{-3}$ &  $\leq 89.8\%$ worse \\\hline
$n_D^{\rm max}$ & $10^{4}$ & $1$--$10^{4}$ & $10^{4}$ & 8.9\% worse \\\hline
$\epsilon^{\mathcal{N}=2}_{g_s}$ & $1.2\times10^{-7}$ & $1.5\times10^{-9}$--$1.7\times10^{-2}$ & $3.1\times10^{-8}$--$5.3\times10^{-3}$ & 21 vacua worse \\\hline
$\epsilon^{\rm self}_{g_s}$ & $0.0059$ & $0.0027$--$0.0149$ & $0.0046$--$0.0147$ & 14 vacua worse \\\hline
$\epsilon^{\rm curve}_{g_s}$ & $0.031$ & $0.019$--$0.105$ & $0.039$--$0.054$ & 1.1\% worse \\\hline
$\max\eps^{(D)}$ & $4.4\times10^{-5}$ & $1.4\times10^{-5}$--$1.8\times10^{-4}$ & $5.2\times10^{-5}$--$2.3\times10^{-4}$ & none worse \\\hline
$\max g^i_{\mathcal{N}=1}$ & $0.169$ & $0.128$--$0.312$ & $0.244$--$0.374$ & none worse \\\hline
$g^X_{\mathcal{N}=1}$ & $0.055$ & $0.043$--$0.104$ & $0.116$--$0.245$ & all better \\\hline
\end{tabular}

\caption{Comparison between the distribution of control parameters in the 1,159,086 compensated candidate de Sitter vacua presented in \S\ref{sec:examples}, and the corresponding quantities for the thirty candidate de Sitter vacua presented in \cite{McAllister:2024lnt}. All of the distributions are qualitatively similar except for those of the lower bounds $n_D^{\mathrm{min}}$ on the allowed values of the Pfaffian numbers; we will discuss this trend in detail in Appendix~\ref{sec:pfaff}.}
\label{tab:appA_vs_2024}
\end{table}

\subsection{Convergence of the nonperturbative superpotential}

The nonperturbative superpotential takes the form given in Eq.~\eqref{eq:Wnp_schematic}, 
\begin{equation}\label{eq:wnp_control}
    W_{\mathrm{np}} = \sum_D \mathcal{A}_D \mathrm{e}^{-S_{\widehat{D}}}\, ,
\end{equation}
where we have defined the instanton action
\begin{equation}
    S_{\widehat{D}} = 2\pi \frac{T_{\widehat{D}}}{c_D}\, .
\end{equation}

Throughout this paper, we truncate this infinite sum to consist of the $h^{1,1}(X)=347$ pure rigid prime toric divisors that do not intersect the conifold. The first step in our control analysis is to verify that this truncation is valid; we do so by computing the quantities:
\begin{itemize}
    \item $S_{\mathrm{min}}^{\mathrm{ED3}}$, the smallest action of a Euclidean D3-brane contributing to the truncated nonperturbative superpotential.
    \item $S_{\mathrm{min}}^{\lambda\lambda}$, the smallest action of a gaugino condensate term on an $\mathrm{SO}(8)$ stack.
    \item $S_{\mathrm{retain}}$, the largest action retained in the truncated nonperturbative superpotential.
    \item $S_{\mathrm{min,omit}}^{\text{prime}}$, the smallest action of an instanton hosted on a prime toric divisor that is not retained in the nonperturbative superpotential.
    \item $S_{\mathrm{min}}^{\mathrm{aut}}$, the smallest action of an instanton hosted on one of the autochthonous divisors that can be computed with the methods of \cite{Demirtas:2021nlu,Gendler:2022ztv}.
\end{itemize}
The distributions of these quantities are shown in Figure~\ref{fig:control_W}.

\input{control_W}

We claim that the truncation is justified if the retained terms are the dominant contributions to the sum in Eq.~\eqref{eq:wnp_control}, i.e.~if $S_{\mathrm{retain}} \ll \operatorname{min}(S_{\mathrm{min,omit}}^{\text{prime}},S_{\mathrm{min}}^{\mathrm{aut}})$; we find that this is true in all 1,159,086 vacua.

\subsection{Convergence of the K\"ahler potential}
\label{sec:control_K}
As with the superpotential, the K\"ahler potential in Eq.~\eqref{eq:Kahlerpotential} contains an infinite sum, and once again we truncate this to a finite number of terms. This time we sum over curves in the Mori cone of $X$, weighted by their genus-zero GV invariants, and especially at large $h^{1,1}$ computing these GV invariants is an onerous computational task \cite{CMS}.

As discussed in \S\ref{sec:olympus}, each reported vacuum incorporates the effect of a large number of nilpotent curves, but no potent curves; we assess the convergence of the K\"ahler potential by quantifying the effect of all known potent curves, i.e.~curves $\calC$ for which all multiples $n\calC$ have nonvanishing genus-zero GV invariant. We have assembled a family of 2,766 potent curves, along each of which we have computed the GV invariants $\calN_{\calC},\calN_{2\calC},\cdots,\calN_{10\calC} $ of the multiples of that curve up to $n=10$. These curves span a 249-dimensional sublattice of the full Mori cone of $X$. We quantify the convergence of the K\"ahler potential along a potent ray by computing the quantities
\begin{align}
    \xi_{n}(\calC) = \Big|\calN_{n\calC}\exp\left[-2\pi n \operatorname{Vol}(\calC)\right]\Big|\, .
\end{align}
If the series associated to a potent ray $\calC$ converges, $\log\xi_n(\calC)$ should be linear in $n$ with a negative slope, as shown in the rainbow plot in e.g.~Figure~\ref{fig:ex1convergence}.

We assign two control parameters to the K\"ahler series: the minimum string-frame volume $\operatorname{Vol}_s(\calC_{\mathrm{min}})$ of any potent curve, and the largest factor $\lambda$ by which the string-frame K\"ahler parameter $t_{\mathrm{dS}}$ of the de Sitter vacuum can be rescaled such that the series $\calN(n\calC)e^{-2\pi n t_{\mathrm{dS}} \cdot \calC/\lambda}$ converges for all potent rays $\calC$ that we have found.
We have only computed a finite subset of all potent rays, so the $\lambda$ value we compute provides an upper bound on the true value. The distributions of $\operatorname{Vol}_s(\calC_{\mathrm{min}})$ and $\lambda$ are shown in Figure~\ref{fig:control_K}.

\input{control_K}

We claim that the K\"ahler potential converges if $\operatorname{Vol}_s(\calC_{\mathrm{min}})>0.5$ and $\lambda>1$; this condition is met in all 1,159,086 vacua.  

\subsection{Scans over Pfaffian numbers}
\label{sec:pfaff}
In the main text, we took the Pfaffian numbers $\mathcal{A}_D$ in Eq.~\eqref{eq:Wnp_schematic} to be given by
\begin{align}\label{eq:pfaffnorm}
    \mathcal{A}_D = \sqrt{\frac{2}{\pi}} \frac{1}{4\pi^2}\, .
\end{align}

However, this value was argued for from considerations of mirror symmetry, rather than derived from first principles; indeed,  
we know of no rigid divisors 
in Calabi-Yau threefolds for which these Pfaffian numbers have been computed, although progress has been made in e.g. \cite{Kim:2022jvv,Alexandrov:2022mmy,Kim:2022uni,Kim:2023cbh}. We compensate for this by introducing a free parameter $n_D$, and considering the effects of rescaling the Pfaffians to
\begin{align}
    \mathcal{A}_D \to \sqrt{\frac{2}{\pi}} \frac{n_D}{4\pi^2}\, .
\end{align}

In \cite{McAllister:2024lnt}, we took $n_D$ to be the same for all $D$,\footnote{\cite{McAllister:2024lnt} also included partial results on inhomogeneous Pfaffian scans, where the $n_D$ were not all equal; we do not include those effects here, for want of a theory specifying how they should be computed.} and found that the candidate de Sitter vacua persist for all $n_D$ in the range $10^{-3}\leq n_D \leq 10^4$. However, this was a slight overstatement: at small $n_D$, the vacua acquire negative $\alpha'$-corrected divisor volumes. Thus, while the potential retains \textit{some} critical point until the published lower bound, by $n_D=10^{-3}$ the configurations are no longer plausibly well-controlled vacua.

Here, we impose a much stricter set of requirements.  We end a Pfaffian scan when any of the following conditions is met:
\begin{itemize}
    \item The minimum ceases to exist.
    \item The minimum leaves the vex-extended\footnote{See \cite{MacFadden:2512.14817} for recent progress in characterizing vex phases.} toric K\"ahler cone.
    \item The smallest instanton action becomes negative.
    \item The vacuum energy of the minimum becomes negative, so that the vacuum becomes a non-supersymmetric AdS vacuum instead of a de Sitter vacuum.
    \item The scan encounters a numerical stall.\footnote{This usually occurs only for vacua with very small $W_0$. All such vacua that stalled above the $\calA_D = 1/16\pi^2$ prediction of \cite{Alexandrov:2022mmy} were re-run with much slower, higher-precision tools to determine whether or not they persisted to this threshold.}
\end{itemize}
We list the lowest allowed values of $n_D$ under these rules for the five compactifications constructed in \cite{McAllister:2024lnt} in Table \ref{tab:2024pfaff}.   

\begin{table}[t]
\centering
\begin{tabular}{|c|c|c|c|}\hline
Example Number in \cite{McAllister:2024lnt} & $(h^{1,1},h^{2,1})$ & $S_{\rm min}$ &  $n_D^{\rm min}$, current rules \\\hline\hline
1  & $(150,8)$ & $6.31$  & $2.79\times10^{-3}$ \\\hline
2  & $(150,8)$ & $7.29$  & $1.04\times10^{-3}$ \\\hline
3  & $(150,8)$ & $5.88$  & $3.72\times10^{-3}$ \\\hline
4  & $(93,5)$ & $4.08$  & $2.03\times10^{-2}$ \\\hline
5  & $(93,5)$ & $4.80$  & $1.06\times10^{-2}$ \\\hline
\end{tabular}
\caption{Smallest allowed values of the Pfaffian numbers $n_D$ for the  candidate de Sitter vacua constructed in \cite{McAllister:2024lnt} under the rules used here. Each of these vacua was reported as persisting until $n_D = 10^{-3}$, but under the current rules each would have a higher minimum value $n_D^{\rm min}$. In each case, $n_D^{\rm min}$ is set by the value of $n_D$ at which the smallest instanton action becomes negative, so we also list the smallest action $S_{\rm min}$ at $n_D=1$.}
\label{tab:2024pfaff}
\end{table}

In our much larger landscape, the results are less uniform; after scanning over all 1,159,086 compensated candidate de Sitter vacua with the stricter requirements used here, we find that most vacua do not persist over the full range reported in \cite{McAllister:2024lnt}. We find that 	91.1\% of compensated candidate de Sitter vacua persist to $n_D = 10^4$, but only 10.2\% of vacua persist to $n_D = 10^{-3}$. The distributions of the lower and upper bounds on $n_D$ are plotted in Figure~\ref{fig:control_pfaff}.

\input{control_pfaff}

At fixed complex structure parameters, shrinking the Pfaffians has the effect of increasing $W_0$ and vice versa; thus, again at fixed complex structure, one should expect raising $n_D$ to eventually take us from a de Sitter minimum to a runaway, and conversely one should expect decreasing $n_D$ to take us to a non-supersymmetric AdS vacuum. While we do not hold the complex structure sector fixed while scanning over Pfaffian numbers, and instead re-solve in the full complex structure and K\"ahler moduli space at each step, this intuition holds for increasing $n_D$. 

Conversely, shrinking $n_D$ leads to less uniform behavior. We have found that, because we re-solve the complex structure sector with each step, some families do not behave as expected, and end up turning into runaways instead of metastable vacua. Moreover, many vacua leave the vex cone of $\Delta^\circ$ while still totally healthy. While these are recorded as failures, they represent a limitation of our computational abilities rather than of the vacua themselves; we expect that, were we able to follow this class of vacua out of the vex cone and into genuinely nontoric phases, they would remain healthy until smaller values of $n_D$ than those reported here.

Other than the value \eqref{eq:ourpfaffnorm} of $\mathcal{A}_{D}$ we have used throughout the text, the only other value of $\mathcal{A}_{D}$ that we know to have been put forward in the literature is
\begin{align}
    \mathcal{A}_{D} = \frac{1}{16\pi^2}\, ,
\end{align}
proposed in \cite{Alexandrov:2022mmy}. This is close enough to our central value that 94.9\% of vacua survive, including all but one of the six examples in \S\ref{sec:examples}; the example in \S\ref{sec:ex2} crosses $V_0=0$ and becomes a non-supersymmetric AdS vacuum at $n_D = 0.424$. 

Thus, while at first glance our vacua seem much less robust to small Pfaffian numbers than those of \cite{McAllister:2024lnt}, the actual difference is not large; by the rules we used here, a bigger fraction of our vacua reach $n_D=10^{-3}$ than in \cite{McAllister:2024lnt}, none of whose vacua reach that bar.

\subsection{Corrections to the K\"ahler potential}\label{sec:corrections_kahler}

Throughout this paper, we work to leading order in $g_s$ in the K\"ahler potential and in the definition of the holomorphic K\"ahler coordinates, as described in \S\ref{sec:eft} above. In general, we expect this EFT to be corrected by an infinite series of $g_s$-suppressed corrections, which are at this stage unknown, although see e.g. \cite{Kim:2023cbh,Kim:2023eut,Kim:2023sfs,Cho:2023mhw} for progress towards computing them.  We attempt to quantify the size of these corrections by computing the following control parameters:
\begin{itemize}
    \item $\eps^{\calN=2}_{g_s}$, the $g_s$-suppressed Euclidean D1-brane corrections to the K\"ahler potential inherited from the unorientifolded $\calN=2$ theory, as computed in \cite{Robles-Llana:2006hby,Robles-Llana:2007bbv}.
    \item $\eps^{\mathrm{self}}_{g_s}$, a model for the \emph{self-correction} to the holomorphic K\"ahler coordinates, i.e.~a model for corrections to the $T_D$ that explicitly depend on the lower-order expressions for the $T_D$ themselves; corrections of this form were modeled in e.g. \cite{Berg:2004ek,Berg:2005ja}.
    \item $\eps^{\mathrm{curve}}_{g_s}$, a  model for the \emph{curve correction} to the holomorphic K\"ahler coordinates, originating from winding modes wrapped on curves on the intersection between two divisors hosting nonperturbative effects. While the 347 divisors that contribute to the nonperturbative superpotential in our models feature no toric curves that can host winding modes, as in \cite{McAllister:2024lnt} we conservatively model the potential effects of these corrections by using the absolute value of the complexified volume of the smallest potent curve among the 2,766 potent rays we have found. 
\end{itemize}
We claim that loop corrections to the K\"ahler potential are plausibly well-controlled if all three of these control parameters are much less than one. 
The distributions of these quantities are shown in Figure~\ref{fig:control_loop}.

\input{control_loop}

\subsection{The effects of strong warping}
In flux compactifications, the physical metric on the Calabi-Yau orientifold is not the Ricci-flat Calabi-Yau metric, but instead a warped metric \cite{Giddings:2001yu}; this warping is especially strong in KKLT, where it is used to construct the Klebanov-Strassler throat hosting the antibrane. While we do not even know a closed form for the Ricci-flat metric, we can use techniques from toric geometry to compute divisor volumes in that metric, at least for the toric divisors considered here. In the warped metric, even those simple calculations are much less clear, and exact formulas for basic physical observables remain unknown; this is the origin of the \textit{singular bulk problem} \cite{Carta:2019rhx,Gao:2020xqh,Carta:2021lqg}. We quantify the effects of warping by computing: 
\begin{itemize}
    \item $\eps^{(D)}$, a model for how strongly nonperturbative effects hosted on the divisor $D$ affect the tip of the Klebanov-Strassler throat.
    \item $g_{\calN=1}^{i}$, a measure of the $\calN=1$ effects of warping on the divisor $D_i$.
    \item $g_{\calN=1}^X,$ a measure of the $\calN=1$ effects of warping on the entire Calabi-Yau threefold $X$.
\end{itemize}
The distributions of these parameters are shown in Figure~\ref{fig:control_warp}.
\input{control_warp}

We claim that the effects of warping are under perturbative control if all three of these parameters are less than one, a condition that is met in all our vacua.

\bibliographystyle{utphys}
\bibliography{refs}

\end{appendix}
\end{document}

%% file: distributions_six_panels.tex
\begin{figure}[p]
\centering
\begin{subfigure}[t]{0.48\textwidth}
\centering
\includegraphics[width=\textwidth]{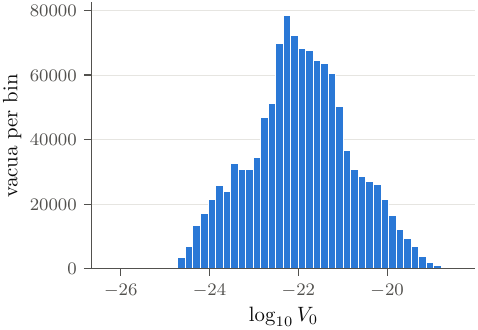}
\caption{}
\label{fig:laptop_hist_V}
\end{subfigure}
\hfill
\begin{subfigure}[t]{0.48\textwidth}
\centering
\includegraphics[width=\textwidth]{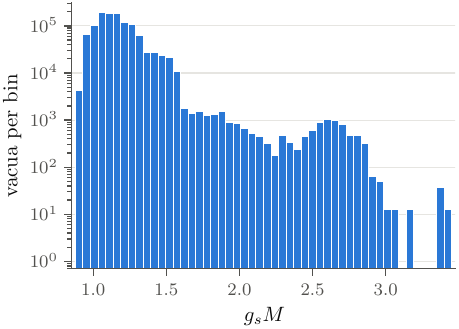}
\caption{}
\label{fig:laptop_hist_gsM}
\end{subfigure}
\\[1ex]
\begin{subfigure}[t]{0.48\textwidth}
\centering
\includegraphics[width=\textwidth]{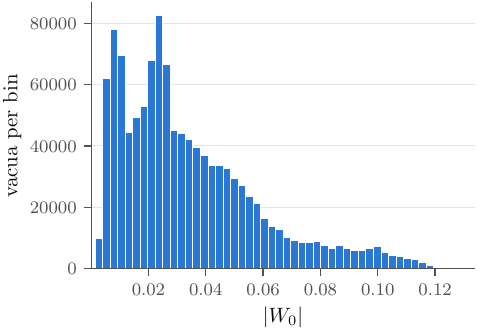}
\caption{}
\label{fig:laptop_hist_W0}
\end{subfigure}
\hfill
\begin{subfigure}[t]{0.48\textwidth}
\centering
\includegraphics[width=\textwidth]{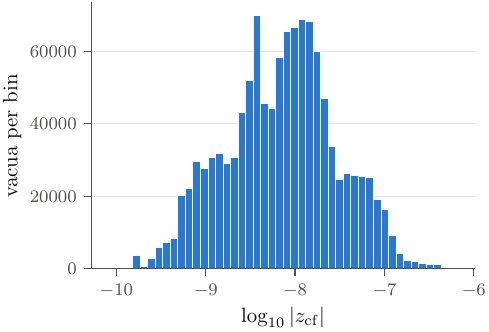}
\caption{}
\label{fig:laptop_hist_zcf}
\end{subfigure}
\\[1ex]
\begin{subfigure}[t]{0.48\textwidth}
\centering
\includegraphics[width=\textwidth]{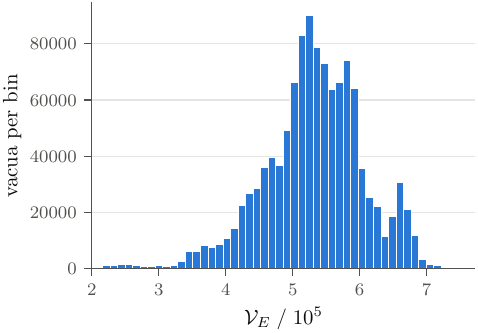}
\caption{}
\label{fig:laptop_hist_VE}
\end{subfigure}
\hfill
\begin{subfigure}[t]{0.48\textwidth}
\centering
\includegraphics[width=\textwidth]{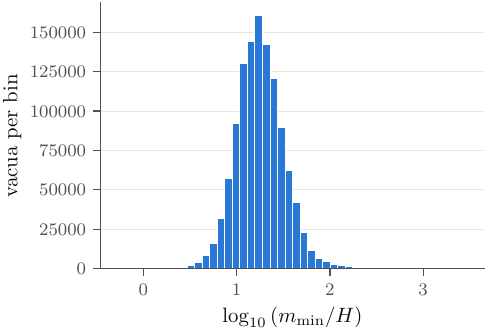}
\caption{}
\label{fig:laptop_hist_mH}
\end{subfigure}

\caption{Distributions of the physical parameters of 1,159,086 compensated candidate de Sitter vacua. We show the distributions of (a) $V_0$ (b) $g_sM$ (c) $|W_0|$ (d) $|z_{\text{cf}}|$ (e) $\calV_E$ and (f) $m_{\text{min}}/H$. Summary statistics of these distributions are given in Table \ref{tab:parameters}.}
\label{fig:distributions}
\end{figure}

%% file: ex1.tex
\subsection{Example 1: $g_sM = 3.45$, $|W_0| = 0.088$}
\label{sec:ex1}
We begin with the flux compactification with the largest $g_sM$ in our landscape. Consider the flux vectors
\begin{align}
    \vec{f} &= (18, -114, -80, 8, 49, -9, 26, 1, -4, 35, 14, 65, 0, 13, 21, -3, 16, 7, 8, 4, -1, 15, 6, 8)\, ,\\[0.5em]
    \vec{h} &=  (0, -20, 1, -3, -1, 2, -3, -3, 7, -3, 3, -4, 0, 0,0,0,0,0,0,0,0,0,0,0)\, .
\end{align}

There exists a triangulation for the mirror $\Delta$ of $\Delta^\circ$ for which these fluxes furnish an offset coni-PFV obtained from a parent with
\begin{equation}
    M^a = (13, 21, -3, 16, 7, 8, 4, -1, 15, 6, 8) \, , \quad K_a = (-20, 1, -3, -1, 2, -3, -3, 7, -3, 3, -4)\, ,
\end{equation}
and the offset parameter is
\begin{equation}
    c^a = \frac{1}{504}\left(0,742,146,378,45,212,190,0,203,21,-434\right)\, .
\end{equation}
This is a virtual parent with singular $N_{\alpha\beta}$, so that there is no longer a unique choice of $p^a$; one convenient choice of $p$-vector is given by
\begin{equation}\label{eq:ex1p}
    p^a = \frac{1}{12}\left(0,26,76,11,17,28,42,58,6,3,2\right)\, .
\end{equation}
These fluxes contribute 334 units of D3 charge, so we satisfy Gauss's law with a single antibrane and the 28 units of D3 charge carried by the compensator bundle described in \S\ref{sec:compD0}; one can check that the appropriate compensator bundle for these fluxes is AAB. The conifold flux quanta are
\begin{align}
    M = 13\, , \quad  K' = 13\, .
\end{align}

From these fluxes, one can assemble the Gukov-Vafa-Witten superpotential straightforwardly. Along the oPFV locus defined by the choice of $p$-vector in Eq.~\eqref{eq:ex1p}, the leading terms are
\begin{align}
    \sqrt{8\pi^5}W_{\mathrm{oPFV}} &= -(0.54 + 28.39 \I) \mathrm{e}^{2\pi \I \t/12} - (14.76 + 37.13\I)\mathrm{e}^{4\pi \I \tau/12}\nonumber\\[0.3em]
    & \quad + (42.96-27.69\I)\mathrm{e}^{6\pi \I \tau/12} + \ldots\, .
\end{align}
Using the oPFV minimum for this potential and a KKLT point in this conifold class as the starting point for a numerical search, we find a supersymmetric AdS precursor with complex structure parameters 
\begin{align}
    g_s = 0.289 \, ,\quad |z_{\mathrm{cf}}| = 1.03\times10^{-6}\, ,\quad |W_0| = 0.075\, ,\quad g_sM  = 3.76\, ,
\end{align}
and $\alpha'$-corrected Einstein-frame Calabi-Yau volume
\begin{equation}
    \calV_E = 1.97\times 10^{5}\, .
\end{equation}

\begin{figure}[t!]
    \centering
    \includegraphics[width=0.90\linewidth]{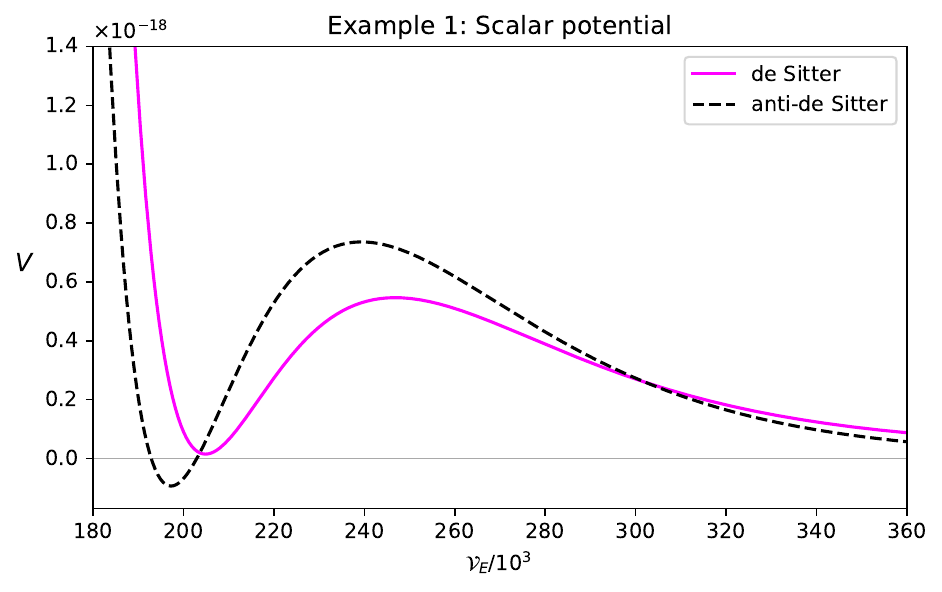}
    \caption{Potential for the K\"ahler moduli along the overall volume direction before and after uplift for the vacuum in \S\ref{sec:ex1}.}
    \label{fig:ex1V}
\end{figure}

\begin{figure}[t!]
    \centering
    \includegraphics[width=.90\linewidth]{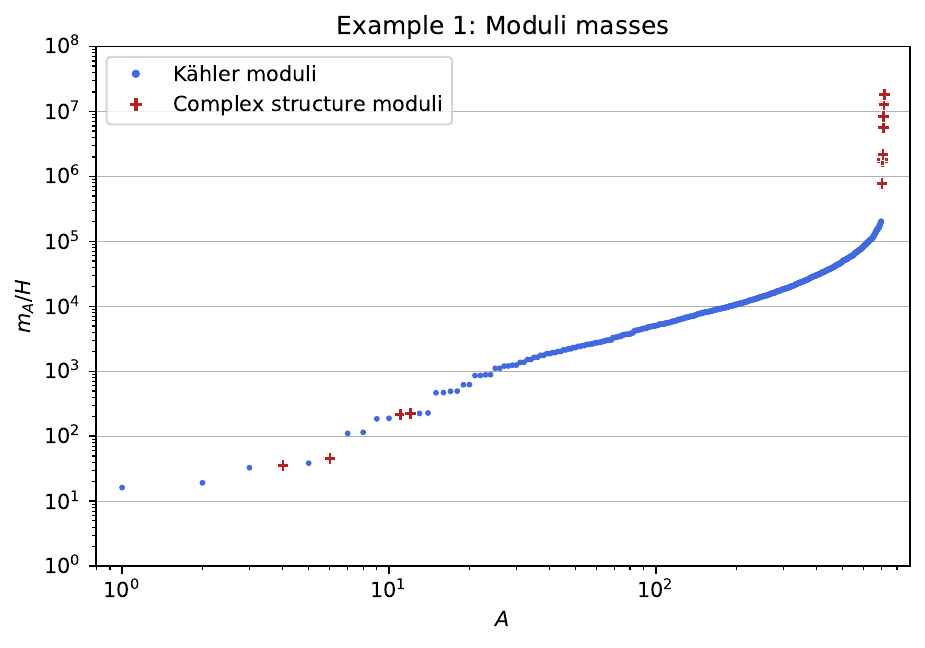}
    \caption{Masses of the axiodilaton, bulk complex structure moduli, and K\"ahler moduli for the vacuum in \S\ref{sec:ex1}. The warped Kaluza-Klein scale is $m_{\mathrm{wKK}} = 1.4 \times10^{4} H_{\mathrm{dS}}$.}
    \label{fig:ex1masses}
\end{figure}

From this AdS precursor, we numerically find a minimum in the uplifted potential, working with the full EFT laid out in \S\ref{sec:eft}, including the corrections to the EFT used in \cite{McAllister:2024lnt}. As described above, we work directly with the potential on the full moduli space, instead of separately treating the complex structure and K\"ahler  sectors. Doing so yields a de Sitter minimum with vacuum energy
\begin{align}
    V_0 = +1.482\times10^{-20}M^4_{\mathrm{Pl}}\, .
\end{align}
In the de Sitter minimum, the complex structure parameters are given by 
\begin{subequations}
    \begin{align}
        g_s &= 0.265\, ,\\
        |W_0| &= 0.088\, ,\\ 
        |z_{\mathrm{cf}}| &= 3.38\times10^{-7}\, , \\ 
        g_sM &= 3.449\, ,
    \end{align}
\end{subequations}
and the $\alpha'$-corrected Einstein-frame Calabi-Yau volume is
\begin{align}
    \calV_E = 	2.05\times10^5\, .
\end{align}
The potentials for the precursor and the uplifted minimum are plotted in Figure~\ref{fig:ex1V}. In terms of the Hubble scale
\begin{align}
    H_{\mathrm{dS}} = \sqrt{\frac{1}{3}{V_0}} = 7.03\times10^{-11}\, ,
\end{align}
the mass of the lightest modulus is
\begin{align}
    m_{\mathrm{min}}/H_{\mathrm{dS}} = 16.23\, .
\end{align}
The full spectrum of masses is shown in Figure~\ref{fig:ex1masses}.

\begin{figure}[t!]
\centering
\begin{subfigure}[t]{0.48\textwidth}
\centering
\includegraphics[width=\textwidth]{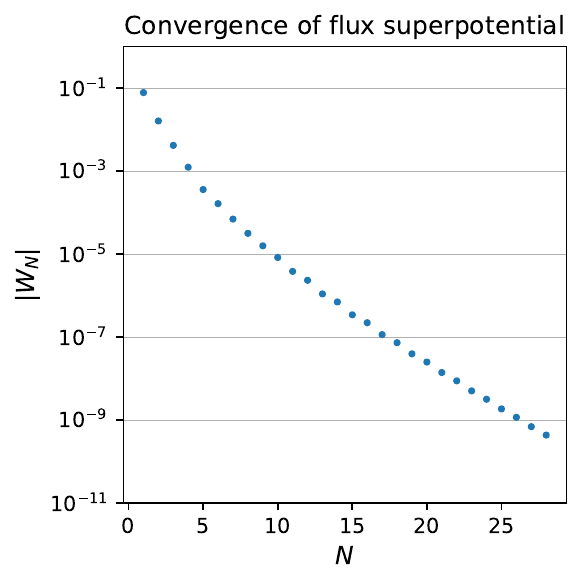}
\caption{}
\end{subfigure}
\hfill
\begin{subfigure}[t]{0.48\textwidth}
\centering
\includegraphics[width=\textwidth]{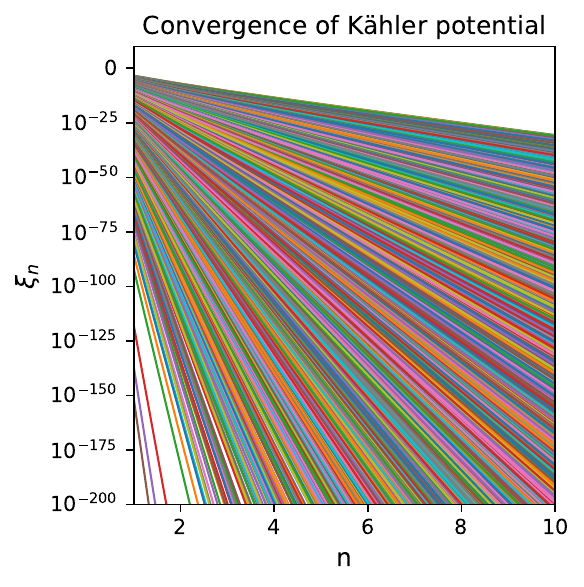}
\caption{}
\end{subfigure}
    \caption{Convergence of the (a) complex structure superpotential and (b) $\alpha'$-corrections to the K\"ahler potential at the uplifted point in moduli space for the vacuum in \S\ref{sec:ex1}.}
    \label{fig:ex1convergence}
\end{figure}

As shown in Figure~\ref{fig:ex1convergence}, at the uplifted minimum both the complex structure superpotential and the $\alpha'$-corrections to the K\"ahler potential converge. The complex structure series is tested on a table of $p$-adapted degree 28, consisting of 98,944 mirror curves, and the K\"ahler structure convergence has been tested on the full set of 2,766 potent rays described in Appendix \ref{app:corr}. The smallest potent curve $\calC_{\mathrm{min}}$ has
\begin{align}
    \operatorname{Vol}(\calC_{\mathrm{min}}) = 1.44\, ,\quad \calN_{\calC_{\mathrm{min}}} = 3\, ,\quad \frac{\calN_{\calC_{\mathrm{min}}}}{4\pi^2}\operatorname{Li}_2\left[\mathrm{e}^{-2\pi \operatorname{Vol}\left(\calC_{\mathrm{min}}\right)}\right] = 9.22\times10^{-6}\, .
\end{align}

\begin{figure}[H]
    \centering
    \includegraphics[width=0.60\linewidth]{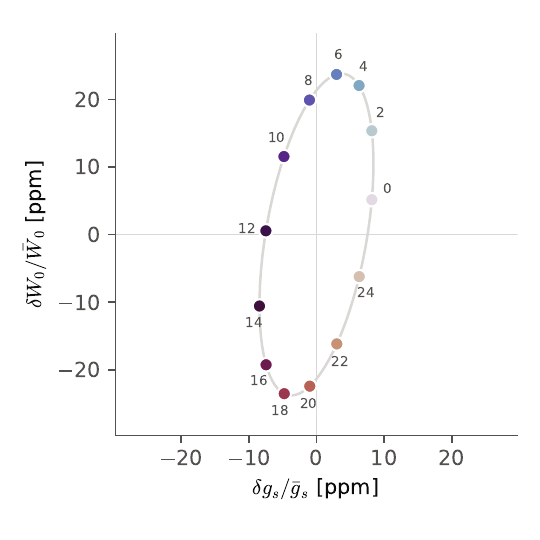}
    \caption{The thirteen compensated candidate de Sitter vacua found in the $\tau$-family giving rise to the vacuum in \S\ref{sec:ex1}, indexed by the relative angle $s$ defined in Eq.~\eqref{eq:sdef}.}
    \label{fig:ex1ellipse}
\end{figure}

The fluxes defining this vacuum are a part of a $\tau$-family of fluxes, of which twelve other members yield compensated candidate de Sitter vacua. We demonstrate the fine splittings between the parameters of these thirteen vacua in Table \ref{tab:ex1tau} and graphically in Figure \ref{fig:ex1ellipse}. 

\begin{table}[H]
\centering
\small
\begin{tabular}{|c|c|c|c|c|c|}\hline
$s$ & $V_0$ & $g_s$ & $|z_{\mathrm{cf}}|$ & $|W_0|$ & $g_sM$  \\\hline\hline
${0}$ & ${+1.48231\times10^{-20}}$ & ${0.26533806}$ & ${3.375914\times10^{-7}}$ & ${0.08773933}$ & ${3.4493948}$ \\\hline
$2$ & $+1.48309\times10^{-20}$ & $0.26533806$ & $3.375883\times10^{-7}$ & $0.08774023$ & $3.4493948$  \\\hline
$4$ & $+1.48398\times10^{-20}$ & $0.26533756$ & $3.375792\times10^{-7}$ & $0.08774081$ & $3.4493883$  \\\hline
$6$ & $+1.48479\times10^{-20}$ & $0.26533668$ & $3.375662\times10^{-7}$ & $0.08774096$ & $3.4493768$  \\\hline
$8$ & $+1.48532\times10^{-20}$ & $0.26533561$ & $3.375523\times10^{-7}$ & $0.08774062$ & $3.4493630$  \\\hline
$10$ & $+1.48546\times10^{-20}$ & $0.26533461$ & $3.375407\times10^{-7}$ & $0.08773989$ & $3.4493500$ \\\hline
$12$ & $+1.48517\times10^{-20}$ & $0.26533390$ & $3.375341\times10^{-7}$ & $0.08773893$ & $3.4493408$  \\\hline
$14$ & $+1.48452\times10^{-20}$ & $0.26533365$ & $3.375340\times10^{-7}$ & $0.08773795$ & $3.4493375$ \\\hline
$16$ & $+1.48366\times10^{-20}$ & $0.26533391$ & $3.375403\times10^{-7}$ & $0.08773719$ & $3.4493408$  \\\hline
$18$ & $+1.48278\times10^{-20}$ & $0.26533462$ & $3.375517\times10^{-7}$ & $0.08773681$ & $3.4493501$  \\\hline
$20$ & $+1.48209\times10^{-20}$ & $0.26533563$ & $3.375655\times10^{-7}$ & $0.08773691$ & $3.4493631$  \\\hline
$22$ & $+1.48175\times10^{-20}$ & $0.26533669$ & $3.375786\times10^{-7}$ & $0.08773746$ & $3.4493769$  \\\hline
$24$ & $+1.48183\times10^{-20}$ & $0.26533757$ & $3.375879\times10^{-7}$ & $0.08773833$ & $3.4493884$  \\\hline
\end{tabular}
\caption{The thirteen compensated candidate de Sitter vacua found in the $\tau$-family giving rise to the vacuum in \S\ref{sec:ex1}, indexed by the relative angle $s$ defined in Eq.~\eqref{eq:sdef}. The example in the main text is the $s=0$ row; we list the remaining twelve vacua in detail to emphasize the fine, but physically meaningful, spacing between their parameters.}
\label{tab:ex1tau}
\end{table}

Finally, we note that the virtual parent giving rise to the vacuum discussed in this subsection admits five other $\tau$-families of offsets with $g_sM>3$;  although for brevity we only describe this family in detail, we have summarized the properties of the other five families in Table \ref{tab:other_families}. Of the remaining 118 parents in our sample, only one other has an offset whose $\tau$-family has $g_sM>3$.

\begin{table}[t!]
\centering
\small
\begin{tabular}{|c|c|c|c|c|c|c|c|}\hline
Family & Word & $V_0$ & $g_s M$ & $|W_0|$ & $|z_{\rm cf}|$ & $\mathcal{V}_E/10^5$ & $m_{\rm min}/H_{\rm dS}$ \\\hline\hline
a & AAB & $1.79\times 10^{-20}$ & $3.396$ & $0.0794$ & $3.04\times 10^{-7}$ & $2.11$ & $12.8$ \\\hline
b & ABA & $1.00\times 10^{-20}$ & $3.389$ & $0.0792$ & $2.93\times 10^{-7}$ & $2.10$ & $17.3$ \\\hline
c & ABA & $3.85\times 10^{-20}$ & $3.366$ & $0.0732$ & $3.04\times 10^{-7}$ & $2.22$ & $7.3$ \\\hline
d & ABA & $3.66\times 10^{-21}$ & $3.079$ & $0.0383$ & $1.01\times 10^{-7}$ & $2.55$ & $10.7$ \\\hline
e & AAB & $3.67\times 10^{-21}$ & $3.004$ & $0.0311$ & $8.66\times 10^{-8}$ & $2.73$ & $7.2$ \\\hline
\end{tabular}
\caption{The parameters of the other five $\tau$-families of offsets with $g_sM>3$ constructed from the same virtual parent as the example presented in \S\ref{sec:ex1}.}
\label{tab:other_families}
\end{table}

\newpage

\FloatBarrier

%% file: ex2.tex
\subsection{Example 2: $g_sM = 2.97$, $|W_0| = 0.11$}
\label{sec:ex2}
We next consider the flux compactification with the largest $g_sM$ of any vacuum in our landscape with nonsingular $N_{\alpha\beta}$. Consider the flux vectors
\begin{align}
    \vec{f} &= (3, 654, -61, -7, -2, 37, 15, -17, 8, 11, -62, -35, 0, 13, 35, -5, 12, 15, 7, 4, 1, 12, 1, 4)\, ,\\[0.5em]
    \vec{h} &=  (  0, -18, -2, 5, 2, -3, 2, 4, -10, -2, 4, 4, 0, 0,0,0,0,0,0,0,0,0,0,0)\, .
\end{align}
There exists a triangulation for the mirror $\Delta$ of $\Delta^\circ$ for which these fluxes furnish an offset coni-PFV with
\begin{align}
    p^a &= \frac{1}{36}\left(0,52,80,21,22,26,31,48,12,10,4\right)\, ,\\[0.5em]
    c^a &= \frac{1}{72}\left(0,28,-13,-9,-35,23,-35,-27,-9,-14,-26\right)\, .
\end{align}
These fluxes are obtained as offsets of a virtual parent, and contribute 334 units of D3 charge, so we satisfy Gauss's law with a single antibrane and the 28 units of D3 charge carried by the compensator bundle described in \S\ref{sec:compD0}; one can check that the appropriate compensator bundle for these fluxes is BAA. The conifold flux quanta are
\begin{equation}
    M = 13\, , \quad K' = \frac{104}{9}\, .
\end{equation}

Using the oPFV minimum for the racetrack superpotential obtained from these flux quanta and a KKLT point in this conifold class as the starting point for a numerical search, we find a supersymmetric AdS precursor with complex structure parameters
\begin{equation}
    g_s = 0.262\, , \quad |z_{\mathrm{cf}}| = 2.36\times10^{-6}\, , \quad |W_0| = 0.090\, , \quad g_sM  = 3.40\, ,
\end{equation}
and $\alpha'$-corrected Einstein-frame Calabi-Yau volume
\begin{equation}
    \calV_E = 1.98\times 10^{5}\, .
\end{equation}

\begin{figure}[t]
    \centering
    \includegraphics[width=0.90\linewidth]{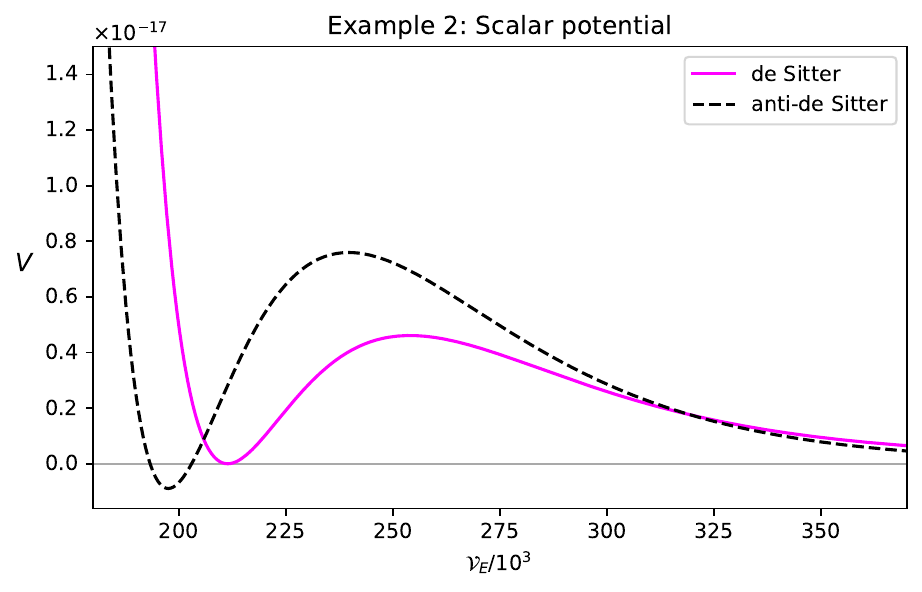}
    \caption{Potential for the K\"ahler moduli along the overall volume direction before and after uplift for the vacuum in \S\ref{sec:ex2}.}
    \label{fig:ex2V}
\end{figure}

\begin{figure}[t]
    \centering
    \includegraphics[width=.90\linewidth]{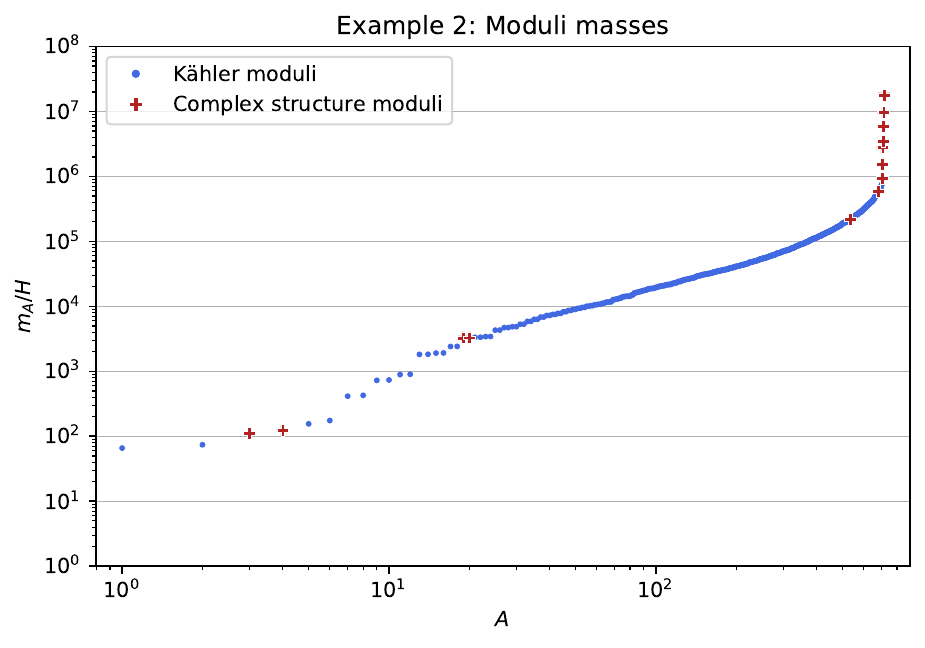}
    \caption{Masses of the axiodilaton, bulk complex structure moduli, and K\"ahler moduli for the vacuum in \S\ref{sec:ex2}. The warped Kaluza-Klein scale is $m_{\mathrm{wKK}} = 3.2 \times10^{4} H_{\mathrm{dS}}$.}
    \label{fig:ex2masses}
\end{figure}

From this AdS precursor, we numerically find a minimum in the uplifted potential, working with the full EFT laid out in \S\ref{sec:eft}, including the corrections to the EFT used in \cite{McAllister:2024lnt}. Doing so yields a de Sitter minimum with vacuum energy
\begin{equation}
    V_0 = +8.18\times10^{-21}M^4_{\mathrm{Pl}}\, .
\end{equation}
We note that this vacuum is exceptionally well-aligned; at the uplifted minimum, the ratio of the antibrane energy to the $F$-term energy is given by
\begin{equation}
    \frac{V_{\mathrm{up}}}{|V_F|} = 1.027\, .
\end{equation}
In the de Sitter minimum, the complex structure parameters are given by \begin{subequations}
    \begin{align}
        g_s &= 0.228\, ,\\
        |W_0| &= 0.107\, ,\\ 
        |z_{\mathrm{cf}}| &= 4.55\times10^{-7}\, , \\ 
        g_sM &= 2.965\, ,
    \end{align}
\end{subequations}
and the $\alpha'$-corrected Einstein-frame Calabi-Yau volume is
\begin{equation}
    \calV_E = 	2.11\times10^5\, .
\end{equation}
The potentials for the precursor and the uplifted minimum are plotted in Figure~\ref{fig:ex2V}. In terms of the Hubble scale
\begin{equation}
    H_{\mathrm{dS}} = \sqrt{\frac{1}{3}{V_0}} = 	5.22\times10^{-11}\, ,
\end{equation}
the mass of the lightest modulus is
\begin{equation}
    m_{\mathrm{min}}/H_{\mathrm{dS}} = 65.95\, .
\end{equation}
The full spectrum of masses is shown in Figure~\ref{fig:ex2masses}.

\begin{figure}[t!]
\centering
\begin{subfigure}[t]{0.48\textwidth}
\centering
\includegraphics[width=\textwidth]{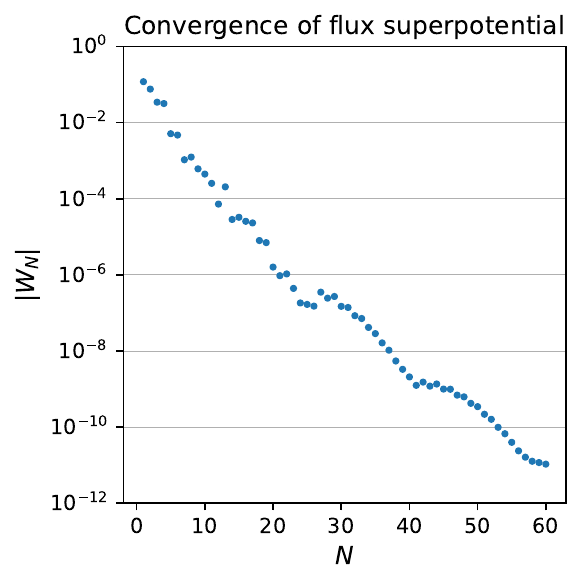}
\caption{}
\end{subfigure}
\hfill
\begin{subfigure}[t]{0.48\textwidth}
\centering
\includegraphics[width=\textwidth]{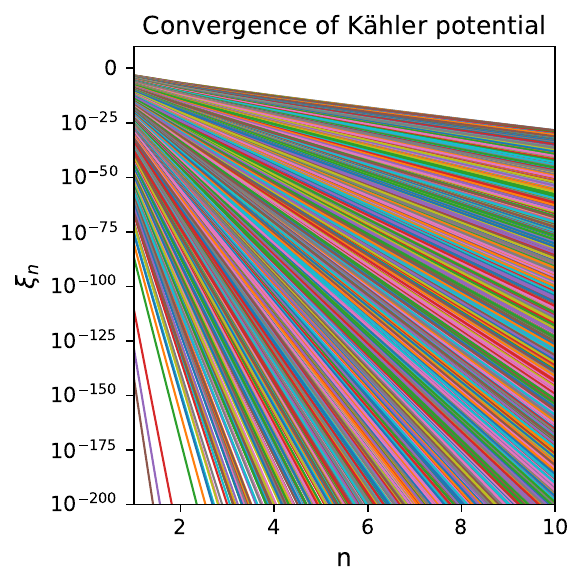}
\caption{}
\end{subfigure}
    \caption{Convergence of the (a) complex structure superpotential and (b) $\alpha'$-corrections to the K\"ahler potential at the uplifted point in moduli space for the vacuum in \S\ref{sec:ex2}.}
    \label{fig:ex2convergence}
\end{figure}

As shown in Figure~\ref{fig:ex2convergence}, at the uplifted minimum both the complex structure superpotential and the $\alpha'$-corrections to the K\"ahler potential converge. The complex structure series is tested on a table of $p$-adapted degree 60, consisting of 3,414,622 mirror curves, and the K\"ahler structure convergence has been tested on the full set of 2,766 potent rays described in Appendix \ref{app:corr}. The smallest potent curve $\calC_{\mathrm{min}}$ has
\begin{align}
    \operatorname{Vol}(\calC_{\mathrm{min}}) = 1.35\, ,\quad \calN_{\calC_{\mathrm{min}}} = 3\, ,\quad \frac{\calN_{\calC_{\mathrm{min}}}}{4\pi^2}\operatorname{Li}_2\left[\mathrm{e}^{-2\pi \operatorname{Vol}\left(\calC_{\mathrm{min}}\right)}\right] = 1.53\times10^{-5}\, .
\end{align}

\begin{figure}
    \centering
    \includegraphics[width=0.65\linewidth]{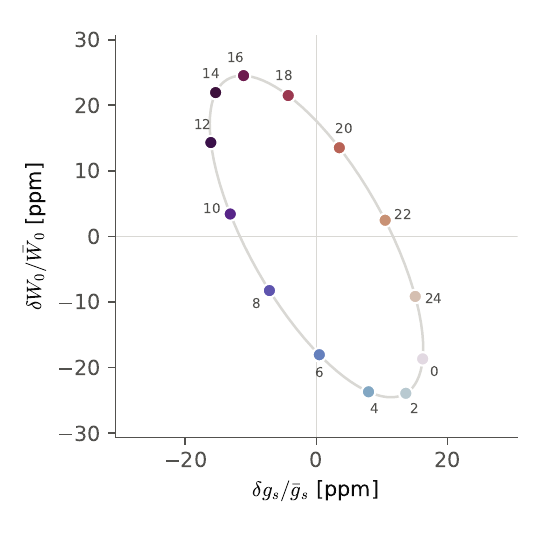}
    \caption{The thirteen compensated candidate de Sitter vacua found in the $\tau$-family giving rise to the vacuum in \S\ref{sec:ex2}, indexed by the relative angle $s$ defined in Eq.~\eqref{eq:sdef}.}
    \label{fig:ex2ellipse}
\end{figure}

The fluxes defining this vacuum are a part of a $\tau$-family of fluxes, of which twelve other members yield compensated candidate de Sitter vacua. We demonstrate the fine splittings between the parameters of these thirteen vacua in Figure \ref{fig:ex2ellipse}.

\newpage

\FloatBarrier

%% file: ex3.tex
\subsection{Example 3: $g_sM = 1.07$, $|W_0| = 0.0014$}
\label{sec:ex3}
We next consider the flux compactification with the smallest $|W_0|$ of any vacuum in our landscape with $g_sM>1$. Consider the flux vectors
\begin{align}
    \vec{f} &= (11, -18, -38, 11, 8, 18, -2, -17, -17, 8, 4, -14, 0, 16, 16, -2, 12, 12, 6, -2, -4, 8, 4, 8)\, ,\\[0.5em]
    \vec{h} &=  (  0, -14, -1, -11, 0, -1, -4, 6, 16, 1, 1, -2, 0, 0,0,0,0,0,0,0,0,0,0,0)\, .
\end{align}
There exists a triangulation for the mirror $\Delta$ of $\Delta^\circ$ for which these fluxes furnish an offset coni-PFV with
\begin{align}
    p^a &= \frac{1}{32}\left(0,34,62,15,16,18,26,40,9,7,4\right)\, ,\\[0.5em]
    c^a &= \frac{1}{8}\left(0,-4,4,2,4,4,0,4,3,5,6\right)\, .
\end{align}
These fluxes are obtained as offsets of a genuine parent, and contribute 334 units of D3 charge, so we satisfy Gauss's law with a single antibrane and the 28 units of D3 charge carried by the compensator bundle described in \S\ref{sec:compD0}; one can check that the appropriate  compensator  bundle for these fluxes is ABA. The conifold flux quanta are
\begin{align}
    M = 16\, , \quad K' = \frac{15}{2}\, .
\end{align}

Using the oPFV minimum for the racetrack superpotential obtained from these flux quanta and a KKLT point in this conifold class as the starting point for a numerical search, we find a supersymmetric AdS precursor with complex structure parameters
\begin{align}
    g_s = 0.0709\, ,\quad  |z_{\mathrm{cf}}| = 1.99\times10^{-10}\, ,\quad |W_0| = 0.00124\, ,\quad g_sM  = 1.13\, ,
\end{align}
and $\alpha'$-corrected Einstein-frame Calabi-Yau volume
\begin{equation}
    \calV_E = 7.14\times 10^{5}\, .
\end{equation}

\begin{figure}[t!]
    \centering
    \includegraphics[width=.90\linewidth]{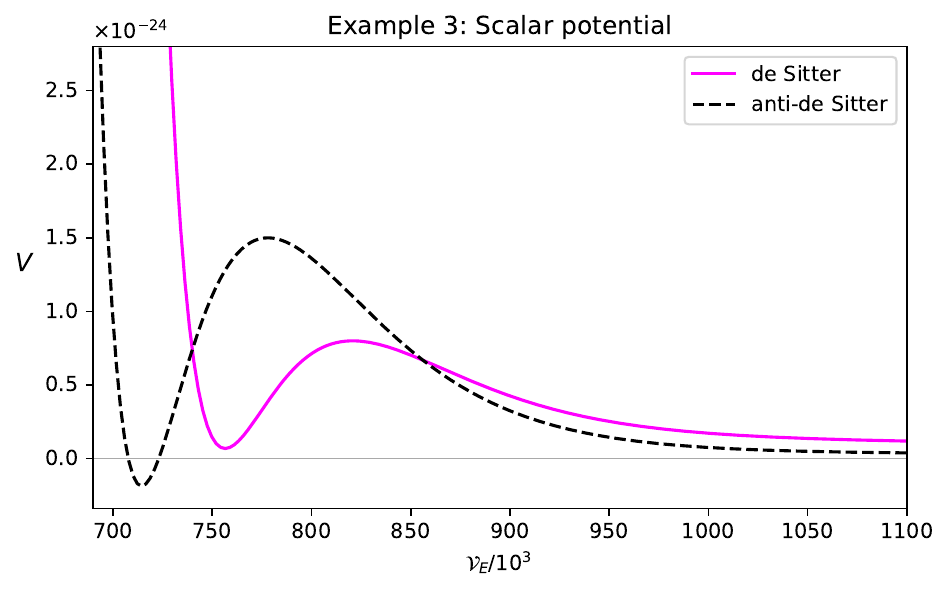}
    \caption{Potential for the K\"ahler moduli along the overall volume direction before and after uplift for the vacuum in \S\ref{sec:ex3}.}
    \label{fig:ex3V}
\end{figure}

\begin{figure}[t!]
    \centering
    \includegraphics[width=.90\linewidth]{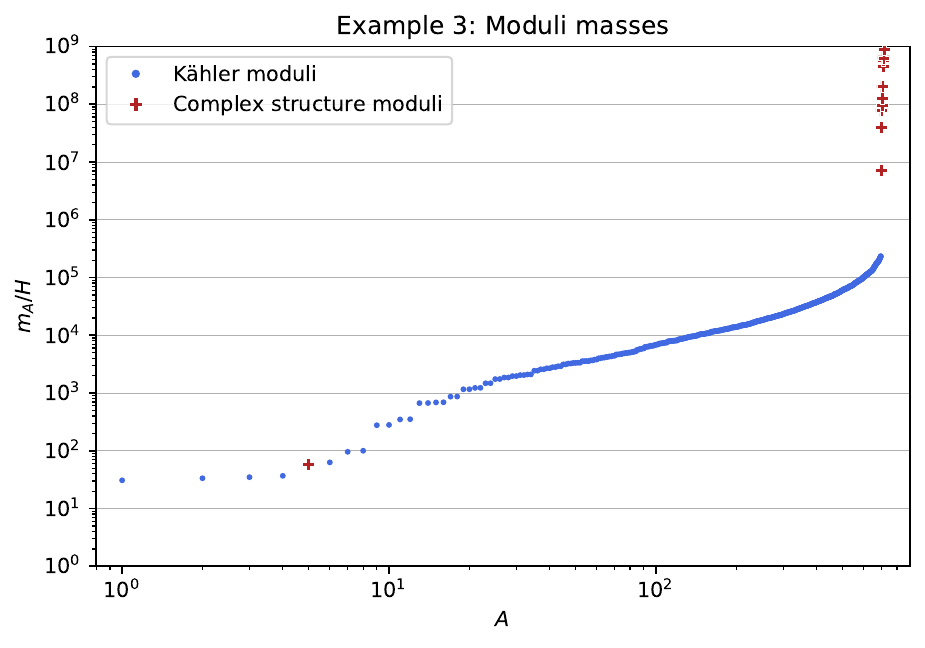}
    \caption{Masses of the axiodilaton, bulk complex structure moduli, and K\"ahler moduli for the vacuum in \S\ref{sec:ex3}. The warped Kaluza-Klein scale is $m_{\mathrm{wKK}} = 4.2 \times10^{5} H_{\mathrm{dS}}$.}
    \label{fig:ex3masses}
\end{figure}

From this AdS precursor, we numerically find a minimum in the uplifted potential, working with the full EFT laid out in \S\ref{sec:eft}, including the corrections to the EFT used in \cite{McAllister:2024lnt}. Doing so yields a de Sitter minimum with vacuum energy
\begin{equation}
    V_0 = +6.78\times10^{-26}M^4_{\mathrm{Pl}}\, .
\end{equation}
In the de Sitter minimum, the complex structure parameters are given by 
\begin{subequations}
    \begin{align}
        g_s &= 0.0671\, ,\\
        |W_0| &= 0.00136\, ,\\ 
        |z_{\mathrm{cf}}| &= 5.78\times10^{-11}\, , \\ 
        g_sM &= 1.07\, ,
    \end{align}
\end{subequations}
and the $\alpha'$-corrected Einstein-frame Calabi-Yau volume is 
\begin{equation}
    \calV_E = 	7.57\times10^5\, .
\end{equation}
The potentials for the precursor and the uplifted minimum are plotted in Figure~\ref{fig:ex3V}. In terms of the Hubble scale 
\begin{align}
    H_{\mathrm{dS}} = \sqrt{\frac{1}{3}{V_0}} = 1.50\times10^{-13}\, ,
\end{align}
the mass of the lightest modulus is
\begin{align}
    m_{\mathrm{min}}/H_{\mathrm{dS}} = 30.81\, .
\end{align}
The full spectrum of masses is shown in Figure~\ref{fig:ex3masses}.

\begin{figure}[H]
\centering
\begin{subfigure}[t]{0.48\textwidth}
\centering
\includegraphics[width=\textwidth]{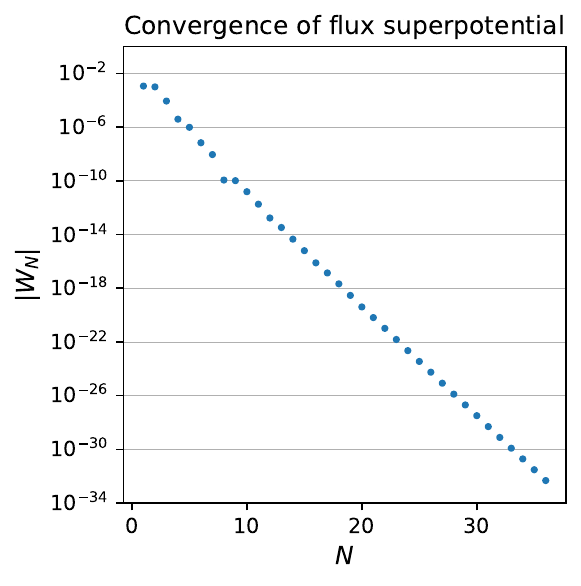}
\caption{}
\end{subfigure}
\hfill
\begin{subfigure}[t]{0.48\textwidth}
\centering
\includegraphics[width=\textwidth]{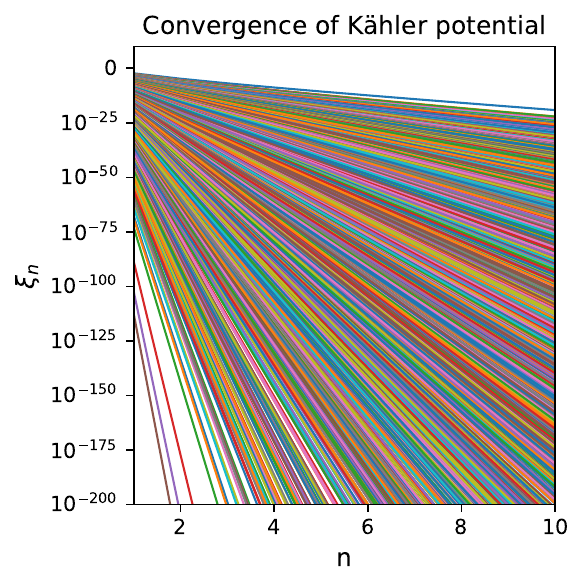}
\caption{}
\end{subfigure}
    \caption{Convergence of the (a) complex structure superpotential and (b) $\alpha'$-corrections to the K\"ahler potential at the uplifted point in moduli space for the vacuum in \S\ref{sec:ex3}.}
    \label{fig:ex3convergence}
\end{figure}

As shown in Figure~\ref{fig:ex3convergence}, at the uplifted minimum both the complex structure superpotential and the $\alpha'$-corrections to the K\"ahler potential converge. The complex structure series is tested on a table of $p$-adapted degree 36, consisting of 1,534,437 mirror curves, and the K\"ahler structure convergence has been tested on the full set of 2,766 potent rays described in Appendix \ref{app:corr}. The smallest potent curve $\calC_{\mathrm{min}}$ has
\begin{align}
    \operatorname{Vol}(\calC_{\mathrm{min}}) = 1.02\, ,\quad \calN_{\calC_{\mathrm{min}}} = 3\, ,\quad \frac{\calN_{\calC_{\mathrm{min}}}}{4\pi^2}\operatorname{Li}_2\left[\mathrm{e}^{-2\pi \operatorname{Vol}\left(\calC_{\mathrm{min}}\right)}\right] = 1.29\times10^{-4}\, .
\end{align}

\newpage

\begin{figure}
    \centering
    \includegraphics[width=0.65\linewidth]{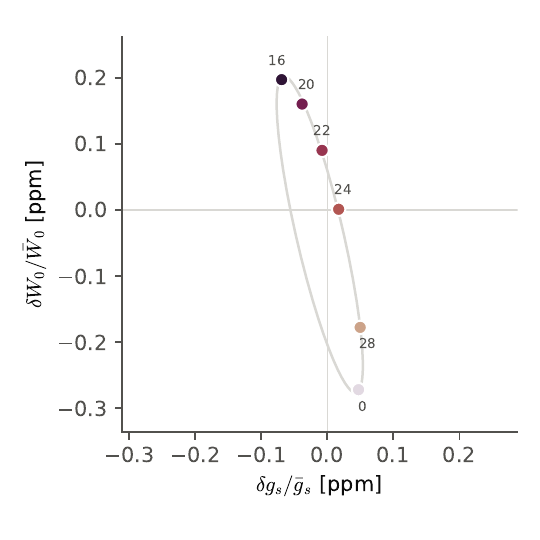}
    \caption{The six compensated candidate de Sitter vacua found in the $\tau$-family giving rise to the vacuum in \S\ref{sec:ex3}, indexed by the relative angle $s$ defined in Eq.~\eqref{eq:sdef}.}
    \label{fig:ex3ellipse}
\end{figure}

The fluxes defining this vacuum are a part of a $\tau$-family of fluxes, of which five other members yield compensated candidate de Sitter vacua. We demonstrate the fine splittings between the parameters of these six vacua in Figure \ref{fig:ex3ellipse}.

\ignore{Table \ref{tab:ex3tau}. 

\begin{table}[t]
\centering
\small
\begin{tabular}{|c|c|c|c|c|c|}\hline
$s$ & $V_0$ & $g_s$ & $|z_{\mathrm{cf}}|$ & $|W_0|$ & $g_sM$ \\\hline\hline
$\mathbf{0}$ & $\mathbf{+6.77863\times10^{-26}}$ & $\mathbf{0.067054071}$ & $\mathbf{5.785404\times10^{-11}}$ & $\mathbf{0.0013589476}$ & $\mathbf{1.07286514}$  \\\hline
$16$ & $+6.77876\times10^{-26}$ & $0.067054063$ & $5.785389\times10^{-11}$ & $0.0013589483$ & $1.07286501$  \\\hline
$20$ & $+6.77874\times10^{-26}$ & $0.067054065$ & $5.785393\times10^{-11}$ & $0.0013589482$ & $1.07286505$  \\\hline
$22$ & $+6.77872\times10^{-26}$ & $0.067054067$ & $5.785397\times10^{-11}$ & $0.0013589481$ & $1.07286508$  \\\hline
$24$ & $+6.77869\times10^{-26}$ & $0.067054069$ & $5.785400\times10^{-11}$ & $0.0013589480$ & $1.07286511$  \\\hline
$28$ & $+6.77865\times10^{-26}$ & $0.067054071$ & $5.785404\times10^{-11}$ & $0.0013589478$ & $1.07286514$  \\\hline
\end{tabular}
\caption{The six compensated candidate de Sitter vacua found in the $\tau$-family giving rise to the vacuum in \S\ref{sec:ex3}, indexed by the relative angle $s$ defined in Eq.~\eqref{eq:sdef}. The example in the main text is specified in bold; we list the remaining five vacua in detail to emphasize the fine, but physically meaningful, spacing between their parameters.}
\label{tab:ex3tau}
\end{table}}

\newpage

\FloatBarrier

%% file: ex4.tex
\subsection{Example 4: $g_sM = 2.09$, $|W_0| = 0.010$}
\label{sec:ex4}
We next consider the flux compactification with the smallest $|W_0|$ of any vacuum in our landscape with $g_sM>2$. Consider the flux vectors
\begin{align}
    \vec{f} &= (-61, 41, -35, -5, -27, 13, -19, 42, -20, 23, -86, -26, 0, 13, 35, -5, 12, 15, 7, 4, 1, 12, 1, 4)\, ,\\[0.5em]
    \vec{h} &=  (  0, -18, -2, 5, 2, -3, 2, 4, -10, -2, 4, 4, 0, 0,0,0,0,0,0,0,0,0,0,0)\, .
\end{align}
There exists a triangulation for the mirror $\Delta$ of $\Delta^\circ$ for which these fluxes furnish an offset coni-PFV with
\begin{align}
    p^a &= \frac{1}{36}\left(0,52,80,21,22,26,31,48,12,10,4\right)\, ,\\[0.5em] 
    c^a &= \frac{1}{72}\left(0,-8,-13,-54,55,-31,121,-15,3,-50,-11\right)\, .
\end{align}
These fluxes are obtained as offsets of the same virtual parent as the example in \S\ref{sec:ex2}, and contribute 334 units of D3 charge, so we satisfy Gauss's law with a single antibrane and the 28 units of D3 charge carried by the compensator bundle described in \S\ref{sec:compD0}; one can check that the appropriate compensator bundle for these fluxes is BAA. The conifold flux quanta are
\begin{equation}
    M = 13\, , \quad K' = \frac{104}{9}\, .
\end{equation}

Using the oPFV minimum for the racetrack superpotential obtained from these flux quanta and a KKLT point in this conifold class as the starting point for a numerical search, we find a supersymmetric AdS precursor with complex structure parameters
\begin{align}
    g_s = 0.175 \, , \quad |z_{\mathrm{cf}}| = 2.41\times10^{-8}\, , \quad |W_0| = 0.00912\, , \quad g_sM  = 2.27\, ,
\end{align}
and $\alpha'$-corrected Einstein-frame Calabi-Yau volume
\begin{equation}
    \calV_E = 3.52\times 10^{5}\, .
\end{equation}

\begin{figure}[t!]
    \centering
    \includegraphics[width=0.90\linewidth]{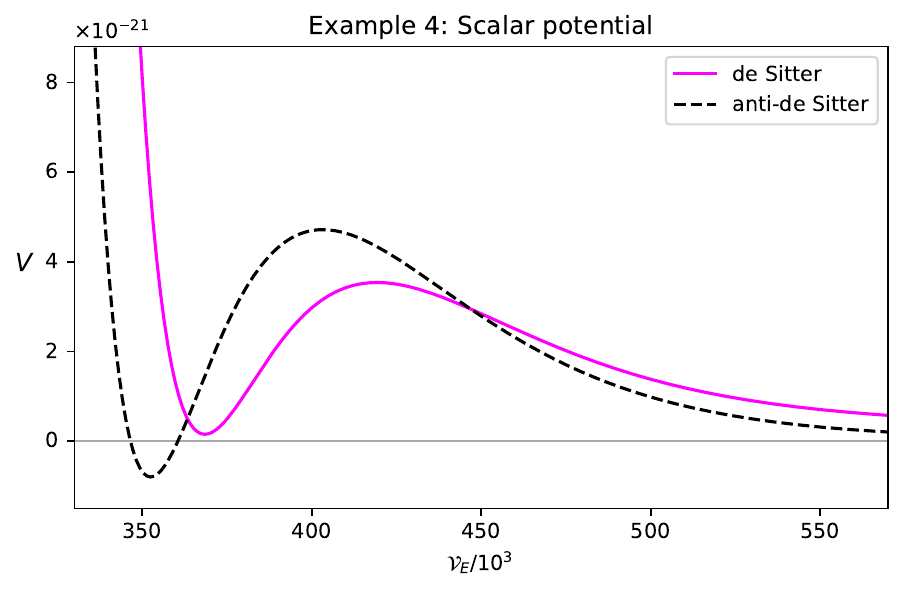}
    \caption{Potential for the K\"ahler moduli along the overall volume direction before and after uplift for the vacuum in \S\ref{sec:ex4}.}
    \label{fig:ex4V}
\end{figure}

\begin{figure}[t!]
    \centering
    \includegraphics[width=.90\linewidth]{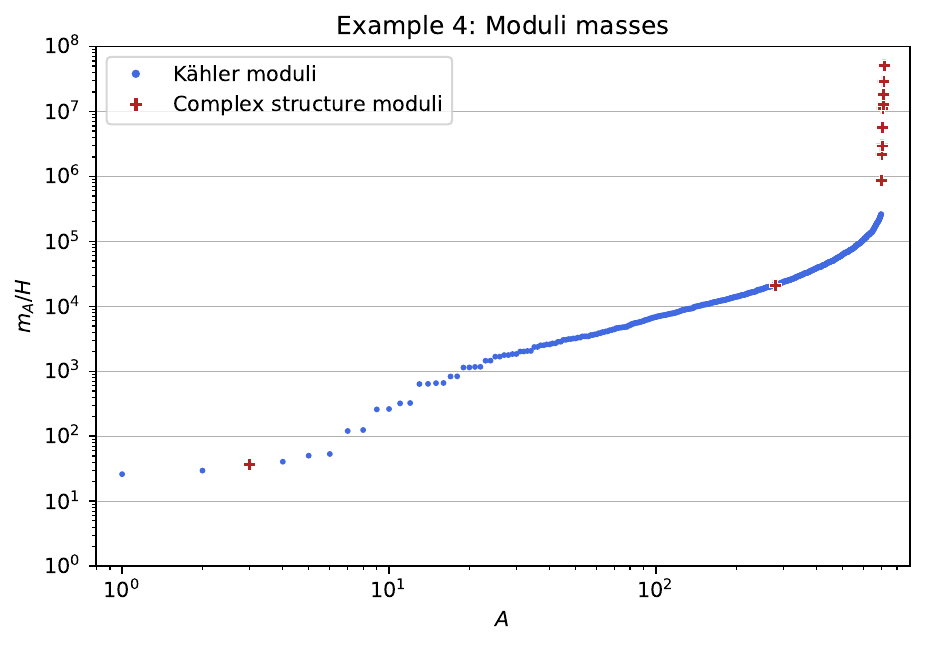}
    \caption{Masses of the axiodilaton, bulk complex structure moduli, and K\"ahler moduli for the vacuum in \S\ref{sec:ex4}. The warped Kaluza-Klein scale is $m_{\mathrm{wKK}} = 5.2 \times10^{4} H_{\mathrm{dS}}$. }
    \label{fig:ex4masses}
\end{figure}

From this AdS precursor, we numerically find a minimum in the uplifted potential, working with the full EFT laid out in \S\ref{sec:eft}, including the corrections to the EFT used in \cite{McAllister:2024lnt}. Doing so yields a de Sitter minimum with vacuum energy
\begin{equation}
    V_0 = +1.55\times10^{-22}M^4_{\mathrm{Pl}}\, .
\end{equation}
In the de Sitter minimum, the complex structure parameters are given by \begin{subequations}
    \begin{align}
        g_s &= 0.161\, ,\\
        |W_0| &= 0.0104\, ,\\ 
        |z_{\mathrm{cf}}| &= 6.13\times10^{-9}\, , \\ 
        g_sM &= 2.09\, ,
    \end{align}
\end{subequations}
and the $\alpha'$-corrected Einstein-frame Calabi-Yau volume is
\begin{equation}
    \calV_E = 	3.68\times10^5\, .
\end{equation}
The potentials for the precursor and the uplifted minimum are plotted in Figure~\ref{fig:ex4V}. In terms of the Hubble scale 
\begin{equation}
    H_{\mathrm{dS}} = \sqrt{\frac{1}{3}{V_0}} = 	7.18\times10^{-12}\, ,
\end{equation}
the mass of the lightest modulus is
\begin{equation}
    m_{\mathrm{min}}/H_{\mathrm{dS}} = 26.15\, .
\end{equation}
The full spectrum of masses is shown in Figure~\ref{fig:ex4masses}.

\begin{figure}[t!]
\centering
\begin{subfigure}[t]{0.48\textwidth}
\centering
\includegraphics[width=\textwidth]{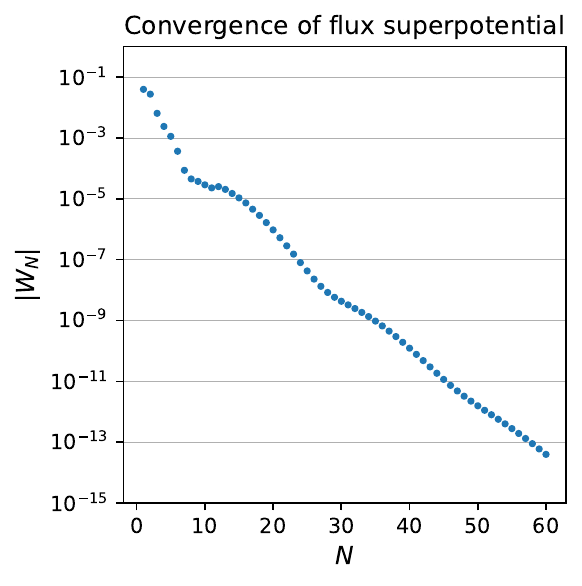}
\caption{}
\end{subfigure}
\hfill
\begin{subfigure}[t]{0.48\textwidth}
\centering
\includegraphics[width=\textwidth]{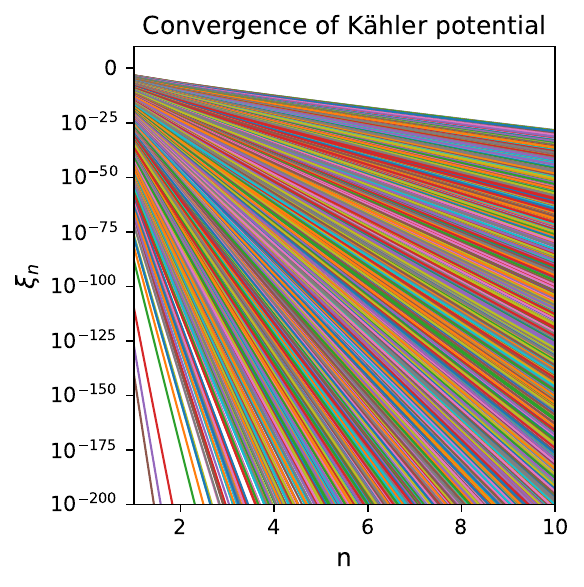}
\caption{}
\end{subfigure}
    \caption{Convergence of the (a) complex structure superpotential and (b) $\alpha'$-corrections to the K\"ahler potential at the uplifted point in moduli space for the vacuum in \S\ref{sec:ex4}.}
    \label{fig:ex4convergence}
\end{figure}

As shown in Figure~\ref{fig:ex4convergence}, at the uplifted minimum both the complex structure superpotential and the $\alpha'$-corrections to the K\"ahler potential converge. The complex structure series is tested on a table of $p$-adapted degree 60, consisting of 3,414,622 mirror curves, and the K\"ahler structure convergence has been tested on the full set of 2,766 potent rays described in Appendix \ref{app:corr}. The smallest potent curve $\calC_{\mathrm{min}}$ has
\begin{align}
    \operatorname{Vol}(\calC_{\mathrm{min}}) = 1.35\, ,\quad \calN_{\calC_{\mathrm{min}}} = 3\, ,\quad \frac{\calN_{\calC_{\mathrm{min}}}}{4\pi^2}\operatorname{Li}_2\left[\mathrm{e}^{-2\pi \operatorname{Vol}\left(\calC_{\mathrm{min}}\right)}\right] = 1.55\times10^{-5}\, .
\end{align}

\begin{figure}[!t]
    \centering
    \includegraphics[width=0.65\linewidth]{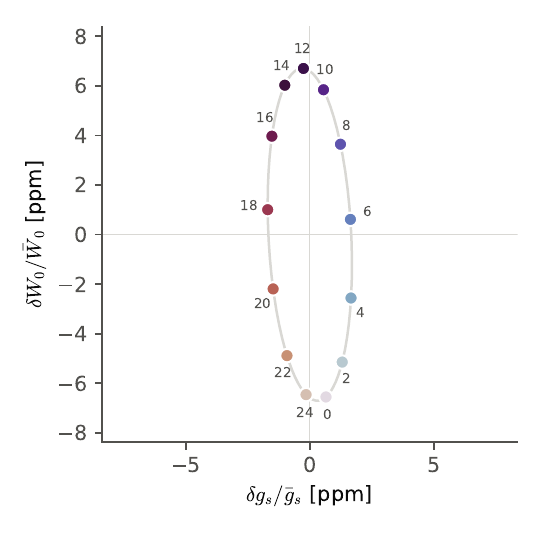}
    \caption{The thirteen compensated candidate de Sitter vacua found in the $\tau$-family giving rise to the vacuum in \S\ref{sec:ex4}, indexed by the relative angle $s$ defined in Eq.~\eqref{eq:sdef}.}
    \label{fig:ex4ellipse}
\end{figure}

The fluxes defining this vacuum are a part of a $\tau$-family of fluxes, of which twelve other members yield compensated candidate de Sitter vacua. We demonstrate the fine splittings between the parameters of these thirteen vacua in Figure \ref{fig:ex4ellipse}.

\newpage

\FloatBarrier

%% file: ex5.tex
\subsection{Example 5: $g_sM = 2.33$, $|W_0| = 0.037$}
\label{sec:ex5}
We next consider a vacuum of bundle type BBB with large $g_sM$ and small $|W_0|$. Consider the flux vectors
\begin{align}
    \vec{f} &= (2, -148, -104, -9, 36, 35, 11, 18, -2, 16, 12, -32, 0, 14, 42, -6, 28, 20, 14, 4, 2, 13, 17, 4)\, ,\\[0.5em]
    \vec{h} &=  (  0, -16, 0, 4, -2, 0, -3, 6, -8, 2, -2, 3, 0, 0,0,0,0,0,0,0,0,0,0,0)\, .
\end{align}
There exists a triangulation for the mirror $\Delta$ of $\Delta^\circ$ for which these fluxes furnish an offset coni-PFV with
\begin{align}
    p^a &= \frac{1}{48}\left(0,60,90,24,28,36,50,66,14,11,6\right)\, ,\\[0.5em]
    c^a &= \frac{1}{96}\left(0,0,18,20,12,84,30,14,67,0,6\right)\, .
\end{align}
These fluxes are obtained as offsets of a virtual parent, and contribute 334 units of D3 charge, so we satisfy Gauss's law  with a single antibrane and the 28 units of D3 charge carried by the compensator bundle described in \S\ref{sec:compD0}; one can check that the appropriate  compensator  bundle for these fluxes is BBB. The conifold flux quanta are
\begin{equation}
    M = 14\, , \quad K' = 11\, .
\end{equation}

Using the oPFV minimum for the racetrack superpotential obtained from these flux quanta and a KKLT point in this conifold class as the starting point for a numerical search, we find a supersymmetric AdS precursor with complex structure parameters
\begin{equation}
    g_s = 0.191\, , \quad |z_{\mathrm{cf}}| = 3.72\times10^{-7}\, , \quad |W_0| = 0.0314\, , \quad g_sM  = 2.68\, ,
\end{equation}
and $\alpha'$-corrected Einstein-frame Calabi-Yau volume
\begin{equation}
    \calV_E = 2.79\times 10^{5}\, .
\end{equation}

\begin{figure}[t!]
    \centering
    \includegraphics[width=0.90\linewidth]{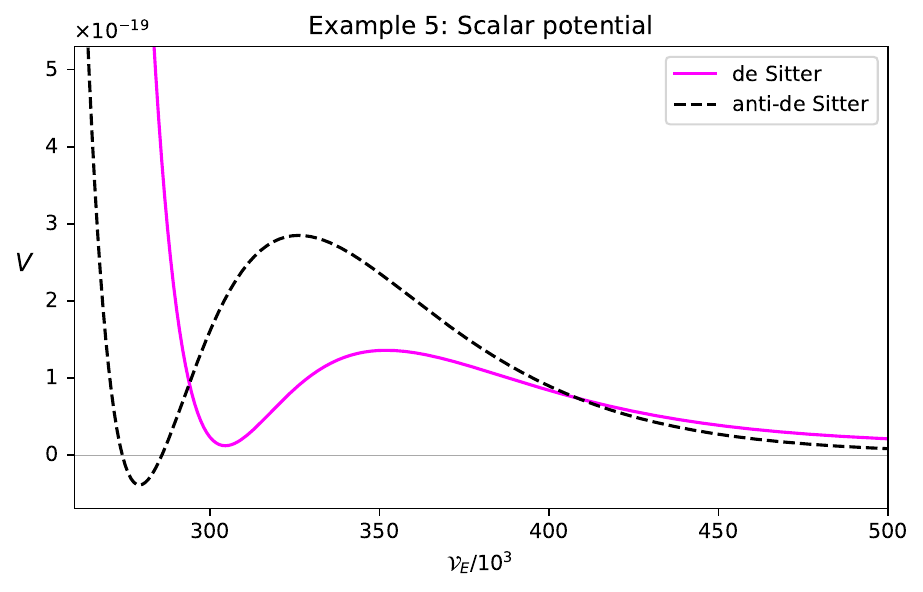}
    \caption{Potential for the K\"ahler moduli along the overall volume direction before and after uplift for the vacuum in \S\ref{sec:ex5}.}
    \label{fig:ex5V}
\end{figure}

\begin{figure}[t!]
    \centering
    \includegraphics[width=.90\linewidth]{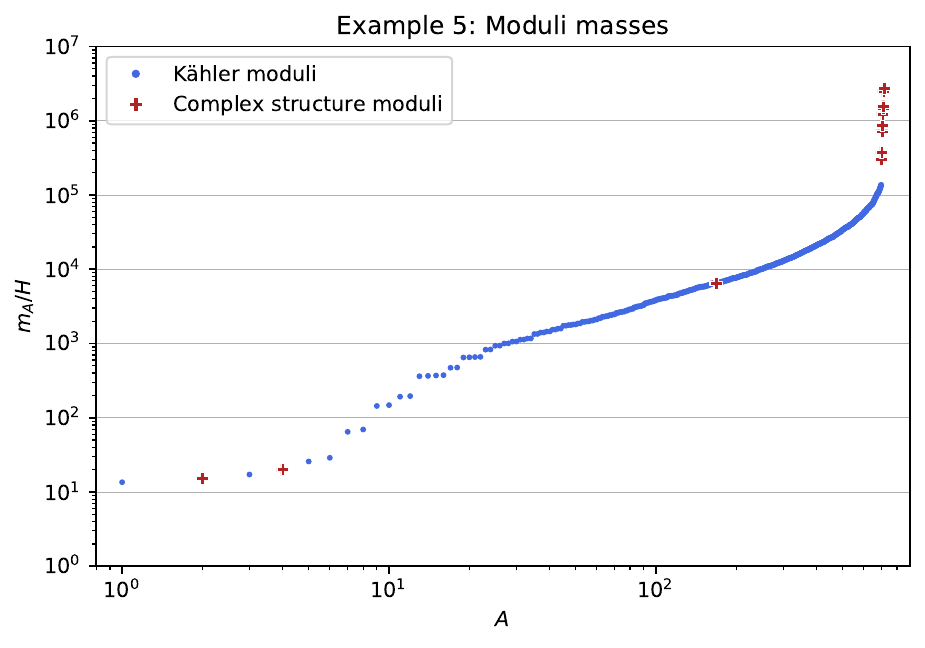}
    \caption{Masses of the axiodilaton, bulk complex structure moduli, and K\"ahler moduli for the vacuum in \S\ref{sec:ex5}. The warped Kaluza-Klein scale is $m_{\mathrm{wKK}} = 1.3 \times10^{4} H_{\mathrm{dS}}$.}
    \label{fig:ex5masses}
\end{figure}

From this AdS precursor, we numerically find a minimum in the uplifted potential, working with the full EFT laid out in \S\ref{sec:eft}, including the corrections to the EFT used in \cite{McAllister:2024lnt}. Doing so yields a de Sitter minimum with vacuum energy 
\begin{equation}
    V_0 = +1.24\times10^{-20}M^4_{\mathrm{Pl}}\, .
\end{equation}
In the de Sitter minimum, the complex structure parameters are given by \begin{subequations}
    \begin{align}
        g_s &= 0.166\, ,\\
        |W_0| &= 0.0374\, ,\\ 
        |z_{\mathrm{cf}}| &= 5.28\times10^{-8}\, , \\ 
        g_sM &= 2.33\, ,
    \end{align}
\end{subequations}
and the $\alpha'$-corrected Einstein-frame Calabi-Yau volume is
\begin{align}
    \calV_E = 	3.05\times10^5\, .
\end{align}
The potentials for the precursor and the uplifted minimum are plotted in Figure~\ref{fig:ex5V}. In terms of the Hubble scale
\begin{align}
    H_{\mathrm{dS}} = \sqrt{\frac{1}{3}{V_0}} = 	6.43\times10^{-11}\, ,
\end{align}
the mass of the lightest modulus is
\begin{align}
    m_{\mathrm{min}}/H_{\mathrm{dS}} = 13.55\, .
\end{align}
The full spectrum of masses is shown in Figure~\ref{fig:ex5masses}.

\begin{figure}[t!]
\centering
\begin{subfigure}[t]{0.48\textwidth}
\centering
\includegraphics[width=\textwidth]{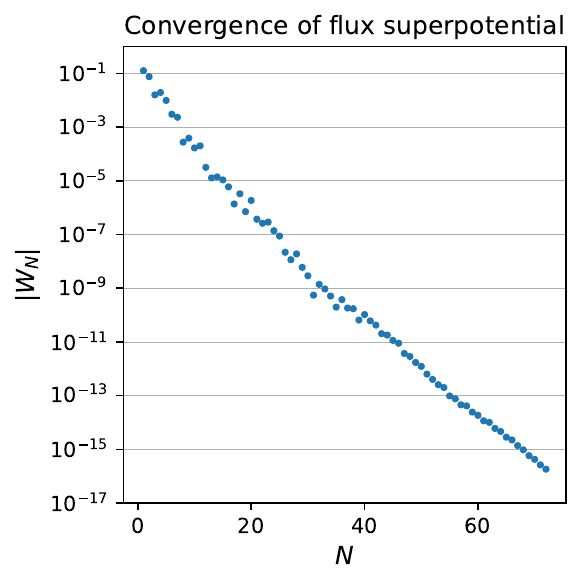}
\caption{}
\end{subfigure}
\hfill
\begin{subfigure}[t]{0.48\textwidth}
\centering
\includegraphics[width=\textwidth]{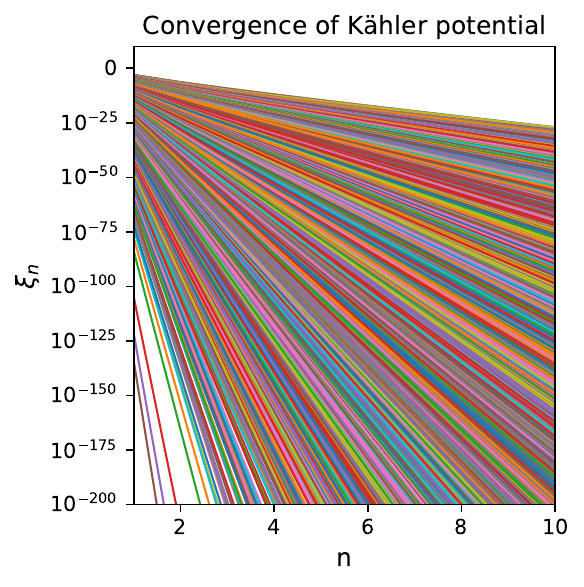}
\caption{}
\end{subfigure}
    \caption{Convergence of the (a) complex structure superpotential and (b) $\alpha'$-corrections to the K\"ahler potential at the uplifted point in moduli space for the vacuum in \S\ref{sec:ex5}.}
    \label{fig:ex5convergence}
\end{figure}

As shown in Figure~\ref{fig:ex5convergence}, at the uplifted minimum both the complex structure superpotential and the $\alpha'$-corrections to the K\"ahler potential converge. The complex structure series is tested on a table of $p$-adapted degree 72, consisting of 663,587 mirror curves, and the K\"ahler structure convergence has been tested on the full set of 2,766 potent rays described in Appendix \ref{app:corr}. The smallest potent curve $\calC_{\mathrm{min}}$ has
\begin{align}
    \operatorname{Vol}(\calC_{\mathrm{min}}) = 1.30\, ,\quad \calN_{\calC_{\mathrm{min}}} = 3\, ,\quad \frac{\calN_{\calC_{\mathrm{min}}}}{4\pi^2}\operatorname{Li}_2\left[\mathrm{e}^{-2\pi \operatorname{Vol}\left(\calC_{\mathrm{min}}\right)}\right] = 2.11\times10^{-5}\, .
\end{align}

\newpage

\begin{figure}[!t]
    \centering
    \includegraphics[width=0.65\linewidth]{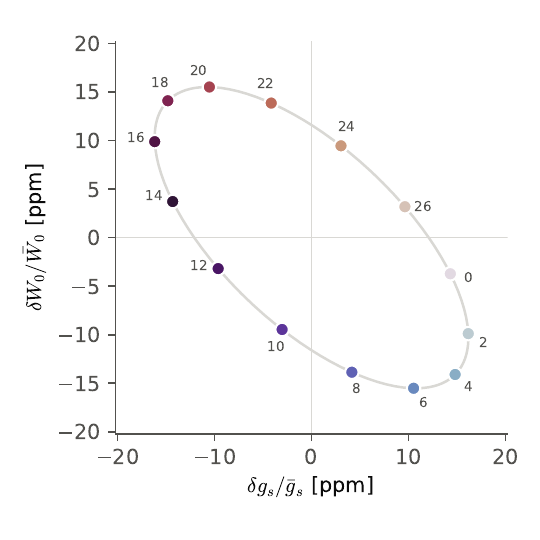}
    \caption{The fourteen compensated candidate de Sitter vacua found in the $\tau$-family giving rise to the vacuum in \S\ref{sec:ex5}, indexed by the relative angle $s$ defined in Eq.~\eqref{eq:sdef}.}
    \label{fig:ex5ellipse}
\end{figure}

The fluxes defining this vacuum are a part of a $\tau$-family of fluxes, of which thirteen other members yield compensated candidate de Sitter vacua. We demonstrate the fine splittings between the parameters of these fourteen vacua in Figure \ref{fig:ex5ellipse}.

\newpage

\FloatBarrier

%% file: ex6.tex
\subsection{Example 6: $g_sM = 1.14$, $|W_0| = 0.033$}
\label{sec:ex6}
We conclude with a $\tau$-family of ``average'' flux compactifications; these are the closest vacua in our landscape to the median values of $\log{|W_0|},$ $g_sM$, $\log{V_0},$ and $\log\calV_E$ amongst all vacua with $g_sM>1$. Consider the flux vectors
\begin{align}
    \vec{f} &= (-292, -22, -91, -1, 152, 2, -18, -28, 5, 15, -12, -39, 0, 16, 14, -2, 15, 8, -2, 0, 2, 13, 21, -7)\, ,\\[0.5em]
    \vec{h} &=  (  0, -12, 0, 2, 1, -2, 5, 1, -5, -2, -3, 4, 0, 0,0,0,0,0,0,0,0,0,0,0)\, .
\end{align}
There exists a triangulation for the mirror $\Delta$ of $\Delta^\circ$ for which these fluxes furnish an offset coni-PFV with
\begin{align}
    p^a &= \frac{1}{72}\left(0,72,99,33,32,42,58,77,21,16,10\right)\, ,\\[0.5em]
    c^a &= \frac{1}{36}\left(0,0,18,183,6,0,3,30,1,22,2\right)\, .
\end{align}
These fluxes are obtained as offsets of a genuine parent, and contribute 334 units of D3 charge, so we satisfy Gauss's law with a single antibrane and the 28 units of D3 charge carried by the compensator bundle described in \S\ref{sec:compD0}; one can check that the appropriate compensator bundle for these fluxes is BAA. The conifold flux quanta are
\begin{equation}
    M = 16\, , \quad K' = 6\, .
\end{equation}

Using the oPFV minimum for the racetrack superpotential obtained from these flux quanta and a KKLT point in this conifold class as the starting point for a numerical search, we find a supersymmetric AdS precursor with complex structure parameters
\begin{equation}
    g_s = 0.0761\, , \quad |z_{\mathrm{cf}}| = 3.04\times10^{-8}\, , \quad |W_0| = 0.0288\, , \quad g_sM  = 1.22\, ,
\end{equation}
and $\alpha'$-corrected Einstein-frame Calabi-Yau volume
\begin{equation}
    \calV_E = 4.99\times 10^{5}\, .
\end{equation}

\begin{figure}[t!]
    \centering
    \includegraphics[width=0.90\linewidth]{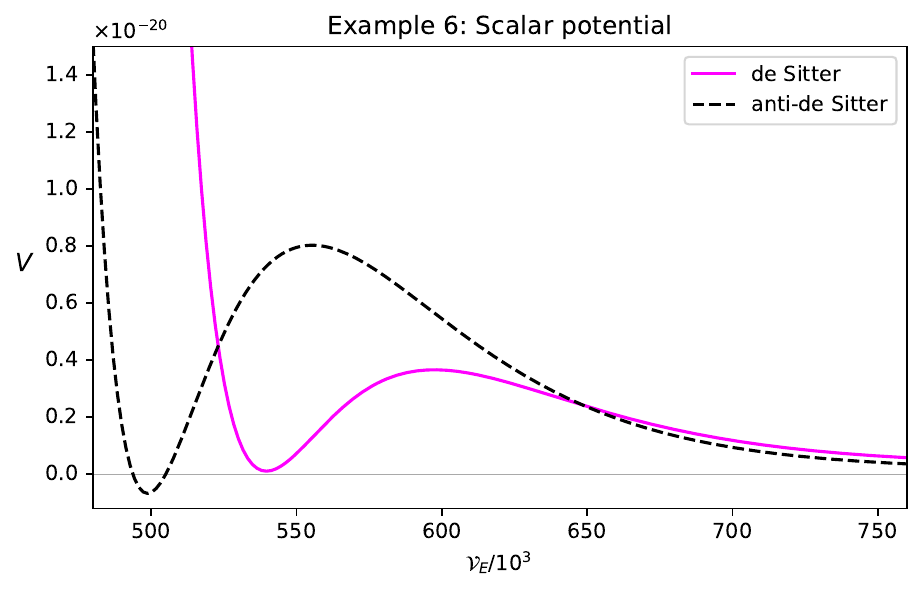}
    \caption{Potential for the K\"ahler moduli along the overall volume direction before and after uplift for the vacuum in \S\ref{sec:ex6}.}
    \label{fig:ex6V}
\end{figure}

\begin{figure}[t!]
    \centering
    \includegraphics[width=.90\linewidth]{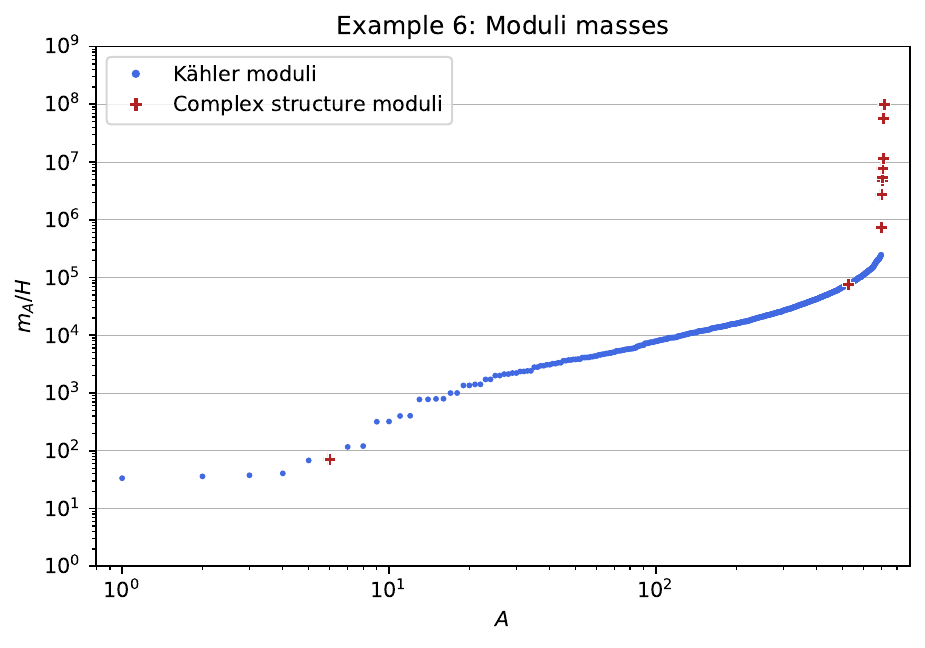}
    \caption{Masses of the axiodilaton, bulk complex structure moduli, and K\"ahler moduli for the vacuum in \S\ref{sec:ex6}. The warped Kaluza-Klein scale is $m_{\mathrm{wKK}} = 7.4 \times10^{4} H_{\mathrm{dS}}$.}
    \label{fig:ex6masses}
\end{figure}

From this AdS precursor, we numerically find a minimum in the uplifted potential, working with the full EFT laid out in \S\ref{sec:eft}, including the corrections to the EFT used in \cite{McAllister:2024lnt}. Doing so yields a de Sitter minimum with vacuum energy 
\begin{equation}
    V_0 = +1.09\times10^{-22}M^4_{\mathrm{Pl}}\, .
\end{equation}
In the de Sitter minimum, the complex structure parameters are given by 
\begin{subequations}
    \begin{align}
        g_s &= 0.0709\, ,\\
        |W_0| &= 0.0325\, ,\\ 
        |z_{\mathrm{cf}}| &= 9.92\times10^{-9}\, , \\ 
        g_sM &= 1.14\, ,
    \end{align}
\end{subequations}
and the $\alpha'$-corrected Einstein-frame Calabi-Yau volume is 
\begin{equation}
    \calV_E = 	5.40\times10^5\, .
\end{equation}
The potentials for the precursor and the uplifted minimum are plotted in Figure~\ref{fig:ex6V}. In terms of the Hubble scale 
\begin{equation}
    H_{\mathrm{dS}} = \sqrt{\frac{1}{3}{V_0}} = 	6.03\times10^{-12}\, ,
\end{equation}
the mass of the lightest modulus is 
\begin{equation}
    m_{\mathrm{min}}/H_{\mathrm{dS}} = 33.5\, .
\end{equation}
The full spectrum of masses is shown in Figure~\ref{fig:ex6masses}.

\begin{figure}[t!]
\centering
\begin{subfigure}[t]{0.48\textwidth}
\centering
\includegraphics[width=\textwidth]{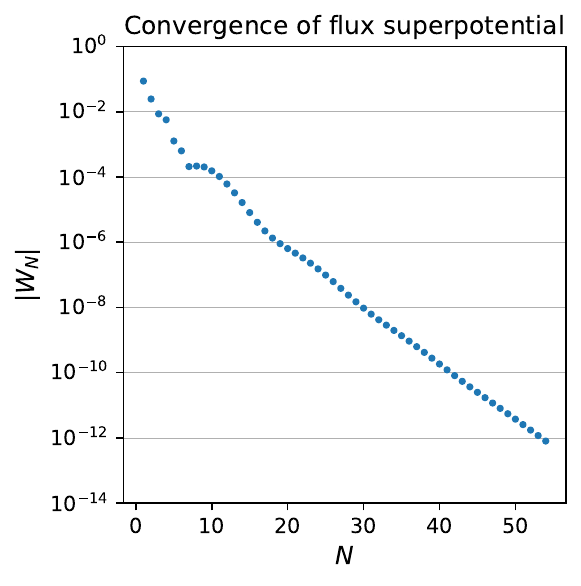}
\caption{}
\end{subfigure}
\hfill
\begin{subfigure}[t]{0.48\textwidth}
\centering
\includegraphics[width=\textwidth]{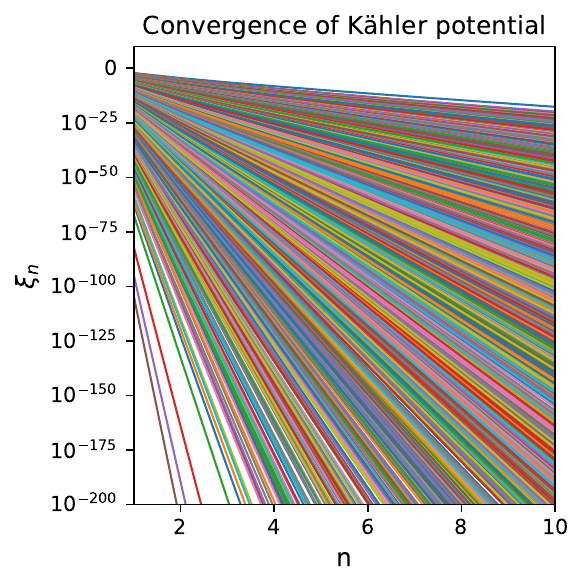}
\caption{}
\end{subfigure}
    \caption{Convergence of the (a) complex structure superpotential and (b) $\alpha'$-corrections to the K\"ahler potential at the uplifted point in moduli space for the vacuum in \S\ref{sec:ex6}.}
    \label{fig:ex6convergence}
\end{figure}

As shown in Figure~\ref{fig:ex6convergence}, at the uplifted minimum both the complex structure superpotential and the $\alpha'$-corrections to the K\"ahler potential converge. The complex structure series is tested on a table of $p$-adapted degree 54, consisting of 517,976 mirror curves, and the K\"ahler structure convergence has been tested on the full set of 2,766 potent rays described in Appendix \ref{app:corr}. The smallest potent curve $\calC_{\mathrm{min}}$ has
\begin{align}
    \operatorname{Vol}(\calC_{\mathrm{min}}) = 0.961\, ,\quad \calN_{\calC_{\mathrm{min}}} = 3\, ,\quad \frac{\calN_{\calC_{\mathrm{min}}}}{4\pi^2}\operatorname{Li}_2\left[\mathrm{e}^{-2\pi \operatorname{Vol}\left(\calC_{\mathrm{min}}\right)}\right] = 1.82\times10^{-4}\, .
\end{align}

\newpage

\begin{figure}[!t]
    \centering
    \includegraphics[width=0.65\linewidth]{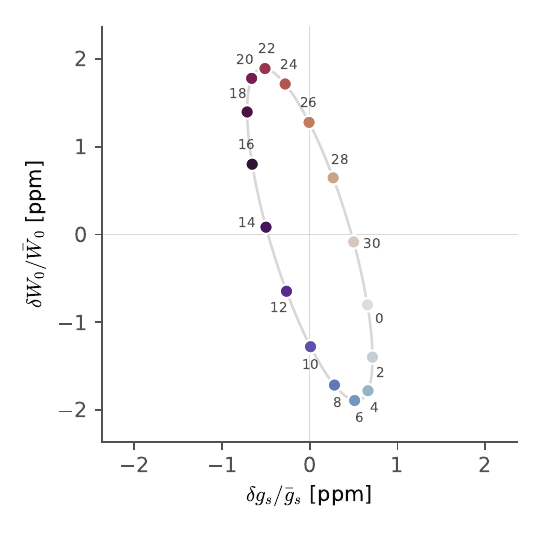}
    \caption{The sixteen compensated candidate de Sitter vacua found in the $\tau$-family giving rise to the vacuum in \S\ref{sec:ex6}, indexed by the relative angle $s$ defined in Eq.~\eqref{eq:sdef}.}
    \label{fig:ex6ellipse}
\end{figure}

The fluxes defining this vacuum are a part of a $\tau$-family of fluxes, of which fifteen other members yield compensated candidate de Sitter vacua. We demonstrate the fine splittings between the parameters of these sixteen vacua in Figure \ref{fig:ex6ellipse}.

\newpage

\FloatBarrier

%% file: control_W.tex
\begin{figure}[t]
\centering
\begin{subfigure}[t]{0.48\textwidth}
\centering
\includegraphics[width=\textwidth]{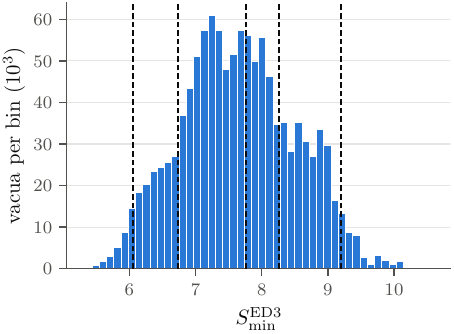}
\caption{}
\label{fig:appB_fig1p_S_ED3}
\end{subfigure}
\hfill
\begin{subfigure}[t]{0.48\textwidth}
\centering
\includegraphics[width=\textwidth]{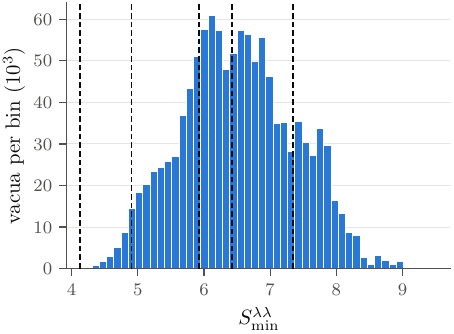}
\caption{}
\label{fig:appB_fig1p_S_ll}
\end{subfigure}
\\[1ex]
\begin{subfigure}[t]{0.48\textwidth}
\centering
\includegraphics[width=\textwidth]{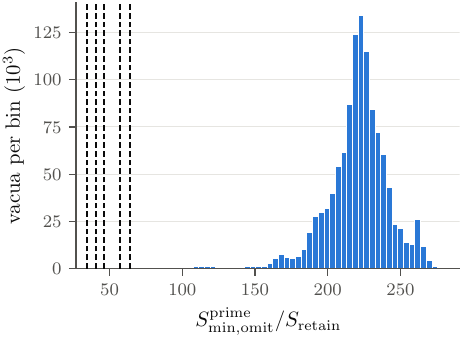}
\caption{}
\label{fig:appB_fig1p_S_omit_ratio}
\end{subfigure}
\hfill
\begin{subfigure}[t]{0.48\textwidth}
\centering
\includegraphics[width=\textwidth]{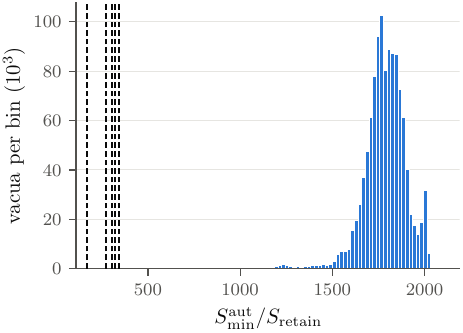}
\caption{}
\label{fig:appB_fig1p_S_aut_ratio}
\end{subfigure}
\caption{Control parameters demonstrating the justification for the truncation of the superpotential. We plot the distributions of (a) $S_{\text{min}}^{\text{ED3}}$, (b) $S_{\text{min}}^{\lambda\lambda}$, (c) $S_{\text{min, omit}}^{\text{prime}}/S_{\text{retain}}$ and (d) $S_{\text{min}}^{\text{aut}}/S_{\text{retain}}$ for the full landscape of 1,159,086 compensated candidate de Sitter vacua constructed here. The values of these quantities for the five flux compactifications in \cite{McAllister:2024lnt} are shown with dashed lines.}
\label{fig:control_W}
\end{figure}

%% file: control_K.tex
\begin{figure}[t]
\centering
\begin{subfigure}[t]{0.48\textwidth}
\centering
\includegraphics[width=\textwidth]{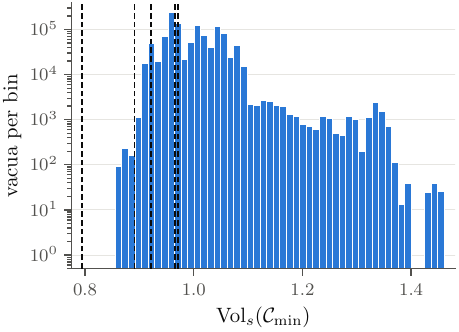}
\caption{}
\label{fig:appB_fig2_vol_pot}
\end{subfigure}
\hfill
\begin{subfigure}[t]{0.48\textwidth}
\centering
\includegraphics[width=\textwidth]{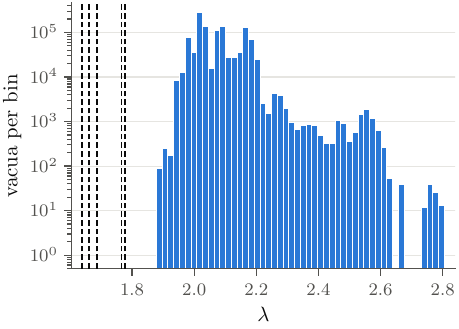}
\caption{}
\label{fig:appB_fig2_lambda}
\end{subfigure}
\caption{Control parameters demonstrating the justification for the truncation of the K\"ahler potential. We plot the distributions of (a) $\operatorname{Vol}_s(\calC_{\text{min}})$ and (b) $\lambda$ for the full landscape of 1,159,086 compensated candidate de Sitter vacua constructed here. The values of these quantities for the five flux compactifications in \cite{McAllister:2024lnt} are shown with dashed lines.}
\label{fig:control_K}
\end{figure}

%% file: control_pfaff.tex
\begin{figure}[t]
\centering
\begin{subfigure}[t]{0.48\textwidth}
\centering
\includegraphics[width=\textwidth]{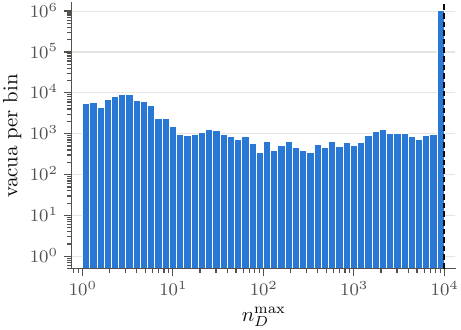}
\caption{}
\label{fig:appB_fig3_q_max}
\end{subfigure}
\hfill
\begin{subfigure}[t]{0.48\textwidth}
\centering
\includegraphics[width=\textwidth]{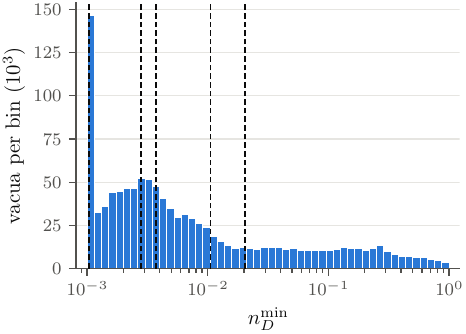}
\caption{}
\label{fig:appB_fig3_q_min}
\end{subfigure}
\caption{(a) Upper and (b) lower limits on the range of Pfaffian numbers over which the 1,159,086 compensated candidate de Sitter vacua presented here remain metastable de Sitter minima. As discussed in Appendix~\ref{sec:pfaff}, these numbers are \textit{bounds}, not necessarily the exact numbers at which vacua disappear. The values of these quantities for the flux compactifications in \cite{McAllister:2024lnt} are shown with dashed lines; for the lower limits on the right-hand panel, we use the values in Table \ref{tab:2024pfaff} that these vacua would have been assigned using our present rules. }
\label{fig:control_pfaff}
\end{figure}

%% file: control_loop.tex
\begin{figure}[t]
\centering
\begin{subfigure}[t]{0.48\textwidth}
\centering
\includegraphics[width=\textwidth]{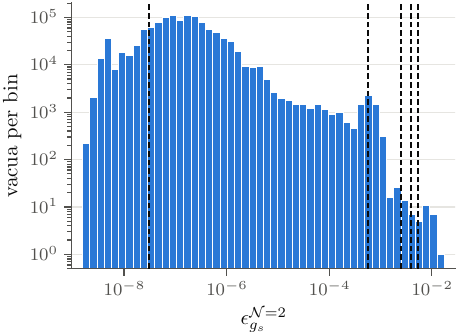}
\caption{}
\label{fig:appB_fig4_eps_gs}
\end{subfigure}
\hfill
\begin{subfigure}[t]{0.48\textwidth}
\centering
\includegraphics[width=\textwidth]{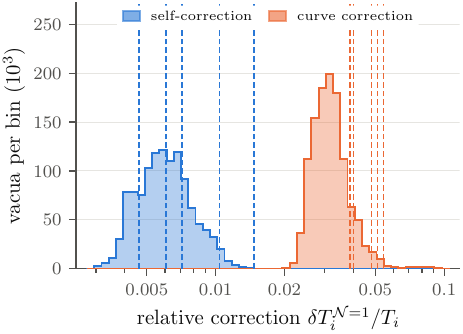}
\caption{}
\label{fig:appB_fig4_corrections}
\end{subfigure}
\caption{Distributions of the control parameters (a) $\epsilon_{g_s}^{\calN=2}$ (b, blue) $\epsilon_{g_s}^{\text{self}}$ and (b, orange) $\epsilon_{g_s}^{\text{curve}}$ in the landscape of 1,159,086 compensated candidate de Sitter vacua constructed here. These quantities model the effects of $g_s$-suppressed loop corrections to the K\"ahler potential. The values of these quantities for the five flux compactifications in \cite{McAllister:2024lnt} are shown with dashed lines.}
\label{fig:control_loop}
\end{figure}

%% file: control_warp.tex
\begin{figure}[t]
\centering
\begin{subfigure}[t]{0.48\textwidth}
\centering
\includegraphics[width=\textwidth]{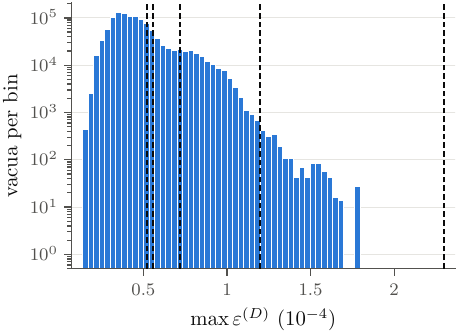}
\caption{}
\label{fig:appB_fig5_eps_D}
\end{subfigure}
\hfill
\begin{subfigure}[t]{0.48\textwidth}
\centering
\includegraphics[width=\textwidth]{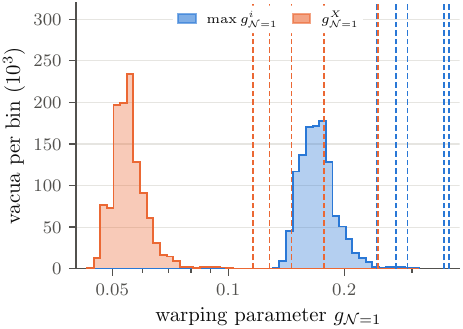}
\caption{}
\label{fig:appB_fig5_g}
\end{subfigure}
\caption{Distributions of the control parameters (a) $\operatorname{max}(\eps^{(D)})$ (b, blue) $\max_i(g_{\calN=1}^i)$ and (b, orange) $g_{\calN=1}^X$ in the landscape of 1,159,086 compensated candidate de Sitter vacua constructed here. These quantities model the effects of strong warping. The values of these quantities for the five flux compactifications in \cite{McAllister:2024lnt} are shown with dashed lines.}
\label{fig:control_warp}
\end{figure}